\RequirePackage{fix-cm}
\documentclass[10pt,letterpaper]{article}
\usepackage[margin=1in]{geometry}
\usepackage[T1]{fontenc}
\usepackage{libertinus-type1}

\usepackage{amsmath,amssymb,amsthm,mathtools}
\usepackage{microtype}
\usepackage{tikzsymbols}
\usepackage{graphicx,xcolor,tikz}
\usetikzlibrary{arrows.meta,positioning,calc,fit,decorations.pathreplacing}
\usepackage{pgfplots}
\pgfplotsset{compat=1.18}
\usepackage{float}
\usepackage{caption,needspace,placeins}
\usepackage{complexity}
\usepackage[most]{tcolorbox}
\newtcolorbox{keyidea}[1]{enhanced,breakable,colback=TransportTeal!4,colframe=TransportTeal!60,
  coltitle=TransportTeal!75!black,colbacktitle=TransportTeal!9,fonttitle=\bfseries,
  title={#1},boxrule=.5pt,arc=2pt,left=9pt,right=9pt,top=6pt,bottom=6pt,
  before skip=11pt,after skip=11pt}
\newtcolorbox{takeaways}{enhanced,breakable,colback=TransportTeal!4,colframe=TransportTeal!50,
  title={Main implications},fonttitle=\bfseries,coltitle=TransportTeal!75!black,
  colbacktitle=TransportTeal!9,boxrule=.5pt,arc=2pt,left=9pt,right=9pt,top=6pt,bottom=6pt}
\usepackage{enumitem,aliascnt}
\usepackage{titlesec,titling,booktabs,tabularx,multirow,colortbl}
\usepackage{setspace}
\definecolor{TransportTeal}{HTML}{087C77}
\definecolor{TransportPlum}{HTML}{886586}
\definecolor{Ink}{HTML}{414C53}
\definecolor{LinkTeal}{HTML}{006F69}
\definecolor{FigureRule}{HTML}{65716D}
\usepackage[colorlinks=true,allcolors=LinkTeal]{hyperref}
\usepackage[nameinlink,capitalize,noabbrev]{cleveref}
\usepackage{quantikz}
\hypersetup{pdftitle={Unpacking OpenAI's Proof 274: Parity not in QAC0},pdfauthor={Francisca Vasconcelos},pdfsubject={QAC0 background, prior literature, proof insights, formal localization proof, and limitations}}

\theoremstyle{remark}

\usepackage{xcolor}
\usepackage[most]{tcolorbox}
\usepackage{aliascnt}
\usepackage{mathrsfs} % used for mathscr

\definecolor{OpenProblemPurple}{HTML}{9370DB}
\newtheoremstyle{purpletheorem}
  {0pt}{0pt}
  {\normalfont}{}
  {\bfseries}{}
  {0.5em}
  {\textcolor{TransportPlum}{
    \thmname{#1}\thmnumber{ #2.}}%
   \thmnote{\normalfont\enspace(#3)}}
\newtheoremstyle{tealtheorem}
  {0pt}{0pt}
  {\normalfont}{}
  {\bfseries}{}
  {0.5em}
  {\textcolor{teal}{
    \thmname{#1}\thmnumber{ #2.}}%
   \thmnote{\normalfont\enspace(#3)}}

\theoremstyle{tealtheorem}
\newtheorem{theorem}{Theorem}[section]
\newtheorem{proposition}[theorem]{Proposition}
\newtheorem{fact}[theorem]{Fact}
\Crefname{fact}{Fact}{Facts}
\newtheorem{corollary}[theorem]{Corollary}
\newaliascnt{lemma}{theorem}
\newtheorem{lemma}[lemma]{Lemma}
\aliascntresetthe{lemma}
\crefname{lemma}{lemma}{lemmas}
\Crefname{lemma}{Lemma}{Lemmas}

\theoremstyle{purpletheorem}
\newaliascnt{openproblem}{theorem}
\newtheorem{openproblem}[theorem]{Open Problem}
\aliascntresetthe{openproblem}
\crefname{openproblem}{Open Problem}{Open Problems}
\Crefname{openproblem}{Open Problem}{Open Problems}

\newaliascnt{definition}{theorem}
\newtheorem{definition}[definition]{Definition}
\aliascntresetthe{definition}

\tcolorboxenvironment{openproblem}{
  enhanced,
  breakable,
  colback=white,
  colframe=TransportPlum,
  boxrule=0.75pt,
  arc=4pt,
  outer arc=4pt,
  boxsep=0pt,
  left=7pt,
  right=7pt,
  top=5pt,
  bottom=5pt,
  before skip=6pt,
  after skip=6pt,
}

\tcolorboxenvironment{definition}{
  enhanced,
  breakable,
  colback=white,
  colframe=TransportPlum,
  boxrule=0.75pt,
  arc=4pt,
  outer arc=4pt,
  boxsep=0pt,
  left=7pt,
  right=7pt,
  top=5pt,
  bottom=5pt,
  before skip=6pt,
  after skip=6pt,
}

\tcolorboxenvironment{theorem}{
  enhanced,
  breakable,
  colback=white,
  colframe=teal,
  boxrule=0.75pt,
  arc=4pt,
  outer arc=4pt,
  boxsep=0pt,
  left=7pt,
  right=7pt,
  top=5pt,
  bottom=5pt,
  before skip=6pt,
  after skip=6pt,
}
\tcolorboxenvironment{lemma}{
  enhanced,
  breakable,
  colback=white,
  colframe=teal,
  boxrule=0.75pt,
  arc=4pt,
  outer arc=4pt,
  boxsep=0pt,
  left=7pt,
  right=7pt,
  top=5pt,
  bottom=5pt,
  before skip=6pt,
  after skip=6pt,
}
\tcolorboxenvironment{fact}{
  enhanced,
  breakable,
  colback=white,
  colframe=teal,
  boxrule=0.75pt,
  arc=4pt,
  outer arc=4pt,
  boxsep=0pt,
  left=7pt,
  right=7pt,
  top=5pt,
  bottom=5pt,
  before skip=6pt,
  after skip=6pt,
}
\tcolorboxenvironment{proposition}{
  enhanced,
  breakable,
  colback=white,
  colframe=teal,
  boxrule=0.75pt,
  arc=4pt,
  outer arc=4pt,
  boxsep=0pt,
  left=7pt,
  right=7pt,
  top=5pt,
  bottom=5pt,
  before skip=6pt,
  after skip=6pt,
}
\tcolorboxenvironment{corollary}{
  enhanced,
  breakable,
  colback=white,
  colframe=teal,
  boxrule=0.75pt,
  arc=4pt,
  outer arc=4pt,
  boxsep=0pt,
  left=7pt,
  right=7pt,
  top=5pt,
  bottom=5pt,
  before skip=6pt,
  after skip=6pt,
}

\newcommand{\AND}{\mathsf{AND}}
\newcommand{\OR}{\mathsf{OR}}
\newcommand{\NOT}{\mathsf{NOT}}
\newcommand{\Parity}{\mathsf{Parity}}
\newcommand{\Ind}{\mathsf{Ind}}

\newcommand{\norm}[1]{\left\lVert #1\right\rVert}

\newcommand{\Tr}{\operatorname{Tr}}

\setlist{leftmargin=1.7em,itemsep=0.15em,topsep=0.35em}
\titleformat{\section}{\large\bfseries}{\thesection}{.65em}{}
\titleformat{\subsection}{\normalsize\bfseries}{\thesubsection}{.6em}{}
\titlespacing*{\section}{0pt}{2.1ex plus 0.5ex minus 0.2ex}{0.8ex}
\titlespacing*{\subsection}{0pt}{1.5ex plus 0.4ex minus 0.2ex}{0.45ex}
\numberwithin{equation}{section}

\tikzset{
 qwire/.style={draw=Ink,line width=.6pt},
 qgate/.style={draw=TransportTeal,line width=.7pt,fill=TransportTeal!9,minimum width=.42cm,minimum height=.42cm,inner sep=1pt,font=\small},
 qbox/.style={draw=TransportTeal,line width=.8pt,fill=TransportTeal!8,rounded corners=2pt,align=center,inner sep=4pt},
 clnode/.style={circle,draw=Ink!65,fill=TransportPlum!10,minimum size=.44cm,inner sep=1pt,font=\small},
 figtitle/.style={font=\small\bfseries,text=Ink,anchor=west},
 fignote/.style={font=\footnotesize,text=Ink,align=center},
 flowarr/.style={-{Latex[length=2mm]},line width=.75pt,draw=TransportTeal}
}

\allowdisplaybreaks
\pretitle{\begin{center}\LARGE\bfseries}
\posttitle{\par\end{center}\vspace{0.45em}}
\preauthor{\begin{center}\normalsize}
\postauthor{\par\end{center}}
\predate{\begin{center}\small}
\postdate{\par\end{center}\vspace{-0.8em}}
\title{How OpenAI Proved Parity $\notin$ QAC$^0$\\and the State of Quantum Circuit Complexity}

\usepackage{authblk}
\author{
  \begin{minipage}[t]{0.2\textwidth}
    \centering
    Daniel Grier \\
    \small UCSD \\
    \vspace{.1in}
    \footnotesize \url{dgrier@ucsd.edu}
  \end{minipage}
  \hspace{.2in}
  \begin{minipage}[t]{0.2\textwidth}
    \centering
    Jackson Morris \\
    \small UCSD \\
    \vspace{.1in}
    \footnotesize \url{jrm035@ucsd.edu}
  \end{minipage}
  \hspace{.3in}
  \begin{minipage}[t]{0.2\textwidth}
    \centering
    Francisca Vasconcelos \\
    UC Berkeley \\
    \vspace{.1in}
    \footnotesize \url{francisca@berkeley.edu}
  \end{minipage}
}

\date{\vspace{-0.15in}}
\begin{document}
\maketitle

\begin{abstract}
We present an accessible exposition of OpenAI's recent proof of the long-standing conjecture $\mathrm{Parity}\notin\QAC^0$. We begin by motivating the problem, reviewing prior progress, and explaining the significance of its resolution for shallow quantum circuit complexity. We then develop the central ideas underlying the proof, followed by a concise, self-contained formal derivation of the full result. Building on the proof and its techniques, we derive consequences for quantum state preparation and learning, and establish new results on quantum pseudorandomness, classical simulation, and lower bounds for circuit models beyond $\QAC^0$. Finally, we examine the limitations of the current techniques, highlighting open problems that suggest promising directions for future research.
\end{abstract}

\pagestyle{empty}  
\thispagestyle{empty}

\newpage
\vspace{0.15in}
\begin{spacing}{0.9} % Adjust the scale factor (e.g., 0.9 or 0.95)
\small \setcounter{tocdepth}{2}\tableofcontents
\end{spacing}

\newpage

\clearpage
\pagestyle{plain} 
\setcounter{page}{1} 

\section{Introduction}
\label{sec:introduction}
%\fran{@Jack, your original intro had a ton of great content! I mostly just restructured things a bit. In particular, the intro was quite short and then it jumped straight into classical complexity, so I thought this might scare away physicists/non-complexity people. Instead, I tried making the intro a bit more broad and a high-level overview/motivation. Then I made the sections more on background into a self-contained thing that people can skip if already familiar (also incorporated the prior prelims section directly into that to try and avoid repetition). Then have a section on the prior works/power of QAC0 stuff before we dive into the proof. These were basically the sections you had before, just added in a couple more results/figures and rewrote some of the sections to make them read a bit more like a narrative/lecture notes (in some of the previous intro I think there were a few sections that read a bit like lists of ideas, which is fine, but potentially hard to follow for folks not already familiar, so I just tried to motivate things a bit more). I know that overall I ended up changing quite a bit though from your original intro, so if you are unhappy or there is anything that you don't like, feel free to revert to your old intro in the jack-old-intro tex file!}

Local interactions limit how quickly information and correlations can spread through a quantum system. In continuous-time quantum systems, these constraints
are formalized by Lieb--Robinson bounds for local Hamiltonian
evolution~\cite{LiebRobinson,BHV}. In the discrete setting of quantum
circuits, analogous constraints are captured by lightcone arguments,
which have served as the primary tool for establishing quantum circuit lower bounds.
Their effectiveness, however, relies on lightcones remaining small,
as is the case for constant-depth circuits with bounded-width gates.
However, even with two-qubit gates, a lightcone can encompass the entire system at
logarithmic depth. Meanwhile, with access to unbounded-width gates this can occur in a single layer. Thus, even in the constant-depth regime,
understanding the limitations of quantum circuits in the presence
of global interactions calls for new techniques.

An analogous challenge arose in classical circuit complexity with
the study of $\AC^0$, i.e. the class of polynomial-size, constant-depth
Boolean circuits composed of unbounded-fan-in AND and OR gates, as well as NOT gates. Although a single gate in this model can depend on
all input bits, such circuits cannot compute the Parity function\footnote{The Parity function
    simply determines whether the number of ones in a binary string
    is even or odd, i.e. $\Parity(x)=\bigoplus_i x_i$.}.
Efforts to understand the computational limitations of $\AC^0$ led
to the development of some of the most powerful techniques in
classical circuit complexity, notably H{\aa}stad's switching
lemma~\cite{Hastad86} and the Fourier concentration theorem of
Linial, Mansour, and Nisan~\cite{LMN93}. These results and techniques also had broad applications to fields like learning theory and pseudorandomness.

Motivated by the success of this classical research program and the importance of parallelization in the theory of computation, Moore introduced the quantum analogue of $\AC^0$ in 1999~\cite{Moore}. The resulting quantum circuit class, $\QAC^0$, consists of polynomial-size,
constant-depth quantum circuits composed of arbitrary single-qubit
gates, and generalized Toffoli gates of unbounded width (the
reversible quantum analogue of the classical AND operation). Remarkably, in the quantum setting, the complexity of computing
the Parity function is tied to inherently quantum information theoretic questions. Moore showed that computing Parity in this setting is
equivalent to implementing the quantum fan-out gate and to preparing
the highly entangled CAT (or GHZ) state
$\ket{\Cat_n}=(\ket{0^n}+\ket{1^n})/\sqrt{2}$. Inspired by the seminal classical lower bound $\Parity\notin\AC^0$,
Moore posed the natural analogous quantum question:
\begin{center}
    \textit{Can the Parity function be computed
    in $\QAC^0$?}
\end{center}
This question probes not only the relative computational power
of different global operations, but also the limits of rapid entanglement generation.

Much like the program of classical circuit complexity, understanding the computational limits of $\QAC^0$ has
grown into a rich area of study, extending well beyond its
original motivation. Notably, it has yielded new techniques and insights spanning
quantum advantage, Boolean analysis, learning theory, quantum
information, many-body physics, and pseudorandomness. Although the
lower-bound techniques that proved so successful in the classical
setting did not readily extend to quantum circuits, recent years
saw substantial progress toward resolving Moore's conjecture,
driven by the development of techniques such as quantum random
restrictions, Fourier analysis, and polynomial
approximation. In 2026, over 27 years after its
original proposal, Moore's conjecture was resolved by two
AI-generated proofs from OpenAI~\cite{OAI,OAIregular}:
\begin{theorem}[OpenAI, {\cite[Theorem~1]{OAI}} and
{\cite[Theorem~1.1]{OAIregular}}]
\label{thm:introduction_parity_bound}
    No constant-depth family of polynomial-size $\QAC$ circuits
    computes $\Parity_n$ with constant advantage over random guessing
    on every input. In particular, 
    \[
        \Parity\notin\QAC^0.
    \]
\end{theorem}
\noindent As we will discuss in this exposition, many of the mathematical
ingredients underlying the OpenAI proof have their roots in
earlier approaches to quantum circuit lower bounds, as well as in
quantum many-body theory. Perhaps the most interesting aspect of the proof is that it brings
together these existing ideas to establish a more general structural property
of $\QAC^0$ circuits, refered to as \emph{localization}.
Intuitively, localization constrains how broadly a $\QAC^0$ circuit
can spread probability mass across a product basis. If substantial
probability mass is concentrated on a particular basis string, then
very little can reside on strings that differ from it on many qubits (i.e. with distant Hamming weight). The CAT state provides an example of a state that maximally
violates this property, assigning equal probability to two
measurement outcomes that differ on every qubit. Thus, localization
rules out the preparation of CAT states and, by the Parity-CAT equivalence
described above, the computation of Parity.

The aims of this exposition are to trace the development of the
mathematical ideas leading to this result, provide a self-contained
account of its proof, and identify the key insights which overcame the limitations of earlier approaches. We also explore
the broader implications of localization and the new avenues it
opens for understanding shallow quantum computation.

\subsection{Structure of the Exposition}

We begin by developing the background needed to make this exposition
accessible to readers outside the field. In \Cref{sec:background}, we
introduce the relevant classical and quantum circuit models, explain
the connections between Parity, quantum fan-out, and quantum state
preparation, and discuss the surprising computational power afforded
by quantum fan-out. In \Cref{sec:progress}, we trace the developments
leading up to the resolution of Moore's conjecture. As we will see,
attempts to disprove the conjecture were just as fruitful as attempts
to prove it, leading to new techniques for quantum state preparation,
Boolean computation, and pseudorandomness. We then review the
progression of quantum lower bounds, emphasizing the mathematical
insights and remaining challenges that shaped the development of
the eventual proof.

We next turn to the OpenAI proof itself. In \Cref{sec:transport},
we use the connection between Parity and CAT state preparation to
motivate the notion of product-projection localization and show
that establishing this more general structural property suffices
to prove the Parity lower bound. In \Cref{sec:localization-proof},
we provide a self-contained proof of the localization theorem,
with streamlined notation and several simplifications. At the heart
of the argument is the formulation of a sufficiently general
localization invariant that can be used recursively to establish
itself, allowing the proof to exploit substantially weaker polynomial
approximations than those employed in earlier lower-bound arguments.
With the proof in hand, we revisit the literature in
\Cref{sec:literature} to understand how close previous approaches
had come to resolving Moore's conjecture. We identify precedents
for the mathematical ingredients of the proof and discuss what
we view as its key conceptual innovations.

A central theme of this exposition is that the mathematical techniques
underlying the OpenAI proof have applications well beyond the resolution
of Moore's conjecture. In \Cref{sec:directions}, we develop several
such applications, some following from the Parity lower bound itself
and others exploiting or extending the more general localization
theorem. These span several areas: 
\begin{itemize}
    \item \emph{Quantum circuit complexity.}
    We explore the implications of the Parity lower bound for the
    relationship between classical and quantum circuit complexity.
    We also show that Parity remains hard even when $\QAC^0$ circuits
    have access to additional resources, such as arbitrary
    input-independent quantum states or coherent random-access memory.

    \item \emph{Quantum state preparation.}
    We derive quantitative bounds on the fidelity with which
    $\QAC^0$ circuits can prepare certain highly entangled states,
    including Dicke states and, more generally, symmetric states.
    %These bounds also yield limitations on low-energy state preparation
    %for a family of interacting Hamiltonians. \fran{need to check, but I thought we deleted the Hamiltonian state bound?}\jack{Yes I think we did}

    \item \emph{Learning and classical simulation.}
    We establish quantum analogues of classical Fourier concentration
    results, yielding subexponential-time algorithms for learning
    classical output functions of $\QAC^0$ circuits and improved
    guarantees for learning quantum channels. We also develop a
    subexponential-time classical algorithm for estimating individual
    transition probabilities of $\QAC^0$ circuits.

    \item \emph{Quantum pseudorandomness.}
    We show that $\QAC^0$ circuits cannot realize ``strong'' quantum pseudorandomness, in which both a unitary and its
    inverse must be indistinguishable from those of a Haar-random
    unitary.
\end{itemize}

Finally, in \Cref{sec:limitations}, we discuss the limitations of
the current proof techniques and outline directions for future
research. These include strengthening the quantitative guarantees
of localization, developing faster learning and classical simulation
algorithms, and developing alternative
approaches to quantum circuit lower bounds. We hope that, much as
the classical Parity lower bound inspired mathematical developments
far beyond its original motivation, the resolution of Moore's
conjecture will stimulate a broader understanding of the mathematical
structure of quantum computation.

\section{Background and Preliminaries}
\label{sec:background}

We begin by introducing the relevant circuit models, specifically emphasizing the similarities and differences between their classical and quantum counterparts. We then discuss the connections between Parity, quantum fan-out, and quantum state preparation, as well as the computational power afforded by quantum fan-out in the constant-depth regime. Readers already familiar with shallow quantum circuit complexity may skip directly to \Cref{sec:progress}.

\subsection{Classical Boolean Circuit Complexity}
\label{sec:boolean_circuit_complexity}
\label{sec:classical-model}

The study of Boolean circuit complexity originated in the design of efficient switching circuits. It provides a natural framework for studying computational resources, with circuit \emph{size} measuring the total number of gates and circuit \emph{depth} capturing the time required when independent operations are performed in parallel. In 1949, Shannon used a counting argument to show that almost all Boolean functions require exponential-size circuits~\cite{Shannon}\footnote{An
analogous counting argument in the quantum setting establishes that
almost all $n$-qubit unitaries, with respect to the Haar measure,
require exponentially many constant-width quantum gates~\cite{Knill95}.}. Although this established that hard functions are abundant, it left open the much more difficult challenge of proving comparable lower bounds for \emph{explicit} functions. Notaly, since polynomial-time Turing machines can be simulated by polynomial-size Boolean circuits~\cite{PippengerFischer}, establishing a superpolynomial circuit-size lower bound for any language in $\mathsf{NP}$ would prove $\mathsf{P}\neq\mathsf{NP}$.

\begin{figure}[!h]
\centering
\resizebox{\textwidth}{!}{\begin{tikzpicture}[x=1cm,y=1cm,>=Latex,
 every node/.style={text=Ink},
 cgate/.style={circle,draw=Ink,line width=.75pt,minimum size=.43cm,inner sep=0pt,font=\small},
 andgate/.style={cgate,fill=TransportPlum!23},
 orgate/.style={cgate,fill=TransportTeal!17},
 inbit/.style={cgate,fill=white,font=\scriptsize},
 wire/.style={draw=Ink,line width=.7pt},
 sq/.style={draw=Ink,line width=.8pt,minimum size=.36cm,inner sep=0pt,fill=TransportTeal!45},
 accent/.style={draw=TransportPlum,line width=1.6pt}]

\begin{scope}[shift={(0,0)}]
\node[font=\small] at (3.5,.55) {$\NC^{0}$};
\draw[wire] (0.2,0)--(1.2,-0.45);
\draw[wire] (0.2,-0.6)--(1.2,-1.25);
\draw[wire] (0.2,-1.2)--(1.2,-0.45);
\draw[wire] (0.2,-1.2)--(1.2,-2.05);
\draw[wire] (0.2,-1.8)--(1.2,-0.45);
\draw[wire] (0.2,-1.8)--(1.2,-1.25);
\draw[wire] (0.2,-2.7)--(1.2,-1.25);
\draw[wire] (0.2,-2.7)--(1.2,-2.05);
\draw[wire] (0.2,-2.7)--(1.2,-2.85);
\draw[wire] (0.2,-3.3)--(1.2,-2.05);
\draw[wire] (0.2,-3.3)--(1.2,-2.85);
\draw[wire] (1.2,-0.45)--(2.2,0.02);
\draw[wire] (1.2,-0.45)--(2.2,-1.3);
\draw[wire] (1.2,-1.25)--(2.2,-0.64);
\draw[wire] (1.2,-1.25)--(2.2,-2.62);
\draw[wire] (1.2,-2.05)--(2.2,0.02);
\draw[wire] (1.2,-2.05)--(2.2,-1.96);
\draw[wire] (1.2,-2.05)--(2.2,-3.28);
\draw[wire] (1.2,-2.85)--(2.2,-1.3);
\draw[wire] (1.2,-2.85)--(2.2,-2.62);
\draw[wire] (1.2,-2.85)--(2.2,-3.28);
\draw[wire] (2.2,0.02)--(3.2,-0.1);
\draw[wire] (2.2,-0.64)--(3.2,-0.1);
\draw[wire] (2.2,-0.64)--(3.2,-1.99);
\draw[wire] (2.2,-1.96)--(3.2,-0.1);
\draw[wire] (2.2,-1.96)--(3.2,-2.62);
\draw[wire] (2.2,-2.62)--(3.2,-0.73);
\draw[wire] (2.2,-2.62)--(3.2,-3.25);
\draw[wire] (2.2,-3.28)--(3.2,-1.36);
\draw[wire] (2.2,-3.28)--(3.2,-3.25);
\draw[wire] (4.5,-0.33)--(5.5,-0.08);
\draw[wire] (4.5,-0.33)--(5.5,-1.34);
\draw[wire] (4.5,-1.12)--(5.5,-0.71);
\draw[draw=TransportTeal,line width=1.4pt] (4.5,-1.12)--(5.5,-1.97);
\draw[wire] (4.5,-1.91)--(5.5,-1.34);
\draw[draw=TransportTeal,line width=1.4pt] (4.5,-1.91)--(5.5,-1.97);
\draw[wire] (4.5,-2.7)--(5.5,-2.6);
\draw[wire] (4.5,-2.7)--(5.5,-3.23);
\draw[wire] (5.5,-0.08)--(6.55,-1.65);
\draw[wire] (5.5,-0.71)--(6.55,-1.65);
\draw[wire] (5.5,-1.34)--(6.55,-1.65);
\draw[wire] (5.5,-1.97)--(6.55,-1.65);
\draw[wire] (5.5,-2.6)--(6.55,-1.65);
\draw[wire] (5.5,-3.23)--(6.55,-1.65);
\draw[wire] (3.2,-0.1)--(3.49,-0.25);
\draw[wire] (3.2,-0.73)--(3.49,-0.88);
\draw[wire] (3.2,-1.36)--(3.49,-1.51);
\draw[wire] (3.2,-1.99)--(3.49,-2.14);
\draw[wire] (3.2,-2.62)--(3.49,-2.77);
\draw[wire] (3.2,-3.25)--(3.49,-3.4);
\draw[wire] (4.21,-0.25)--(4.5,-0.33);
\draw[wire] (4.21,-1.04)--(4.5,-1.12);
\draw[wire] (4.21,-1.8299999999999998)--(4.5,-1.91);
\draw[wire] (4.21,-2.62)--(4.5,-2.7);
\draw[draw=TransportPlum,line width=1.4pt] (2.2,-1.3)--(3.2,-0.1);
\draw[draw=TransportPlum,line width=1.4pt] (2.2,-1.3)--(3.2,-0.73);
\draw[draw=TransportPlum,line width=1.4pt] (2.2,-1.3)--(3.2,-1.36);
\draw[draw=TransportPlum,line width=1.4pt] (2.2,-1.3)--(3.2,-1.99);
\draw[draw=TransportPlum,line width=1.4pt] (2.2,-1.3)--(3.2,-2.62);
\draw[draw=TransportPlum,line width=1.4pt] (2.2,-1.3)--(3.2,-3.25);
\node[inbit] at (0.2,0) {$x_1$};
\node[inbit] at (0.2,-0.6) {$\bar x_1$};
\node[inbit] at (0.2,-1.2) {$x_2$};
\node[inbit] at (0.2,-1.8) {$\bar x_2$};
\node[inbit] at (0.2,-2.7) {$x_n$};
\node[inbit] at (0.2,-3.3) {$\bar x_n$};
\node[orgate] at (1.2,-0.45) {$\vee$};
\node[orgate] at (1.2,-1.25) {$\vee$};
\node[orgate] at (1.2,-2.05) {$\vee$};
\node[orgate] at (1.2,-2.85) {$\vee$};
\node[andgate] at (2.2,0.02) {$\wedge$};
\node[andgate] at (2.2,-0.64) {$\wedge$};
\node[andgate,draw=TransportPlum,line width=1.5pt] at (2.2,-1.3) {$\wedge$};
\node[andgate] at (2.2,-1.96) {$\wedge$};
\node[andgate] at (2.2,-2.62) {$\wedge$};
\node[andgate] at (2.2,-3.28) {$\wedge$};
\node[orgate] at (3.2,-0.1) {$\vee$};
\node[orgate] at (3.2,-0.73) {$\vee$};
\node[orgate] at (3.2,-1.36) {$\vee$};
\node[orgate] at (3.2,-1.99) {$\vee$};
\node[orgate] at (3.2,-2.62) {$\vee$};
\node[orgate] at (3.2,-3.25) {$\vee$};
\node[andgate] at (4.5,-0.33) {$\wedge$};
\node[andgate] at (4.5,-1.12) {$\wedge$};
\node[andgate] at (4.5,-1.91) {$\wedge$};
\node[andgate] at (4.5,-2.7) {$\wedge$};
\node[orgate] at (5.5,-0.08) {$\vee$};
\node[orgate] at (5.5,-0.71) {$\vee$};
\node[orgate] at (5.5,-1.34) {$\vee$};
\node[orgate,draw=TransportTeal,line width=1.5pt] at (5.5,-1.97) {$\vee$};
\node[orgate] at (5.5,-2.6) {$\vee$};
\node[orgate] at (5.5,-3.23) {$\vee$};
\node[andgate] at (6.55,-1.65) {$\wedge$};
\node at (.2,-2.26) {$\vdots$};\node at (3.88,-1.72) {$\cdots$};\draw[wire] (6.76,-1.65)--(7,-1.65);
\end{scope}
\begin{scope}[shift={(8.3,0)}]
\node[font=\small] at (3.5,.55) {$\AC^{0}$};
\draw[wire] (0.2,0)--(1.2,-0.45);
\draw[wire] (0.2,-0.6)--(1.2,-1.25);
\draw[wire] (0.2,-1.2)--(1.2,-0.45);
\draw[wire] (0.2,-1.2)--(1.2,-2.05);
\draw[wire] (0.2,-1.8)--(1.2,-0.45);
\draw[wire] (0.2,-1.8)--(1.2,-1.25);
\draw[wire] (0.2,-2.7)--(1.2,-1.25);
\draw[wire] (0.2,-2.7)--(1.2,-2.05);
\draw[wire] (0.2,-2.7)--(1.2,-2.85);
\draw[wire] (0.2,-3.3)--(1.2,-2.05);
\draw[wire] (0.2,-3.3)--(1.2,-2.85);
\draw[wire] (1.2,-0.45)--(2.2,0.02);
\draw[wire] (1.2,-0.45)--(2.2,-1.3);
\draw[wire] (1.2,-1.25)--(2.2,-0.64);
\draw[wire] (1.2,-1.25)--(2.2,-2.62);
\draw[wire] (1.2,-2.05)--(2.2,0.02);
\draw[wire] (1.2,-2.05)--(2.2,-1.96);
\draw[wire] (1.2,-2.05)--(2.2,-3.28);
\draw[wire] (1.2,-2.85)--(2.2,-1.3);
\draw[wire] (1.2,-2.85)--(2.2,-2.62);
\draw[wire] (1.2,-2.85)--(2.2,-3.28);
\draw[wire] (2.2,0.02)--(3.2,-0.1);
\draw[wire] (2.2,-0.64)--(3.2,-0.1);
\draw[wire] (2.2,-0.64)--(3.2,-1.99);
\draw[wire] (2.2,-1.96)--(3.2,-0.1);
\draw[wire] (2.2,-1.96)--(3.2,-2.62);
\draw[wire] (2.2,-2.62)--(3.2,-0.73);
\draw[wire] (2.2,-2.62)--(3.2,-3.25);
\draw[wire] (2.2,-3.28)--(3.2,-1.36);
\draw[wire] (2.2,-3.28)--(3.2,-3.25);
\draw[wire] (4.5,-0.33)--(5.5,-0.08);
\draw[wire] (4.5,-0.33)--(5.5,-1.34);
\draw[wire] (4.5,-1.12)--(5.5,-0.71);
\draw[draw=TransportTeal,line width=1.4pt] (4.5,-1.12)--(5.5,-1.97);
\draw[wire] (4.5,-1.91)--(5.5,-1.34);
\draw[draw=TransportTeal,line width=1.4pt] (4.5,-1.91)--(5.5,-1.97);
\draw[wire] (4.5,-2.7)--(5.5,-2.6);
\draw[wire] (4.5,-2.7)--(5.5,-3.23);
\draw[draw=TransportTeal,line width=1.4pt] (4.5,-0.33)--(5.5,-1.97);
\draw[draw=TransportTeal,line width=1.4pt] (4.5,-2.7)--(5.5,-1.97);
\draw[wire] (5.5,-0.08)--(6.55,-1.65);
\draw[wire] (5.5,-0.71)--(6.55,-1.65);
\draw[wire] (5.5,-1.34)--(6.55,-1.65);
\draw[wire] (5.5,-1.97)--(6.55,-1.65);
\draw[wire] (5.5,-2.6)--(6.55,-1.65);
\draw[wire] (5.5,-3.23)--(6.55,-1.65);
\draw[wire] (3.2,-0.1)--(3.49,-0.25);
\draw[wire] (3.2,-0.73)--(3.49,-0.88);
\draw[wire] (3.2,-1.36)--(3.49,-1.51);
\draw[wire] (3.2,-1.99)--(3.49,-2.14);
\draw[wire] (3.2,-2.62)--(3.49,-2.77);
\draw[wire] (3.2,-3.25)--(3.49,-3.4);
\draw[wire] (4.21,-0.25)--(4.5,-0.33);
\draw[wire] (4.21,-1.04)--(4.5,-1.12);
\draw[wire] (4.21,-1.8299999999999998)--(4.5,-1.91);
\draw[wire] (4.21,-2.62)--(4.5,-2.7);
\draw[draw=TransportPlum,line width=1.4pt] (2.2,-1.3)--(3.2,-0.1);
\draw[draw=TransportPlum,line width=1.4pt] (2.2,-1.3)--(3.2,-0.73);
\draw[draw=TransportPlum,line width=1.4pt] (2.2,-1.3)--(3.2,-1.36);
\draw[draw=TransportPlum,line width=1.4pt] (2.2,-1.3)--(3.2,-1.99);
\draw[draw=TransportPlum,line width=1.4pt] (2.2,-1.3)--(3.2,-2.62);
\draw[draw=TransportPlum,line width=1.4pt] (2.2,-1.3)--(3.2,-3.25);
\node[inbit] at (0.2,0) {$x_1$};
\node[inbit] at (0.2,-0.6) {$\bar x_1$};
\node[inbit] at (0.2,-1.2) {$x_2$};
\node[inbit] at (0.2,-1.8) {$\bar x_2$};
\node[inbit] at (0.2,-2.7) {$x_n$};
\node[inbit] at (0.2,-3.3) {$\bar x_n$};
\node[orgate] at (1.2,-0.45) {$\vee$};
\node[orgate] at (1.2,-1.25) {$\vee$};
\node[orgate] at (1.2,-2.05) {$\vee$};
\node[orgate] at (1.2,-2.85) {$\vee$};
\node[andgate] at (2.2,0.02) {$\wedge$};
\node[andgate] at (2.2,-0.64) {$\wedge$};
\node[andgate,draw=TransportPlum,line width=1.5pt] at (2.2,-1.3) {$\wedge$};
\node[andgate] at (2.2,-1.96) {$\wedge$};
\node[andgate] at (2.2,-2.62) {$\wedge$};
\node[andgate] at (2.2,-3.28) {$\wedge$};
\node[orgate] at (3.2,-0.1) {$\vee$};
\node[orgate] at (3.2,-0.73) {$\vee$};
\node[orgate] at (3.2,-1.36) {$\vee$};
\node[orgate] at (3.2,-1.99) {$\vee$};
\node[orgate] at (3.2,-2.62) {$\vee$};
\node[orgate] at (3.2,-3.25) {$\vee$};
\node[andgate] at (4.5,-0.33) {$\wedge$};
\node[andgate] at (4.5,-1.12) {$\wedge$};
\node[andgate] at (4.5,-1.91) {$\wedge$};
\node[andgate] at (4.5,-2.7) {$\wedge$};
\node[orgate] at (5.5,-0.08) {$\vee$};
\node[orgate] at (5.5,-0.71) {$\vee$};
\node[orgate] at (5.5,-1.34) {$\vee$};
\node[orgate,draw=TransportTeal,line width=1.5pt] at (5.5,-1.97) {$\vee$};
\node[orgate] at (5.5,-2.6) {$\vee$};
\node[orgate] at (5.5,-3.23) {$\vee$};
\node[andgate] at (6.55,-1.65) {$\wedge$};
\node at (.2,-2.26) {$\vdots$};\node at (3.88,-1.72) {$\cdots$};\draw[wire] (6.76,-1.65)--(7,-1.65);
\end{scope}
\end{tikzpicture}}
\caption{Classical shallow circuits. Teal highlights bounded fan-in in $\NC^{0}$ and unbounded fan-in in $\AC^{0}$. The purple wires in both panels show one gate feeding many later gates. Classical fan-out is free and unbounded in both models. Circles labeled $\wedge$ and $\vee$ are AND and OR gates.}
\label{fig:classical-circuits}
\end{figure}
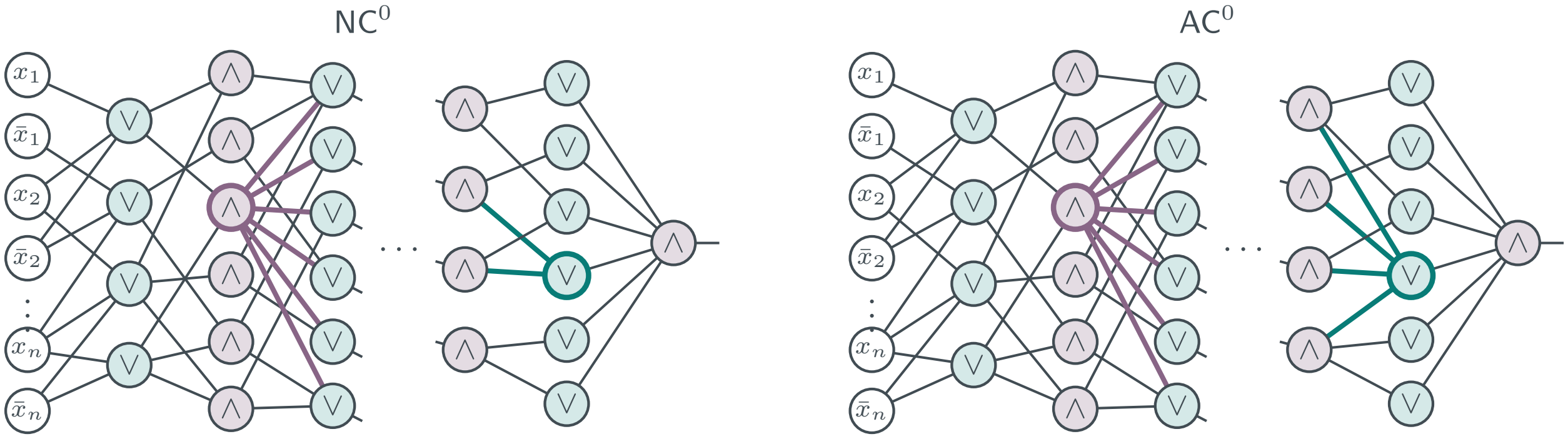

Unfortunately, strong lower bounds for unrestricted Boolean circuits remain out of reach with existing techniques. This has motivated the study of \emph{restricted} circuit models, where constraints on circuit depth and the available gate set provide additional structure for proving lower bounds. Some of the strongest known circuit lower bounds have been established in the regime of where depth is constant and certain global operations are permitted. Two key properties distinguishing these models are the \emph{fan-in} of a gate (the number of inputs it receives) and the \emph{fan-out} of a wire (the number of copies it feeds out). A natural starting point for studying constant-depth computation is to restrict gates to bounded fan-in, giving rise to the circuit class $\NC^0$, as illustrated on the left of Figure~\ref{fig:classical-circuits}. 

Relaxing the bounded fan-in restriction gives rise to $\AC^0$, as illustrated on the right of Figure~\ref{fig:classical-circuits}, where individual gates may depend on arbitrarily many bits from earlier in the circuit. One can further increase the computational power of these circuits by allowing more expressive unbounded-fan-in gates, such as modular counting and threshold gates. This leads to a hierarchy of constant-depth circuit classes that have played a central role in the development of circuit lower-bound techniques.

\begin{definition}[Classical Circuit Classes]
\label{def:classical_circuit_classes}
\label{def:modular_threshold_classes}
We consider families of polynomial-size Boolean circuits indexed by the input length $n$, whose depth is bounded independently of $n$. The following circuit classes are distinguished by their available gate sets:
\begin{itemize}
    \item $\NC^0$ consists of circuits with bounded-fan-in $\AND$ and $\OR$ gates, together with $\NOT$ gates.

    \item $\AC^0$ consists of circuits with unbounded-fan-in $\AND$ and $\OR$ gates, together with $\NOT$ gates.

    \item $\AC^0[p]$ extends $\AC^0$ with unbounded-fan-in modulo-$p$ gates, where $p$ is a fixed prime. A modulo-$p$ gate tests whether the Hamming weight of its input is divisible by $p$. In particular, $\AC^0[2]$ is equivalent to augmenting $\AC^0$ with Parity gates.

    \item $\mathsf{ACC}^0$ generalizes $\AC^0[p]$ by allowing modulo gates with an arbitrary fixed modulus, not necessarily prime.

    \item $\TC^0$ extends $\AC^0$ with unbounded-fan-in threshold gates, which test whether the Hamming weight of their input is at least a specified threshold.
\end{itemize}
All of these models allow unrestricted fan-out, meaning that any input bit or intermediate value can be used by arbitrarily many subsequent gates at no additional depth cost.
\end{definition}

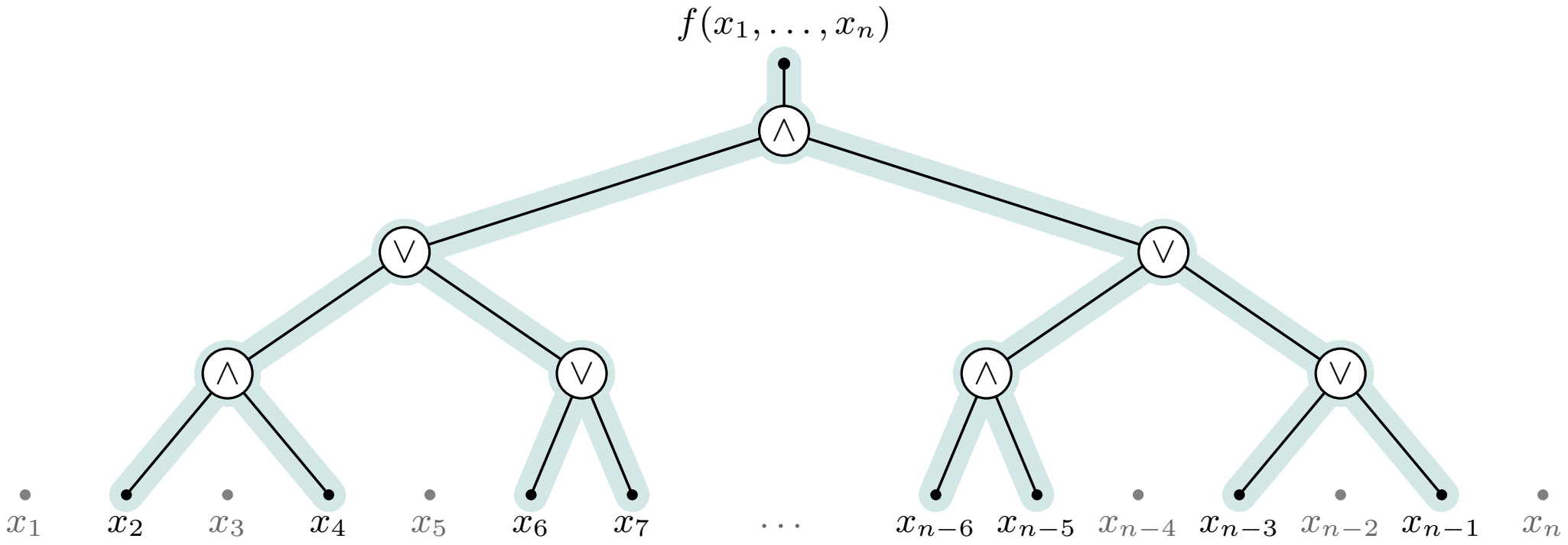
\begin{figure}[!h]
  \centering
  % A single output depends on eight inputs interspersed among n bits.
% The omitted middle inputs are represented by an ellipsis.
\begingroup
\providecolor{TransportTeal}{HTML}{087C77}
\begin{tikzpicture}[
  x=1.25cm,y=1cm,
  nc gate/.style={circle,draw=black,line width=.6pt,fill=white,
    minimum size=.43cm,inner sep=0pt,font=\small},
  nc wire/.style={draw=black,line width=.65pt},
  nc cone/.style={draw=TransportTeal!18,line width=8.5pt,
    line cap=round,line join=round}
]
  \foreach \i in {1,...,16}
    \coordinate (x\i) at ({.7*(\i-1)},0);
  \coordinate (a1) at (1.4,1.05);
  \coordinate (a2) at (3.85,1.05);
  \coordinate (a3) at (6.65,1.05);
  \coordinate (a4) at (9.1,1.05);
  \coordinate (b1) at (2.625,2.10);
  \coordinate (b2) at (7.875,2.10);
  \coordinate (c) at (5.25,3.15);
  \coordinate (out) at (5.25,3.73);
  \def\ncedges{x2/a1,x4/a1,x6/a2,x7/a2,x10/a3,x11/a3,
    x13/a4,x15/a4,a1/b1,a2/b1,a3/b2,a4/b2,b1/c,b2/c,c/out}

  % Highlight the actual dependencies, leaving skipped inputs unshaded.
  \foreach \ncu/\ncv in \ncedges
    \draw[nc cone] (\ncu) -- (\ncv);
  \foreach \g in {a1,a2,a3,a4,b1,b2,c}
    \fill[TransportTeal!18] (\g) circle (.29cm);
  \foreach \ncu/\ncv in \ncedges
    \draw[nc wire] (\ncu) -- (\ncv);

  \foreach \i/\op in {1/\wedge,2/\vee,3/\wedge,4/\vee}
    \node[nc gate] at (a\i) {$\op$};
  \node[nc gate] at (b1) {$\vee$};
  \node[nc gate] at (b2) {$\vee$};
  \node[nc gate] at (c) {$\wedge$};

  \foreach \i/\label in {1/1,3/3,5/5,12/{n-4},14/{n-2},16/n}{
    \fill[black!50] (x\i) circle (1.35pt);
    \node[below=5pt,font=\small,text=black!60,inner sep=0pt]
      at (x\i) {$x_{\label}$};
  }
  \foreach \i/\label in {2/2,4/4,6/6,7/7,10/{n-6},11/{n-5},13/{n-3},15/{n-1}}{
    \fill (x\i) circle (1.35pt);
    \node[below=5pt,font=\small,inner sep=0pt] at (x\i) {$x_{\label}$};
  }
  \node[font=\small,text=black!60,inner sep=0pt] at (5.25,-.28)
    {$\cdots$};
  \fill (out) circle (1.5pt);
  \node[above=5pt,font=\small,inner sep=0pt] at (out)
    {$f(x_1,\ldots,x_n)$};
\end{tikzpicture}
\endgroup
  \caption{The shaded light cone of a depth-$d$, fan-in-two circuit
  contains at most $2^d$ inputs.}
  \label{fig:classical-lightcone}
\end{figure}

The distinction between bounded and unbounded fan-in fundamentally changes the nature of circuit lower-bound arguments. For $\NC^0$, establishing computational limitations is relatively straightforward. If each gate receives at most two inputs, tracing the dependencies of an output backward through a depth-$d$ circuit reveals that it can depend on at most $2^d$ input bits. Consequently, $\NC^0$ circuits cannot compute functions such as $\AND_n$, $\OR_n$, or $\Parity_n$, which depend on all $n$ input bits. This reasoning is an example of a \emph{lightcone} argument, illustrated in Figure~\ref{fig:classical-lightcone}. In $\AC^0$, however, a single unbounded-fan-in gate can depend on all $n$ input bits, rendering this argument ineffective and necessitating more sophisticated lower-bound techniques.

The first major breakthroughs in understanding the limitations of
$\AC^0$ came in the early 1980s, when Furst, Saxe, and Sipser and,
independently, Ajtai proved that
$\Parity\notin\AC^0$~\cite{FSS,Ajtai}. Building on these results,
Yao established stronger lower bounds in 1985, followed by
H{\aa}stad's celebrated switching lemma in 1986~\cite{Yao,Hastad86}.
The latter yielded an essentially optimal bound, showing that any
depth-$d$ $\AC$ circuit computing $\Parity_n$ requires size
$\exp\bigl(\Omega(n^{1/(d-1)})\bigr)$ for every fixed $d\geq 2$.
The central technique underlying these results is that of
\emph{random restrictions}, in which a subset of input bits is fixed
to randomly chosen values. The key insight is that small $\AC^0$
circuits tend to simplify under such restrictions. In particular,
H{\aa}stad's switching lemma shows that, with high probability under
a suitable random restriction, certain subcircuits can be represented
by shallow decision trees. By successively simplifying the layers
of a circuit, one can ultimately reduce the entire computation to
a shallow decision tree while leaving sufficiently many input
variables unfixed. Since Parity depends on every remaining variable,
it cannot be computed by a decision tree whose depth is smaller
than the number of remaining variables.

Beyond establishing circuit lower bounds, random restrictions also
revealed important structural properties of shallow circuits. In
particular, Linial, Mansour, and Nisan showed that functions computed
by small $\AC^0$ circuits have most of their Fourier weight
concentrated on low-degree characters~\cite{LMN93}. For polynomial-size
circuits, this implies that a polynomial of polylogarithmic degree
suffices to approximate the computed function to inverse-polynomial
mean-square error under the uniform distribution. This structural
characterization not only provides another route to Parity lower
bounds, but also yields a quasipolynomial-time learning algorithm
for $\AC^0$ and rules out computation of cryptographically secure pseudorandom
functions in $\AC^0$. Subsequent work has further sharpened the
corresponding decision-tree, correlation, and Fourier concentration
bounds~\cite{BIS12,Hastad14,Tal17}.

A natural question arising from the Parity lower bound is how much
additional computational power is gained by augmenting $\AC^0$ with
Parity gates themselves, giving rise to the class $\AC^0[2]$, or,
more generally, with modulo-$p$ gates for a fixed prime $p$, giving
rise to $\AC^0[p]$. In 1987, Razborov and Smolensky developed a new
algebraic approach to proving lower bounds against these circuits,
based on approximation by low-degree polynomials over finite
fields~\cite{razborov1987lower,Smolensky}. For distinct primes $p$
and $q$, their results imply that $\mathsf{Mod}_q\notin\AC^0[p]$.
They also establish exponential-size lower bounds for computing
Majority in $\AC^0[p]$ at every fixed depth. Thus, while adding
Parity gates strictly increases the computational power of $\AC^0$,
it does not recover the full power of threshold circuits, yielding the strict inclusions
$\AC^0\subsetneq\AC^0[p]\subsetneq\TC^0$ for every fixed prime $p$.

Despite these successes, extending lower-bound techniques to more
powerful circuit classes has proven considerably more challenging.
In particular, the \emph{natural-proofs barrier} of Razborov and
Rudich~\cite{RazborovRudich} shows that, under suitable cryptographic
assumptions, a broad class of lower-bound techniques cannot establish
strong lower bounds even against $\TC^0$. Together, these developments
illustrate two important themes in circuit complexity. The study of
restricted circuit models can reveal structural properties with
applications well beyond individual lower bounds, yet even seemingly
modest extensions of these models can necessitate fundamentally new
mathematical techniques. Both themes provide a natural motivation
for the study of shallow quantum circuits, to which we now turn.

\subsection{Quantum Circuit Complexity}
\label{sec:quantum_circuit_complexity}
\label{sec:quantum-model}

Extending the classical circuit complexity framework to quantum computation 
requires some care in defining both the circuit models and their 
computational tasks. Throughout this exposition, we consider quantum 
circuits acting on $n$ input qubits and $a$ auxiliary qubits, or 
\emph{ancillae}, initialized to $\ket{0^a}$. We write $N=n+a$ for the 
total number of qubits and, unless otherwise stated, allow polynomially 
many gates and ancillae in $n$. Gates within a given layer act on 
disjoint sets of qubits, and we refer to the set of qubits on which 
a gate acts nontrivially as its \emph{support}. All our circuit models 
permit arbitrary single-qubit gates but no intermediate measurements. 
For convenience, we count only layers of multi-qubit gates toward 
circuit depth.

To compute a Boolean function $f:\{0,1\}^n\to\{0,1\}$, a quantum 
circuit receives a single copy of the classical input, encoded as 
$\ket{x}$, and its answer is obtained by measuring a designated 
output qubit in the computational basis. We refer to the computation 
as \emph{exact} if the correct answer is obtained with probability 
one, and as \emph{bounded-error} if it is obtained with probability 
at least $2/3$, on every input (or every promised input for a promise 
problem). In this model, which we refer to as \emph{measured-output 
computation}, no constraints are imposed on the remaining output 
registers. A stronger notion is that of \emph{clean computation}, 
in which a circuit $C$ implements a unitary $U$ while returning 
its ancillae to their initial state, i.e.,
$C\bigl(\ket{\psi}\ket{0^a}\bigr)
    = (U\ket{\psi})\ket{0^a}$
for every input state $\ket{\psi}$. In particular, a clean 
implementation of a Boolean function $f$ realizes its reversible 
counterpart, $U_f\ket{x,b}=\ket{x,b\oplus f(x)}$. Similarly, a state 
preparation procedure is clean if all additional work qubits are 
returned to zero.

\input{figs/qnc_qac_qacf_circuits}

As in the classical setting, a natural starting point for studying 
constant-depth quantum computation is to restrict gates to bounded 
width, giving rise to the class $\QNC^0$, illustrated in the left 
panel of Figure~\ref{fig:circuit-classes}. Relaxing this restriction 
by allowing quantum analogues of unbounded-fan-in AND and threshold 
gates gives rise to increasingly powerful models of quantum 
computation. These are the natural quantum counterparts of several 
classical circuit classes introduced in the preceding subsection.

\begin{definition}[Quantum Circuit Classes]
\label{def:quantum_circuit_classes}
The following classes consist of polynomial-size, constant-depth 
quantum circuits:
\begin{itemize}
    \item $\QNC^0$ consists of circuits with arbitrary gates of 
    constant width, or equivalently, arbitrary single-qubit and 
    two-qubit gates.

    \item $\QAC^0$ consists of circuits with arbitrary single-qubit 
    gates and generalized Toffoli gates of unbounded width.

    \item $\mathsf{QTC}^0$ consists of circuits with arbitrary 
    single-qubit gates and reversible threshold gates of 
    unbounded width.
\end{itemize}
\end{definition}

\begin{figure}[!h]
  \centering
  % Two disjoint CZ layers, with one-qubit gates throughout all three local layers.
% Displayed rows 1,...,4 and n-3,...,n have omitted middle wires.
% The selected output is exactly f(x)=x_3 xor x_{n-3} xor x_{n-2} xor x_n.
\begingroup
\providecolor{TransportTeal}{HTML}{087C77}
\begin{tikzpicture}[
  x=1cm,y=1cm,
  qc wire/.style={draw=black!50,line width=.55pt},
  qc active/.style={draw=black,line width=.65pt},
  qc local/.style={draw=black,line width=.6pt,fill=white,
    minimum size=.36cm,inner sep=0pt,font=\scriptsize},
  qc cone/.style={draw=TransportTeal!18,line width=8.5pt,
    line cap=butt,line join=round}
]
  \foreach \i/\y in {1/0,2/-.55,3/-1.10,4/-1.65,5/-2.75,6/-3.30,7/-3.85,8/-4.40}
    \coordinate (q\i) at (0,\y);

  \draw[qc cone] ([xshift=3.9cm]q6) -- ([xshift=6.2cm]q6);
  \foreach \i in {5,6}
    \draw[qc cone] ([xshift=1.7cm]q\i) -- ([xshift=3.9cm]q\i);
  \foreach \i in {3,5,6,8}
    \draw[qc cone] (q\i) -- ([xshift=1.7cm]q\i);
  \foreach \x/\a/\b in {1.7/3/5,1.7/6/8,3.9/5/6}
    \draw[qc cone] ([xshift=\x cm]q\a) -- ([xshift=\x cm]q\b);

  \foreach \i in {1,...,8}
    \draw[qc wire] (q\i) -- ([xshift=6.2cm]q\i);
  \draw[qc active] ([xshift=3.9cm]q6) -- ([xshift=6.2cm]q6);
  \foreach \i in {5,6}
    \draw[qc active] ([xshift=1.7cm]q\i) -- ([xshift=3.9cm]q\i);
  \foreach \i in {3,5,6,8}
    \draw[qc active] (q\i) -- ([xshift=1.7cm]q\i);

  \foreach \i/\op in {1/H,2/S,3/S,4/H,5/H,6/H,7/S,8/S}
    \node[qc local] at ([xshift=.6cm]q\i) {$\op$};
  \foreach \i/\op in {1/S,2/H,3/S,4/S,5/H,6/X,7/H,8/S}
    \node[qc local] at ([xshift=2.7cm]q\i) {$\op$};
  \foreach \i/\op in {1/H,2/S,3/S,4/H,5/S,6/H,7/S,8/S}
    \node[qc local] at ([xshift=5.1cm]q\i) {$\op$};

  % Only the dotted wires participate in each two-qubit gate.
  \foreach \x/\a/\b in {1.7/1/2,1.7/3/5,1.7/6/8,3.9/2/3,3.9/5/6}{
    \draw[qc active] ([xshift=\x cm]q\a) -- ([xshift=\x cm]q\b);
    \fill ([xshift=\x cm]q\a) circle (1.9pt);
    \fill ([xshift=\x cm]q\b) circle (1.9pt);
  }
  \foreach \i/\label in {1/1,2/2,4/4,7/{n-1}}
    \node[anchor=east,font=\small,text=black!60,inner sep=0pt]
      at ([xshift=-.18cm]q\i) {$\lvert x_{\label}\rangle$};
  \foreach \i/\label in {3/3,5/{n-3},6/{n-2},8/n}
    \node[anchor=east,font=\small,inner sep=0pt]
      at ([xshift=-.18cm]q\i) {$\lvert x_{\label}\rangle$};
  \foreach \x in {-.5,.6,2.7,5.1,6.2}
    \node[font=\small,text=black!60,inner sep=0pt] at (\x,-2.20)
      {$\vdots$};
  \fill ([xshift=6.2cm]q6) circle (1.5pt);
  \node[anchor=west,font=\small,inner sep=0pt] at ([xshift=6.4cm]q6)
    {$\lvert f(x)\rangle$};
\end{tikzpicture}
\endgroup
  \caption{The shaded backward light cone of $\lvert f(x)\rangle$ reaches
  four input qubits. Paired dots denote CZ gates.}
  \label{fig:qnc-lightcone}
\end{figure}
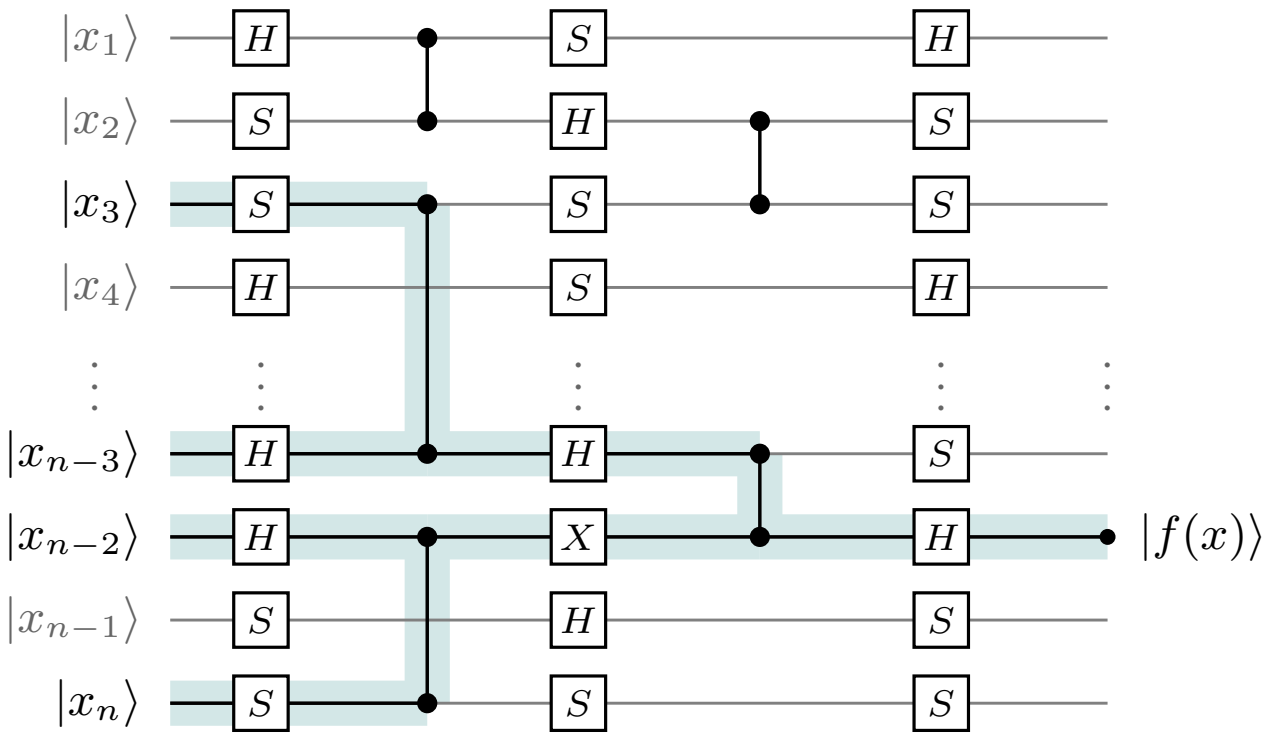

Much like its classical counterpart $\NC^0$, the computational 
power of $\QNC^0$ is severely constrained by the bounded width of 
its gates. In particular, if each gate acts on at most $w=O(1)$ 
qubits, the backward lightcone of any output qubit of a depth-$d$ 
circuit can contain at most $w^d$ input qubits, regardless of the 
number of ancillae, as illustrated in Figure~\ref{fig:qnc-lightcone}. 
Consequently, $\QNC^0$ circuits can compute only Boolean functions 
that depend on $O(1)$ input bits. For single-output Boolean 
computation, $\QNC^0$ and $\NC^0$ therefore have the same 
computational power. However, this limitation does not preclude 
quantum advantage for tasks with multiple outputs. Indeed, 
constant-depth quantum circuits with bounded-width gates have 
been shown to exhibit quantum advantage for relation 
problems~\cite{Bravyi,BWKST19} and distributional 
problems~\cite{bene_watts_parham_2026,Grier2026Quantum}.

To compute Boolean functions that depend on all $n$ input bits in 
constant depth, we must therefore move beyond bounded-width gates, 
just as we did in the classical setting. This gives rise to 
$\QAC^0$, illustrated in the middle panel of 
Figure~\ref{fig:circuit-classes}, where a single gate can act on 
arbitrarily many qubits. The generalized Toffoli gate of $\QAC^0$ 
implements a reversible version of the classical unbounded-fan-in 
$\AND$ operation, acting on $m$ control qubits and one target 
qubit as
\begin{equation}
    T_m\ket{x_1,\ldots,x_m,b}
    =\ket{x_1,\ldots,x_m,b\oplus(x_1\cdots x_m)}.
    \label{eq:intro-toffoli}
\end{equation}
Initializing the target to zero computes the $\AND$ of the control 
bits into a fresh qubit, while a reversible $\OR$ gate can be 
obtained by conjugating with single-qubit $X$ gates. Equivalently, 
conjugating a generalized Toffoli gate by Hadamard gates on its 
target yields a generalized controlled-$Z$ gate, which applies a 
phase of $-1$ precisely when all qubits in its support are in the 
$\ket{1}$ state. These gates are depicted in the middle 
of Figure~\ref{fig:circuit-classes}. Comparing the highlighted 
gates in the left and middle panels illustrates how a single 
$\QAC^0$ gate can bring arbitrarily many input qubits into the 
backward lightcone of an output qubit, overcoming the lightcone 
constraint of $\QNC^0$.

There is, however, a fundamental distinction between $\AC^0$ and 
$\QAC^0$ concerning the treatment of \emph{fan-out}. In classical 
circuits, any bit can be freely reused as an input to arbitrarily 
many gates. In quantum circuits, wires do not branch. Quantum 
circuits must instead explicitly implement the corresponding 
coherent fan-out operation, which copies classical information across 
multiple qubits.

\begin{definition}[Quantum Fan-out]
\label{def:quantum_fanout}
The quantum fan-out gate with $m$ targets and one control is 
defined by
\begin{equation}
    F_m\ket{x_1,\ldots,x_m,b}
    =\ket{x_1\oplus b,\ldots,x_m\oplus b,b}.
    \label{eq:intro-fanout}
\end{equation}
Augmenting $\QNC^0$, $\QAC^0$, and $\mathsf{QTC}^0$ with 
unbounded quantum fan-out gates gives rise to the circuit classes 
$\QNC^0_f$, $\QAC^0_f$, and $\mathsf{QTC}^0_f$, respectively.
\end{definition}
\noindent The right panel of Figure~\ref{fig:circuit-classes} illustrates 
$\QAC^0_f$, where the fan-out gate is depicted as a single control 
connected to multiple $X$ targets. Note that quantum fan-out does not violate the no-cloning 
theorem, as it copies classical information rather than arbitrary 
quantum states.

Thus, while $\QAC^0$ captures the unbounded fan-in of its classical
counterpart $\AC^0$, it is not apriori clear whether it can also
realize unrestricted fan-out. As Moore observed, understanding
the complexity of implementing quantum fan-out is closely tied
to several other fundamental questions about shallow quantum
computation.

\subsection{The Curious Case of $\QAC^0$}
\label{sec:parity_fanout_nekomata}

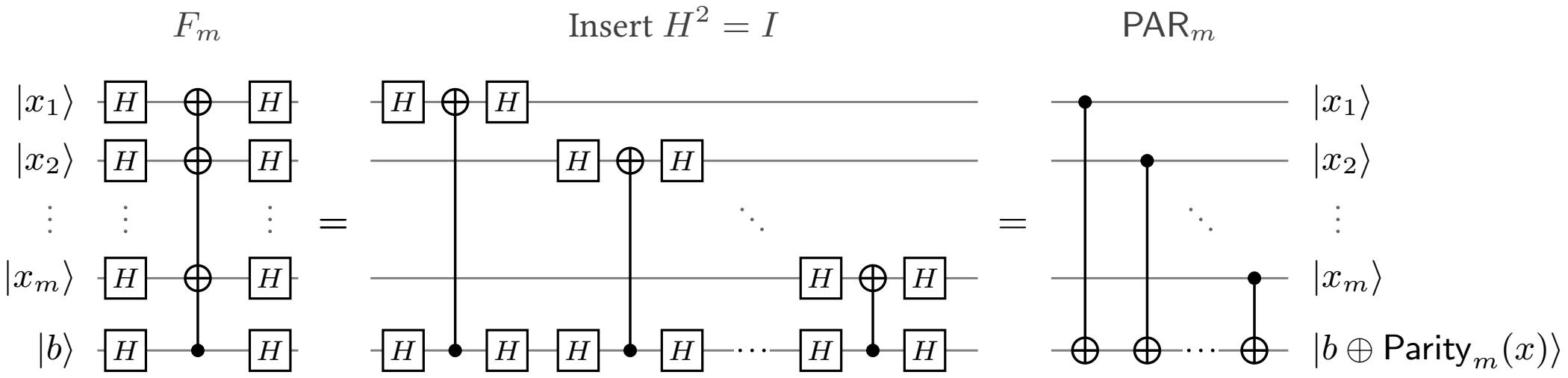
\begin{figure}[!t]
  \centering
  % Requires only \usepackage{tikz} in the preamble.
% Same H-gate styling as the exposition's local-gate diagram:
% black border, white fill, square corners, 0.36 cm, \scriptsize.
% Illustration of H^{\otimes(m+1)} F_m H^{\otimes(m+1)} = PAR_m.
% All three stage headings have the same font, baseline, and color.
\begingroup
\begin{tikzpicture}[
  x=1cm,y=1cm,
  every node/.style={font=\small,text=black,inner sep=0pt},
  fh wire/.style={draw=black!50,line width=.55pt},
  fh cnot/.style={draw=black,line width=.65pt},
  fh h/.style={draw=black,line width=.6pt,fill=white,
    minimum size=.36cm,inner sep=0pt,font=\scriptsize},
  fh equality/.style={font=\normalsize},
  fh heading/.style={font=\small,text=black!75,anchor=base,inner sep=0pt}
]
  \newcommand{\fhH}[2]{%
    \node[fh h] at ({#1},{#2}) {$H$};}
  \newcommand{\fhTarget}[2]{%
    \begin{scope}[shift={(#1,#2)}]
      \draw[fh cnot,fill=white] (0,0) circle[radius=3.2pt];
      \draw[fh cnot] (-3.2pt,0) -- (3.2pt,0);
      \draw[fh cnot] (0,-3.2pt) -- (0,3.2pt);
    \end{scope}}
  \newcommand{\fhCnot}[3]{%
    \draw[fh cnot] (#1,#2) -- (#1,#3);
    \fill[black] (#1,#2) circle[radius=1.7pt];
    \fhTarget{#1}{#3}}
  \newcommand{\fhVdots}[2]{%
    \foreach \dy in {-3pt,0pt,3pt}
      \fill[black!60] ([yshift=\dy]#1,#2) circle[radius=.45pt];}
  \newcommand{\fhDdots}[2]{%
    \foreach \dx/\dy in {-2.5pt/2.5pt,0pt/0pt,2.5pt/-2.5pt}
      \fill[black!60] ([xshift=\dx,yshift=\dy]#1,#2)
        circle[radius=.45pt];}
  \newcommand{\fhHdots}[2]{%
    \fill[white] ([xshift=-4.5pt,yshift=-2pt]#1,#2)
      rectangle ([xshift=4.5pt,yshift=2pt]#1,#2);
    \foreach \dx in {-3pt,0pt,3pt}
      \fill[black] ([xshift=\dx]#1,#2) circle[radius=.45pt];}

  % 1. Compact fan-out, conjugated by H on every wire.
  \foreach \y in {0,-.52,-1.56,-2.20}{
    \draw[fh wire] (0,\y) -- (1.78,\y);
    \fhH{.25}{\y}
    \fhH{1.53}{\y}
  }
  \draw[fh cnot] (.89,0) -- (.89,-2.20);
  \fill[black] (.89,-2.20) circle[radius=1.7pt];
  \foreach \y in {0,-.52,-1.56}{
    \fhTarget{.89}{\y}
  }

  \node[fh heading] at (.89,.58) {$F_m$};

  \foreach \y/\state in {0/{x_1},-.52/{x_2},-1.56/{x_m},-2.20/b}
    \node[anchor=east] at (-.18,\y) {$\vert\state\rangle$};
  \foreach \x in {-.42,.25,1.53}
    \fhVdots{\x}{-1.04}
  \node[fh equality] at (2.09,-1.10) {$=$};

  % 2. Expand the fan-out into CNOTs, insert H^2=I.
  % H boxes are 0.46 cm either side of each CNOT column;
  % the ellipsis is centered in the clear gap between gates.
  \begin{scope}[xshift=2.42cm]
    \foreach \y in {0,-.52,-1.56,-2.20}
      \draw[fh wire] (0,\y) -- (5.38,\y);
    \foreach \x/\y in {.75/0,2.30/-.52,4.45/-1.56}{
      \fhCnot{\x}{-2.20}{\y}
      \fhH{\x-.46}{\y}
      \fhH{\x+.46}{\y}
      \fhH{\x-.46}{-2.20}
      \fhH{\x+.46}{-2.20}
    }
    
    \node[fh heading] at (2.69,.58) {Insert $H^2=I$};
    \fhHdots{3.38}{-2.20}
    \fhDdots{3.38}{-1.04}
  \end{scope}
  \node[fh equality] at (8.11,-1.10) {$=$};

  % 3. Reverse CNOT directions, collecting Parity on the bottom wire.
  \begin{scope}[xshift=8.45cm]
    \foreach \y in {0,-.52,-1.56,-2.20}
      \draw[fh wire] (0,\y) -- (2.10,\y);
    \foreach \x/\y in {.30/0,.85/-.52,1.80/-1.56}{
      \fhCnot{\x}{\y}{-2.20}
    }
    \node[fh heading] at (1.05,.58) {$\mathsf{PAR}_m$};
    \fhHdots{1.325}{-2.20}
    \fhDdots{1.325}{-1.04}
  \end{scope}

  \foreach \y/\state in {0/{x_1},-.52/{x_2},-1.56/{x_m}}
    \node[anchor=west] at (10.75,\y) {$\vert\state\rangle$};
  \fhVdots{10.99}{-1.04}
  \node[anchor=west] at (10.75,-2.20)
    {$\vert b\oplus\mathsf{Parity}_m(x)\rangle$};
\end{tikzpicture}
\endgroup
 \caption{Equivalence of quantum fan-out and Parity under Hadamard conjugation. Hadamards reverse the direction of each CNOT, transforming the shared control of fan-out into the shared target of Parity. The intermediate Hadamards cancel, leaving only two outer layers.}
  \label{fig:fanout-hadamard}
\end{figure}

One of Moore's key observations was that, although Parity and
fan-out have very different computational complexity in the
classical setting, their quantum counterparts are equivalent
up to a simple change of basis~\cite{Moore}. In particular,
the quantum Parity and fan-out gates are equivalent up to Hadamard
conjugation,
\begin{equation}
    H^{\otimes(m+1)}F_mH^{\otimes(m+1)}
    = \mathsf{PAR}_m,
    \qquad
    \mathsf{PAR}_m\ket{x,b}
    = \ket{x,b\oplus\Parity_m(x)}.
\end{equation}
As illustrated in Figure~\ref{fig:fanout-hadamard}, this identity
follows from the fact that conjugating a CNOT by Hadamard gates
on both qubits exchanges its control and target. Thus, determining
whether unbounded fan-out can be implemented in $\QAC^0$,
or equivalently whether $\QAC^0=\QAC^0_f$, reduces to the
question of whether $\Parity\in\QAC^0$.
Moore further established that both tasks are equivalent to
an inherently quantum task, namely the coherent encoding of
a single qubit into a highly entangled state. The following
proposition formalizes this three-way equivalence.

\begin{proposition}[{\cite[Proposition~1]{Moore}}]
\label{prop:moore_equivalence}
    The following tasks are equivalent up to a constant factor in depth and polynomial overhead in size.
    \begin{itemize}
        \item Implementing the Parity unitary $\mathsf{PAR}_m$.
        \item Implementing the Fanout unitary $F_m$.
        \item Implementing a coherent encoding unitary that maps
$\alpha\ket{0}+\beta\ket{1}$ to
$\alpha\ket{0^n}+\beta\ket{1^n}$, using ancillae initialized
to zero, for all amplitudes $\alpha,\beta$.
    \end{itemize}
    All additional work qubits begin and end in $\ket{0}$.
    In particular, any one of these tasks can be implemented
    in $\QAC^0$ if and only if the others can.
\end{proposition}
\noindent To understand the connection to state preparation, recall that the $n$-qubit \emph{GHZ state}, also known as the \emph{CAT state}, is defined as
\begin{equation}
    \ket{\mathsf{GHZ}} = \ket{\Cat_n}
    = \frac{\ket{0^n}+\ket{1^n}}{\sqrt{2}}.
\end{equation}
Preparing this state is straightforward given access to fan-out. Namely, applying $F_{n-1}$ to a $\ket{+}$ control qubit and $n-1$ ancillae initialized to zero gives
\begin{equation}
    F_{n-1}\ket{0^{n-1}}\ket{+}
    = \ket{\Cat_n}.
\end{equation}
More surprisingly, however, the converse also holds. Namely, a unitary that prepares only the fixed, balanced state $\ket{\Cat_n}$ suffices to implement Parity in $\QAC^0$.

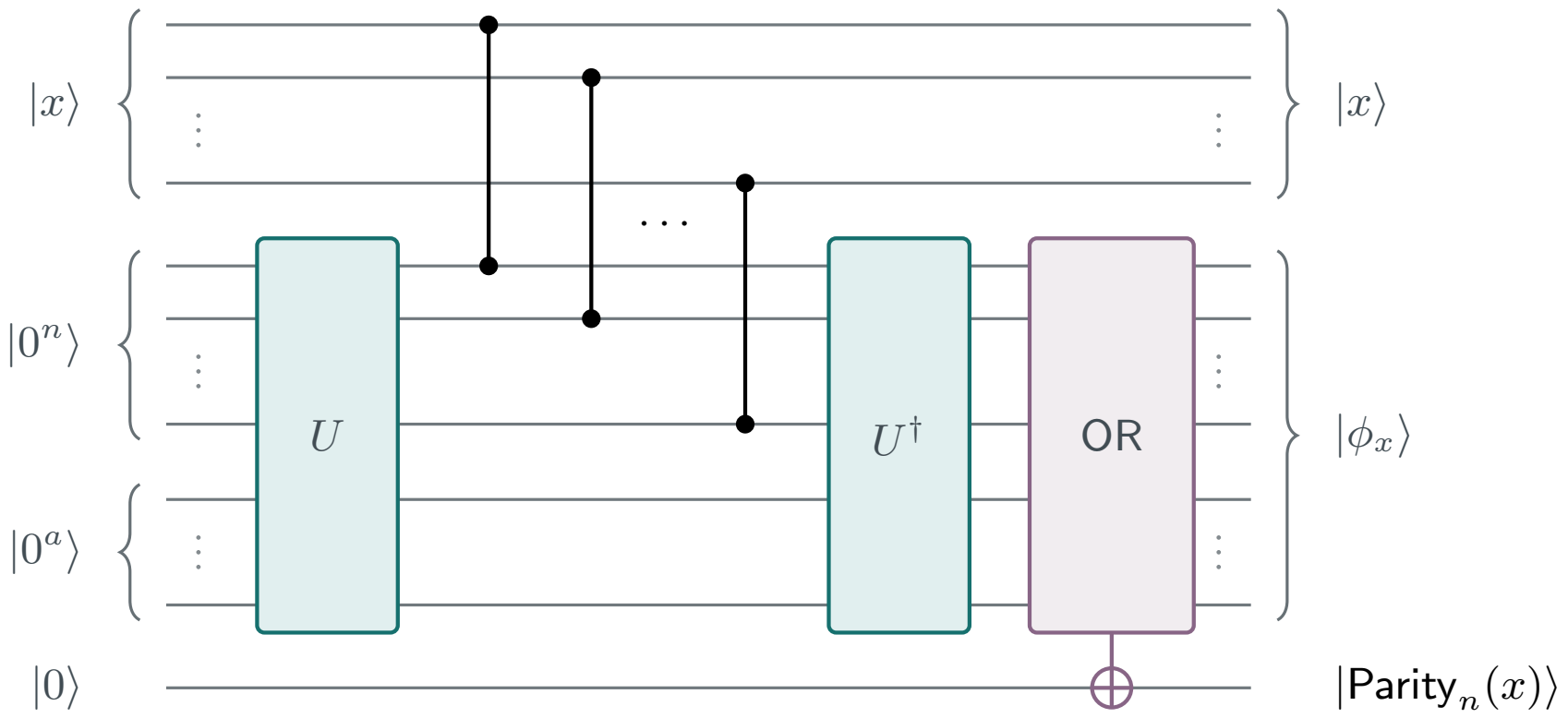
\begin{figure}[!t]
  \centering
  % Requires \usetikzlibrary{decorations.pathreplacing} in the preamble.
% Reuses the exposition's Ink, TransportTeal, and TransportPlum colors.
% Each CZ joins x_i to CAT qubit i. They form one parallel layer;
% the gates are staggered horizontally only to separate their connections.
% U|0^{n+a}> = |Cat_n>|0^a>. The work registers are not uncomputed.
\begingroup
\begin{tikzpicture}[
  x=1.05cm,y=.90cm,
  every node/.style={font=\small,text=Ink,inner sep=0pt},
  mp wire/.style={draw=Ink!75,line width=.6pt},
  mp gate/.style={
    draw=TransportTeal!75!Ink,fill=TransportTeal!12,
    line width=.8pt,rounded corners=1.5pt},
  mp readout/.style={
    draw=TransportPlum,fill=TransportPlum!12,
    line width=.8pt,rounded corners=1.5pt},
  mp phase/.style={draw=TransportPlum,line width=.8pt},
  mp brace/.style={
    draw=Ink!80,line width=.6pt,decorate,
    decoration={brace,amplitude=4pt}}
]
  % Representative wires, with larger gaps between registers.
  \foreach \y in {0,-.42,-1.26,-1.92,-2.34,-3.18,-3.78,-4.62,-5.28}
    \draw[mp wire] (0,\y) -- (7.40,\y);

  % Geometric dots are centered exactly between neighboring wires.
  \foreach \y in {-.84,-2.76,-4.20}
    \foreach \x in {.22,7.18}
      \foreach \dy in {-3pt,0pt,3pt}
        \fill[Ink!65] ([yshift=\dy]\x,\y) circle[radius=.45pt];

  % Input registers.
  \draw[mp brace] (-.18,-1.38) -- (-.18,.12);
  \draw[mp brace] (-.18,-3.30) -- (-.18,-1.80);
  \draw[mp brace] (-.18,-4.74) -- (-.18,-3.66);
  \node[anchor=east] at (-.56,-.63) {$\lvert x\rangle$};
  \node[anchor=east] at (-.56,-2.55) {$\lvert 0^n\rangle$};
  \node[anchor=east] at (-.56,-4.20) {$\lvert 0^a\rangle$};
  \node[anchor=east] at (-.56,-5.28) {$\lvert 0\rangle$};

  % Preparation and inverse preparation span both work registers.
  \foreach \x/\op in {1.10/U,5.00/{U^\dagger}}{
    \draw[mp gate] ({\x-.48},-4.84)
      rectangle ({\x+.48},-1.70);
    \node at (\x,-3.27) {$\op$};
  }

  % Pairwise CZ gates form a single parallel layer.
  \foreach \x/\data/\cat in
    {2.20/0/-1.92,2.90/-.42/-2.34,3.95/-1.26/-3.18}{
    \draw[mp phase,draw=black] (\x,\data) -- (\x,\cat);
    \fill[black] (\x,\data) circle (1.9pt);
    \fill[black] (\x,\cat) circle (1.9pt);
  }
  \node[text=black] at (3.425,-1.59) {$\cdots$};

  % Reversible OR reads all n+a work qubits and toggles the output.
  \draw[mp phase] (6.45,-4.84) -- (6.45,-5.28);
  \draw[mp readout] (5.89,-4.84) rectangle (7.01,-1.70);
  \node at (6.45,-3.27) {$\mathsf{OR}$};
  \coordinate (mp target) at (6.45,-5.28);
  \draw[mp phase,fill=white] (mp target) circle[radius=4pt];
  \draw[mp phase] ([xshift=-4pt]mp target) -- ([xshift=4pt]mp target);
  \draw[mp phase] ([yshift=-4pt]mp target) -- ([yshift=4pt]mp target);

  % Output registers. The work state remains |phi_x>.
  \draw[mp brace] (7.58,.12) -- (7.58,-1.38);
  \draw[mp brace] (7.58,-1.80) -- (7.58,-4.74);
  \node[anchor=west] at (7.96,-.63) {$\lvert x\rangle$};
  \node[anchor=west] at (7.96,-3.27) {$\lvert\phi_x\rangle$};
  \node[anchor=west,text=black] at (7.96,-5.28)
    {$\lvert\mathsf{Parity}_n(x)\rangle$};
\end{tikzpicture}
\endgroup
  \caption{Computing Parity from a CAT-state preparation circuit $U$. A layer of parallel CZ gates encodes the input parity as a relative phase between the two branches of the CAT state. Applying $U^\dagger$ maps the work register to $\ket{0^{n+a}}$ for even parity and to an orthogonal state for odd parity, allowing a final OR gate to extract $\mathsf{Parity}_n(x)$.}
  \label{fig:moore-parity}
\end{figure}

The key idea is to use \emph{phase kickback} to encode Parity in the relative phase between the two branches of a CAT state, as illustrated in Figure~\ref{fig:moore-parity}. To see this, suppose a unitary $U$ prepares $\ket{\Cat_n}$ from the all-zeros state $\ket{0^{n+a}}$, returning its $a$ ancillae to $\ket{0^a}$. We first apply $U$, followed by $n$ parallel CZ gates coupling the input bits $x_1,\ldots,x_n$ to the corresponding cat-state qubits. Since each input $\ket{x_i}$ is a $Z$-eigenstate with eigenvalue $(-1)^{x_i}$, the CZ gates kick back a phase of $(-1)^{x_i}$ onto the $\ket{1^n}$ branch, leaving the work registers in the state
\begin{equation}
    \frac{\ket{0^n}+(-1)^{\Parity_n(x)}\ket{1^n}}{\sqrt{2}}
    \ket{0^a}.
\end{equation}
Thus, Parity is encoded in one of two orthogonal CAT states, which can be distinguished using $U^\dagger$. Indeed, applying $U^\dagger$ maps the even-Parity state back to $\ket{0^{n+a}}$, while the odd-Parity state remains orthogonal to $\ket{0^{n+a}}$. A reversible OR of the work qubits therefore distinguishes the two cases with certainty, writing $\Parity_n(x)$ into an output qubit. This OR can be implemented using a single generalized Toffoli gate and one-qubit $X$ gates. Finally, reversing the preceding computation clears the work registers, yielding a clean implementation of the Parity unitary with only a constant-factor overhead in depth.

These equivalences motivated Moore's conjecture that Parity cannot be computed in $\QAC^0$, or equivalently, that $\QAC^0\neq\QAC^0_f$~\cite[Section~5]{Moore}. More recently, Rosenthal strengthened the connection between Parity and state preparation by introducing a generalization of CAT states, called \emph{nekomata}~\cite{Rosenthal}. An $n$-nekomata is any state of the form
\begin{equation}
    \ket{\mathrm{Neko}_n}
    = \frac{
        \ket{0^n}\ket{\psi_0}
        +\ket{1^n}\ket{\psi_1}
    }{\sqrt{2}},
\end{equation}
where $\ket{\psi_0}$ and $\ket{\psi_1}$ are arbitrary normalized states on an additional register. While the CAT state is a special case with no additional register, nekomata allow the two branches to be entangled with arbitrary ancillary states. Nevertheless, Rosenthal showed that their preparation remains equivalent to computing Parity or fan-out.

\begin{proposition}[{\cite[Theorem~3.1]{Rosenthal}}]
\label{prop:rosenthal_equivalence}
    Preparing an $n$-nekomata from the all-zeros state is equivalent, under $\QAC^0$ reductions, to implementing Parity or fan-out. These reductions also extend to sufficiently accurate approximations, with only a constant-factor loss in the approximation parameters.
\end{proposition}

The intuition follows directly from the preceding CAT-to-Parity reduction. If we replace $U$ in Figure~\ref{fig:moore-parity} with a unitary preparing a nekomata, the parallel CZ gates still encode Parity in the relative sign of its two branches. Crucially, the resulting states remain orthogonal regardless of the ancillary states $\ket{\psi_0}$ and $\ket{\psi_1}$. Thus, allowing arbitrary entangled ancillary states does not make this preparation task easier. This connection will be particularly useful for proving lower bounds, since it allows us to focus on establishing correlations among designated output qubits without imposing any restrictions on the remaining ancillary registers.

\subsection{Quantum Fanout is Powerful}
\label{sec:quantum_fanout_powerful}
As Moore observed, adding quantum fan-out to $\QAC^0$ enables the computation of Parity. This contrasts sharply with classical $\AC^0$, where fan-out is freely available but Parity remains hard. This distinction raises two natural questions about the computational power of quantum fan-out:
\begin{center}
    \emph{What other computations can fan-out enable in constant depth?}

    \emph{What are the limitations of constant-depth circuits with fan-out and local gates?}
\end{center}

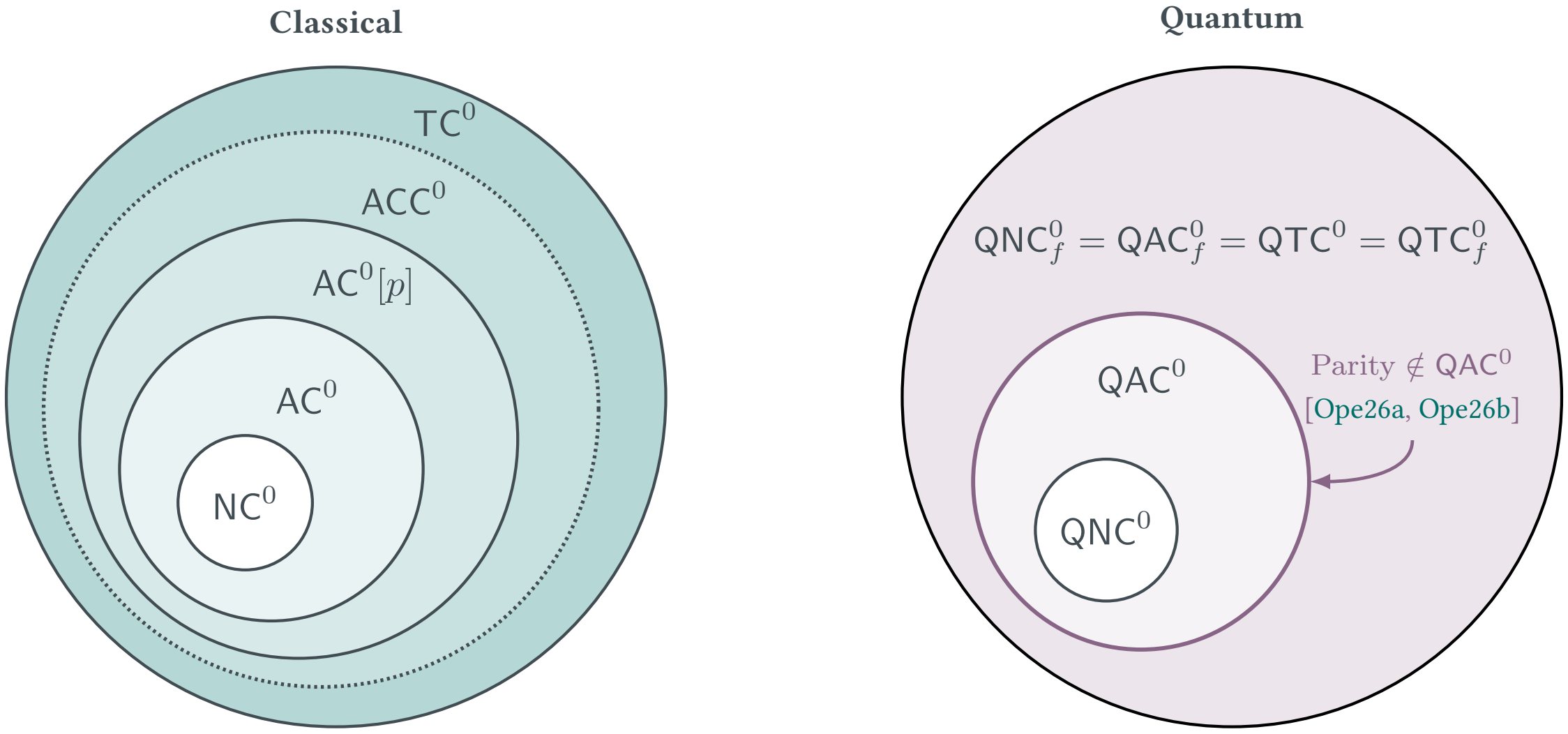
\begin{figure}[!t]
\centering
\begin{tikzpicture}[x=1.18cm,y=1.18cm,>=Latex,
  every node/.style={text=Ink},
  boundary/.style={draw=Ink,line width=.8pt},
  classlabel/.style={font=\normalsize},
  paneltitle/.style={font=\small\bfseries},
  equalities/.style={font=\fontsize{9.5}{11}\selectfont}]
\node[paneltitle] at (0,3.02) {Classical};
\draw[boundary,fill=TransportTeal!30] (0,0) circle (2.65);
% Inclusion is known. Dots mark that strictness is open.
\draw[boundary,densely dotted,line width=1pt,fill=TransportTeal!23]
  (-.12,-.10) circle (2.23);
\draw[boundary,fill=TransportTeal!16] (-.30,-.34) circle (1.76);
\draw[boundary,fill=TransportTeal!9] (-.52,-.58) circle (1.22);
\draw[boundary,fill=white] (-.73,-.85) circle (.54);
\node[classlabel] at (.88,2.23) {$\mathsf{TC}^{0}$};
\node[classlabel] at (.55,1.60) {$\mathsf{ACC}^{0}$};
\node[classlabel] at (.22,.91) {$\AC^{0}[p]$};
\node[classlabel] at (-.23,.00) {$\AC^{0}$};
\node[classlabel] at (-.73,-.85) {$\NC^{0}$};

\node[paneltitle] at (7.2,3.02) {Quantum};
\draw[boundary,draw=black,fill=TransportPlum!16] (7.2,0) circle (2.65);
\node[equalities] at (7.2,1.24)
  {$\QNC^{0}_f=\QAC_f^0=\mathsf{QTC}^{0}=\mathsf{QTC}^{0}_f$};
\node[circle,draw=TransportPlum,line width=1.1pt,fill=TransportPlum!8,
  minimum size=3.186cm,inner sep=0pt,outer sep=0pt] (qacregion) at (6.47,-.68) {};
\draw[boundary,fill=white] (6.19,-1.07) circle (.57);
\node[classlabel] at (6.48,.15) {$\QAC^0$};
\node[classlabel] at (6.19,-1.07) {$\QNC^0$};
\node[font=\footnotesize,align=center,text=TransportPlum,inner sep=1pt]
  (separation) at (8.65,.08)
  {$\mathrm{Parity}\notin\QAC^0$\\[2pt]\cite{OAI,OAIregular}};
\draw[-{Latex[length=2mm]},draw=TransportPlum,line width=.9pt,
  shorten <=3pt]
  (separation.south) to[out=-90,in=0] (qacregion.east);
\end{tikzpicture}
\caption{Classical and quantum constant-depth circuit hierarchies for Boolean decision problems. Classically, the circuit classes form a hierarchy, with the dotted boundary indicating that the strictness of $\ACC^0\subseteq\TC^0$ remains open. In contrast, unrestricted quantum fan-out collapses the quantum hierarchy, $\QNC^0_f=\QAC^0_f=\mathsf{QTC}^0=\mathsf{QTC}^0_f$~\cite{HoyerSpalek,TakahashiTani}. The recent Parity lower bound establishes that $\QAC^0$ is strictly weaker than these fan-out-augmented classes~\cite{OAI,OAIregular}. }
\label{fig:complexity_classes}
\end{figure}

The first question was addressed by Høyer and Špalek in their seminal work \emph{Quantum Fanout is Powerful}~\cite{HoyerSpalek}. They developed techniques for parallelizing quantum operations using fan-out, yielding a remarkable range of constant-depth constructions. In particular, they showed that polynomial-size circuits consisting only of fan-out and bounded-width gates can approximate generalized Toffoli gates to inverse-polynomial error, establishing $\QNC^0_f=\QAC^0_f$ in the bounded-error setting. Subsequently, Takahashi and Tani~\cite{TakahashiTani} constructed an \emph{exact} constant-depth implementation of the generalized OR gate, thereby establishing the collapse of the exact quantum circuit hierarchy with fan-out,
\begin{equation*}
    \QNC^0_f=\QAC^0_f=\mathsf{QTC}^0_f.
\end{equation*}
This stands in sharp contrast to the classical setting, where the corresponding circuit classes form a strict hierarchy, $\NC^0\subsetneq\AC^0\subsetneq\TC^0$. Figure~\ref{fig:complexity_classes} illustrates these relationships, highlighting both the collapse of the quantum hierarchy with fan-out and the recent Parity lower bound separating $\QAC^0$ from its fan-out-augmented counterpart.

The computational power of quantum fan-out extends well beyond simulating generalized Toffoli gates. Høyer and Špalek also developed constant-depth approximations for sorting, arithmetic operations, phase estimation, and the quantum Fourier transform over $\mathbb{Z}/2^n\mathbb{Z}$. Notably, these constructions provide the quantum subroutines needed for Shor's factoring algorithm, implying that a randomized polynomial-time classical algorithm with access to $\QNC^0_f$ circuits can factor integers. Assuming factoring is classically hard, this demonstrates the possibility of quantum advantage in a hybrid model that allows polynomial-time classical processing while restricting quantum computations to constant depth. Their results also have important implications for classical circuit complexity. In particular, the ability to approximate arbitrary threshold functions (including Majority) and modular counting functions allows these circuits to simulate any classical constant-depth threshold circuit, establishing $\AC^0[2]\subseteq\TC^0\subseteq\QAC^0_f$.

This containment also reveals why the second question, concerning the limitations of quantum fan-out, is particularly challenging. Since $\QAC^0_f$ contains $\TC^0$, proving strong lower bounds against $\QAC^0_f$ for Boolean computation would imply corresponding lower bounds against a classical circuit class that has resisted such results for decades. Indeed, even exponential-size lower bounds for unrestricted depth-three threshold circuits remain open. Moreover, as discussed earlier, the \emph{natural-proofs barrier} of Razborov and Rudich~\cite{RazborovRudich} obstructs a broad family of lower-bound techniques under suitable cryptographic assumptions, including the existence of sufficiently secure pseudorandom functions in $\TC^0$. Establishing comparably strong lower bounds against $\QAC^0_f$ would therefore require a major breakthrough in circuit complexity, potentially involving techniques that circumvent this barrier.

These results underscore the significance of Moore's original question. If Parity $\in\QAC^0$, then $\QAC^0=\QAC^0_f$, bringing all of these computational capabilities within reach of $\QAC^0$ without fan-out as a primitive. Nevertheless, even without access to unrestricted fan-out, $\QAC^0$ has proved surprisingly powerful, as demonstrated by a growing body of recent work on $\QAC^0$ upper bounds.

\section{A Historical Overview of $\QAC^0$}
\label{sec:progress}

Over the past three decades, attempts to both prove and disprove
Moore's conjecture have substantially enriched our understanding
of shallow quantum computation. In this section, we survey the
developments that emerged from this research program, from upper
bounds revealing the surprising computational power of $\QAC^0$
to lower bounds uncovering its structural limitations. Along the
way, we highlight connections to quantum state preparation,
learning, and pseudorandomness, illustrating how the study of
Moore's conjecture has led to insights well beyond the original
question. This section is intended to provide historical and
mathematical context and is not a prerequisite for understanding
the proof. Readers primarily interested in the Parity lower bound
may proceed directly to \Cref{sec:transport}.

\subsection{The Surprising Power of $\QAC^0$}
\label{sec:qac0_upper_bounds}

Although the recent OpenAI Parity lower bound rules out unrestricted fan-out in $\QAC^0$, it leaves open how much computational power the class retains without it. A growing body of upper bounds has revealed that $\QAC^0$ can perform a surprisingly broad range of classical and quantum computations.

\paragraph{Limited-Width Fanout.}
A key ingredient underlying many of these upper bounds is $\QAC^0$'s ability to implement fan-out on smaller registers. Interestingly, this capability emerged from attempts to disprove Moore's conjecture, by constructing polynomial-size $\QAC^0$ circuits for Parity. The first major step in this direction came in 2020, when Rosenthal~\cite{Rosenthal} showed that Parity and fan-out could be approximated in constant depth with superpolynomial ancillae.

\begin{theorem}[{\cite[Corollary~1.2]{Rosenthal}}, informal]
\label{thm:rosenthal_upper_bound}
    For every fixed $\delta>0$ and every $0<\epsilon<1$, an $n$-qubit CAT state can be prepared with fidelity at least $1-\epsilon$ by a $\QAC$ circuit of size and total number of qubits
    \begin{equation}
        \exp\!\bigl(O(n^\delta\log(n/\epsilon))\bigr),
    \end{equation}
    with depth depending only on $\delta$. The same resource bounds also suffice to approximate Parity and fan-out.
\end{theorem}
\noindent It may seem surprising that even an exponential-size upper bound was difficult to obtain. After all, every Boolean function has a constant-depth classical circuit of exponential size, constructed by checking all accepting inputs in parallel and taking the OR of the results. The key obstacle is fan-out, since this construction requires distributing each input bit to exponentially many gates. Rosenthal's result demonstrated that this obstacle could nevertheless be overcome for Parity and fan-out in constant depth, provided sufficiently many ancillae were available.

Crucially, while Rosenthal's construction requires superpolynomial ancillae for fan-out on $n$ qubits, it becomes polynomial-size when restricted to polylogarithmically many qubits. Building on this approach, Grier, Morris, and Wu~\cite{GrierMorrisWu} developed an exact amplitude amplification procedure, obtaining constant-depth circuits of exponential size for exact nekomata preparation and Parity computation. More importantly, they showed that polynomial-size $\QAC^0$ circuits can implement fan-out \emph{exactly} on $O(\log^k n)$ qubits for any fixed $k$. This limited form of fan-out has since become a key ingredient in several $\QAC^0$ upper-bounds. 

\paragraph{Quantum State Preparation.}
The search for constant-depth Parity circuits also led to surprising advances in quantum state preparation. Although preparing CAT  or nekomata states is equivalent to computing Parity, the same limitations do not extend to all highly entangled states. An important example is the family of  \emph{Dicke states}, where weight-$k$ Dicke states are defined as uniform superpositions over computational basis strings of Hamming weight $k$,
\begin{equation}
    \ket{D_k^n}
    =\frac{1}{\sqrt{\binom nk}}
      \sum_{|x|=k}\ket{x}.
\end{equation}
The weight-one Dicke state, also known as the $W$ state, is $\ket{W_n}=\ket{D_1^n}
    =\frac{1}{\sqrt n}\sum_{|x|=1}\ket{x}$.
Grier, Morris, and Wu showed that $W$ states can be prepared exactly in $\QAC^0$, a construction that also underlies their many-copy $\TC^0$ simulation~\cite{GrierMorrisWu}. Concurrently, Joshi and Vasconcelos extended this result to every constant-weight Dicke state, while showing that arbitrary-weight Dicke states can be prepared in $\QAC^0_f$~\cite{DickeJV}. Gretta, Gupta, and Joshi subsequently extended the $\QAC^0$ upper bound to every polylogarithmic weight~\cite[Corollary~1.2]{DickeGGJ}.

While these constructions exploit the highly symmetric structure of Dicke states, such symmetry is not necessary for state preparation on small registers. More recently, Gretta, Gupta, and Joshi~\cite{GGJLog} showed that \emph{every} state on $O(\log n)$ qubits can be prepared exactly and cleanly by a polynomial-size $\QAC^0$ circuit.

\begin{figure}[t!]
  \centering
  \begingroup
% Palette shared with the circuit and lightcone figures.
\definecolor{qacInk}{HTML}{414C53}
\definecolor{qacTeal}{HTML}{087C77}
\definecolor{qacPine}{HTML}{2F6D69}
\definecolor{qacMauve}{HTML}{886586}
\definecolor{qacClassical}{HTML}{E9F3F3}
\definecolor{qacQuantum}{HTML}{F0EBF0}
\definecolor{qacQuantumTop}{HTML}{ECE6EC}
\definecolor{qacNeutral}{HTML}{F7F8F8}
\definecolor{qacNeutralRule}{HTML}{849096}
\definecolor{qacBrick}{HTML}{AB6366}
\definecolor{qacRule}{HTML}{D4D9DB}
\hypersetup{hidelinks}

\def\qacClass#1{\mathsf{#1}^{0}}
\def\qacPaper#1#2{\href{#1}{\textcolor{qacPine}{%
  \sffamily\mdseries\fontsize{9}{10}\selectfont[#2]}}}
\def\qacGMW{\qacPaper{https://arxiv.org/abs/2601.03243}{GMW26a}}
\def\qacSW{\qacPaper{https://arxiv.org/abs/2611.34803}{SW26}}
\def\qacOAI{\qacPaper{https://github.com/openai/math/blob/main/preprints/Product-projection-localization-and-the-QAC0-parity-lower-bound-September-24-2026/paper.pdf}{OAI26}}

\tikzset{
  class/.style={
    text=qacInk,draw=qacNeutralRule,fill=qacNeutral,
    rounded corners=2.5pt,line width=.65pt,
    inner xsep=9pt,inner ysep=4.5pt,outer sep=1.4pt,
    minimum height=.64cm,minimum width=1.60cm,
    font=\fontsize{13}{15}\selectfont},
  classical/.style={class,draw=qacPine!75!qacNeutralRule,
    fill=qacClassical},
  quantum/.style={class,draw=qacMauve,fill=qacQuantum},
  topclass/.style={quantum,fill=qacQuantumTop},
  inclusion/.style={-{Stealth[length=5.2pt,width=4.1pt]},
    line width=1.0pt,shorten <=1pt,shorten >=1pt},
  strict/.style={inclusion,draw=qacPine},
  unresolved/.style={inclusion,draw=qacMauve,
    dash pattern=on 3.8pt off 2.8pt},
  incomparable/.style={draw=qacBrick,line width=.85pt,
    dash pattern=on 3.2pt off 2.6pt,
    shorten <=1pt,shorten >=1pt},
  annotation/.style={text=qacInk,inner sep=0pt,
    font=\sffamily\fontsize{10.4}{12}\selectfont},
  legendtext/.style={annotation,font=\sffamily\fontsize{10}{11.5}\selectfont}
}

\par\noindent\resizebox{\linewidth}{!}{%
\begin{tikzpicture}[x=1cm,y=1cm,name prefix=qacLattice-]
  \path[use as bounding box] (0,.60) rectangle (17.60,11.96);

  % Classical classes are teal; quantum classes are plum.
  % The shared base class is neutral.
  \node[class] (base)   at (8.80,2.13) {\(\qacClass{NC}=\qacClass{QNC}\)};
  \node[classical] (ac)  at (4.65,4.05) {\(\qacClass{AC}\)};
  \node[quantum] (qac)   at (12.95,4.05) {\(\qacClass{QAC}\)};
  \node[classical] (mod) at (4.65,6.38) {\(\qacClass{AC}[p]\)};
  \node[classical] (tc)  at (4.65,8.10) {\(\qacClass{TC}\)};
  \node[quantum] (copies) at (8.80,9.61) {\(\qacClass{QAC}\circ\qacClass{NC}\)};
  \node[topclass] (fan) at (8.80,11.20)
    {\(\qacClass{QNC}_f=\qacClass{QAC}_f=\qacClass{QTC}\)};

  % Unbounded AND witnesses strictness on both edges leaving the base.
  \draw[strict] (base) -- (ac);
  \draw[strict] (base) -- (qac);
  \draw[strict] (ac) -- node[midway,annotation,anchor=east,xshift=-6pt]
    {\(\mathsf{MOD}_{p}\) \qacPaper{https://doi.org/10.1145/12130.12132}{H\aa s86}} (mod);
  \draw[strict] (mod) -- node[midway,annotation,anchor=east,xshift=-6pt]
    {Majority \qacPaper{https://www.mathnet.ru/eng/mz4883}{Raz87}\,
     \qacPaper{https://doi.org/10.1145/28395.28404}{Smo87}} (tc);
  \draw[unresolved] (tc) -- node[midway,annotation,anchor=south east,
    xshift=-1pt,yshift=3pt] {Input copies \qacGMW} (copies);
  \draw[strict] (qac) -- node[midway,annotation,anchor=west,xshift=9pt]
    {Parity \qacOAI} (copies);
  \draw[unresolved] (copies) -- (fan);

  % Each label states its paper's direction of noncontainment.
  \draw[incomparable] (mod.east) --
    node[pos=.11,annotation,above right=3pt]
    {\(\qacClass{QAC}\nsubseteq\qacClass{AC}[p]\)\enspace\qacGMW}
    ([yshift=6pt]qac.west);
  \draw[incomparable] (ac.east) --
    node[midway,annotation,below=4pt]
    {\(\qacClass{AC}\nsubseteq\qacClass{QAC}\)\enspace\qacSW} (qac.west);

  % The citations here refer to the equality inside the top vertex.
  \node[annotation,anchor=west,align=left] at ([xshift=6pt]fan.east)
    {\qacPaper{https://theoryofcomputing.org/articles/v001a005/}{H\v{S}05}\enspace
     \qacPaper{https://doi.org/10.1007/s00037-016-0140-0}{TT16}\\[2pt]
     \qacPaper{https://arxiv.org/abs/2411.04953}{GM25}\enspace\qacGMW};

  \draw[qacRule,line width=.45pt] (.74,1.44) -- (16.86,1.44);
  \draw[strict] (1.15,1.00) -- (1.87,1.00);
  \node[legendtext,anchor=west] at (1.98,1.00) {Strict inclusion};
  \draw[unresolved] (5.32,1.00) -- (6.04,1.00);
  \node[legendtext,anchor=west] at (6.15,1.00) {Inclusion which is not known to be strict};
  \draw[incomparable] (13.55,1.00) -- (14.27,1.00);
  \node[legendtext,anchor=west] at (14.38,1.00) {Incomparable};
\end{tikzpicture}%
}\par
\endgroup
  \caption{The current landscape of classical and quantum constant-depth circuit complexity.}
  \label{fig:inclusion-lattice}
\end{figure}
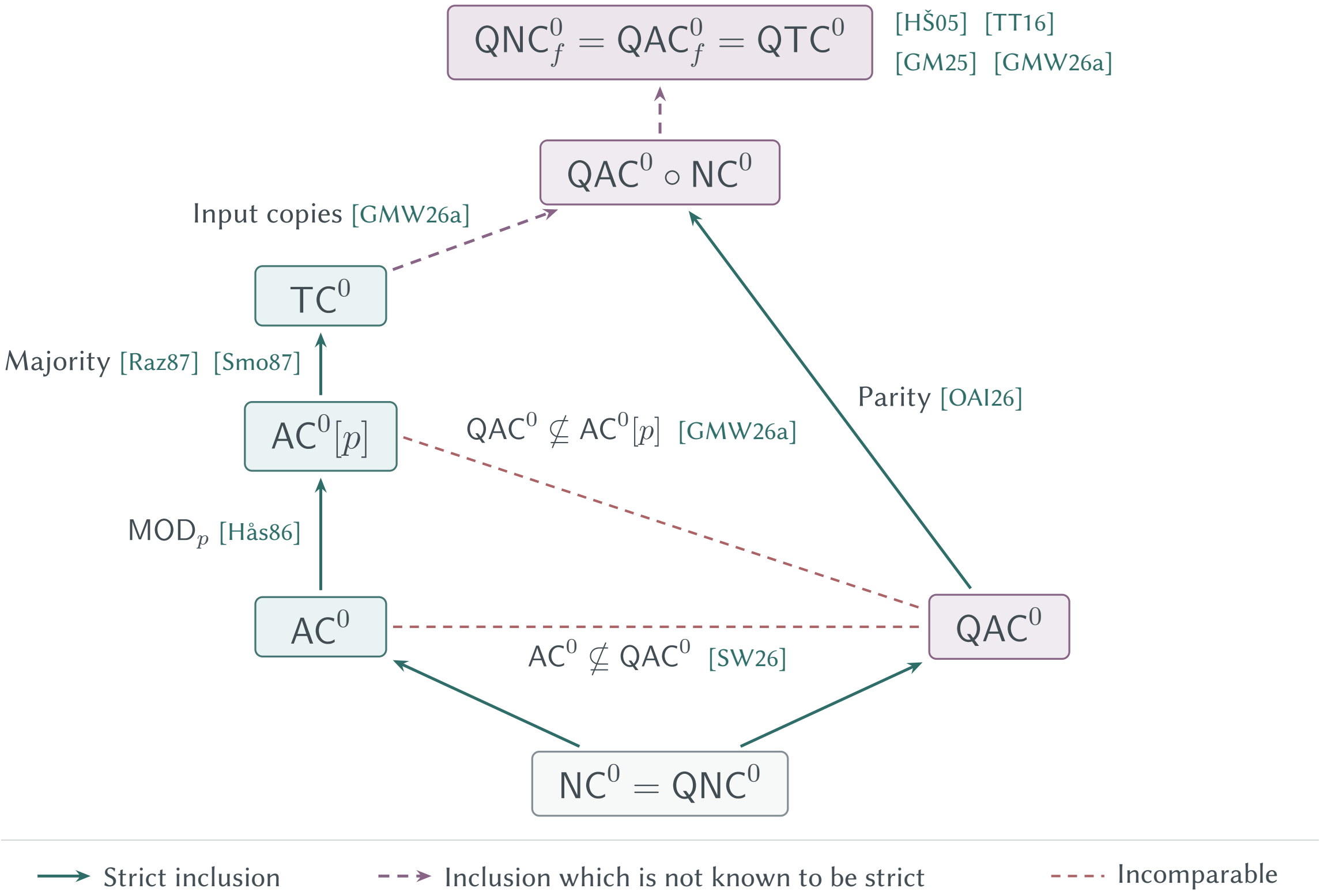

\paragraph{$\QAC^0$ Versus $\AC^0$.}
An important question in shallow circuit complexity is how
$\QAC^0$ compares to its classical counterpart, $\AC^0$.
Recent work, both preceding and building upon the resolution
of Moore's conjecture, has considerably clarified this
relationship. The resulting landscape of classical and
quantum constant-depth circuit complexity is summarized in
\Cref{fig:inclusion-lattice}.

The state-preparation techniques discussed above also have
surprising consequences for Boolean computation.
Building on their exact $W$ state preparation and parallel
amplitude amplification procedures, Grier, Morris, and Wu
showed that $\QAC^0$ can simulate arbitrary threshold
computations when given multiple classical copies of its input.
Their original construction had bounded error, while
subsequent work eliminated this error entirely.

\begin{theorem}[{\cite{GrierMorrisWu,GrierMorrisWuRobustness}}]
\label{thm:qac0_many_copies}
    Every $\TC^0$ computation can be simulated exactly by a
    constant-depth, polynomial-size $\QAC$ circuit given
    polynomially many classical copies of its input.
    Consequently,
    \[
        \TC^0\subseteq\QAC^0\circ\NC^0.
    \]
\end{theorem}
\noindent
Here the $\NC^0$ preprocessing consists of just a single
layer of classical fan-out, providing the quantum circuit
with polynomially many copies of its input.
Combined with the Parity lower bound, this establishes
the strict inclusion
\[
    \QAC^0\subsetneq\QAC^0\circ\NC^0,
\]
as illustrated in \Cref{fig:inclusion-lattice}.
Thus, even a single layer of classical fan-out
substantially increases the computational power of
$\QAC^0$, allowing it to simulate all of $\TC^0$.

Moreover, by incorporating the copies into the definition
of a total Boolean function, Grier, Morris, and Wu obtained
a separation between quantum and classical constant-depth
computation.

\begin{theorem}[{\cite{GrierMorrisWu,GrierMorrisWuRobustness}}]
\label{thm:qac0_classical_separation}
\label{thm:qac0_sep}
    There is a language $L\subseteq\{0,1\}^*$ which can
    be decided exactly by $\QAC^0$, but which, for every
    fixed prime $p$ and every fixed depth, requires
    $\AC^0[p]$ circuits of size $2^{n^{\Omega(1)}}$.
    Consequently,
    \[
        \QAC^0\not\subseteq\AC^0[p].
    \]
\end{theorem}
\noindent
The original separation allowed a small one-sided error,
while the subsequent robustness result established the
exact version stated above.
In particular, since $\AC^0\subseteq\AC^0[p]$, it follows
that $\QAC^0\not\subseteq\AC^0$.

Subsequent work has established quantum advantages for more
natural problems. Gretta, Gupta, and Joshi~\cite{FourierGGJ}
showed that polynomial-size $\QAC^0$ circuits can achieve
correlation $1-1/\operatorname{polylog}(n)$ with Majority
on uniformly random inputs. In contrast, classical $\AC^0$
circuits can achieve correlation at most
$\tilde{O}(1/\sqrt n)$, yielding an average-case separation
for a canonical Boolean function. Notably, this does not
imply that Majority can be computed with bounded worst-case
error in $\QAC^0$, but demonstrates that shallow quantum
circuits can approximate it substantially better than
their classical counterparts.

Another natural example is \emph{Forrelation}, a promise
problem originally introduced to demonstrate quantum
advantage in query complexity~\cite{ForrelationAA}.
Vasconcelos~\cite{ForrelationV} showed that 2-fold Forrelation
with inverse-polylogarithmic promise gaps can be solved
with bounded error by polynomial-size $\QAC^0$ circuits.
At constant gap, this gives a promise-problem separation
from $\AC^0$. The construction is particularly interesting
because the standard quantum algorithm requires coherent
indexing, which is not known to be implementable in $\QAC^0$.
Instead, it circumvents this obstacle using one-hot encodings
derived from $W$ states, together with parallel amplification
and limited-width fan-out.

These results establish that $\QAC^0$ can outperform
$\AC^0$, but leave open whether $\QAC^0$ can simulate all
of $\AC^0$. Building upon the localization techniques
of~\cite{OAI}, Sun and Wang~\cite{sun_wang} recently
resolved this question in the negative. Specifically,
they showed that Boolean functions computable by
polynomial-size, depth-$d$ $\QAC$ circuits have approximate
degree at most $n^{1-\Omega_d(1)}$, where the exponent
is independent of the polynomial size bound.
Leveraging Sherstov's construction of constant-width CNFs
with approximate degree $\Omega(n^{1-\delta})$ for any
constant $\delta>0$~\cite{sherstov}, they constructed an
explicit family of linear-size, depth-$2$ CNFs that cannot
be computed in $\QAC^0$, even with bounded worst-case error
and polynomial-size quantum advice. In particular, $\AC^0\not\subseteq\QAC^0$.
Together with \Cref{thm:qac0_classical_separation}, this
establishes the incomparability of $\AC^0$ and $\QAC^0$,
as well as that of $\AC^0[p]$ and $\QAC^0$, for any fixed
prime $p$. These separations are represented by the
dashed lines in \Cref{fig:inclusion-lattice}.

Although the incomparability of $\AC^0$ and $\QAC^0$
is now established, it remains interesting to identify
natural Boolean functions that witness this separation.
One such candidate is the \emph{indexing function},
$\Ind:\{0,1\}^{2^k}\times\{0,1\}^k\to\{0,1\}$, defined by
\begin{align}
    \Ind(x_0,\ldots,x_{2^k-1},i_1,\ldots,i_k)
    =x_{i_1\cdots i_k}.
\end{align}
Grier, Morris, and Wu showed that every constant-depth
classical circuit computing $\Ind$ requires fan-out
$n^{\Omega(1)}$, even when arbitrary threshold gates are
allowed~\cite[Corollary~26]{GrierMorrisWu}, despite the fact
that $\Ind$ can be computed by a depth-$2$ $\AC^0$ circuit.
Thus, the standard classical construction does not directly
translate into $\QAC^0$. The coherent quantum analogue of $\Ind$ is closely related
to the \emph{quantum random-access memory} (QRAM) lookup
operation:
\begin{align}
    U_{\Ind}\ket{x}\ket{i}\ket{b}
    =\ket{x}\ket{i}\ket{b\oplus x_i}.
\end{align}
Interestingly, despite the separation established
by~\cite{sun_wang}, the question of whether
$\Ind\in\QAC^0$ remains open.
\paragraph{Quantum Pseudorandomness.}
The computational advantages of $\QAC^0$ over classical constant-depth circuits extend beyond Boolean decision problems. Recall that the Linial--Mansour--Nisan theorem rules out cryptographically secure pseudorandom functions in $\AC^0$. In contrast, Foxman, Parham, Vasconcelos, and Yuen~\cite{RandomUnitaries} showed that $\QAC^0$ can implement pseudorandom unitaries (PRUs), the quantum analogue of pseudorandom functions. More precisely, they established that, for every fixed $t$, inverse-polynomial-error approximate unitary $t$-designs can be implemented by $\QAC^0$ circuits of size $n^{O(t)}$. Assuming subexponential quantum hardness of Learning With Errors, they also constructed PRUs in $\QAC^0$. Their approach combines limited-width fan-out with a gluing procedure that assembles global pseudorandom unitaries from smaller ones. Thus, while classical constant-depth circuits cannot implement secure pseudorandom functions, their quantum counterparts can implement a closely related quantum cryptographic primitive.

The constructions also reveal an important distinction between $\QAC^0$ and $\QAC^0_f$. In $\QAC^0$, the PRUs satisfy the standard notion of pseudorandomness, in which adversaries have only forward access to the unitary. With unrestricted fan-out, the same work constructs \emph{strong} pseudorandom unitaries, which remain indistinguishable from Haar-random unitaries even when inverse queries are allowed, with exponentially small approximation error. Thus, although quantum pseudorandomness is possible without unrestricted fan-out, the known constructions in $\QAC^0_f$ achieve substantially stronger guarantees.

These results also have consequences for quantum learning theory. In particular, the existence of pseudorandom unitaries in $\QAC^0$ implies, under suitable cryptographic assumptions, superpolynomial computational lower bounds for learning polynomial-size $\QAC^0$ unitaries in average-case distance~\cite{RandomUnitaries}. Hence, even constant-depth quantum circuits can be computationally difficult to learn.

\paragraph{Tasks Equivalent to Parity.}
While the preceding results illustrate the computational power of
$\QAC^0$, a complementary line of work has sought to characterize
its limitations by identifying tasks that are equivalent to
computing Parity. For many years, the canonical examples of such
tasks were Fan-Out and CAT state preparation. Rosenthal~\cite{Rosenthal}
broadened these equivalences to encompass approximate computation
and the preparation of more general nekomata states.

Recent work by Gretta, Gupta, and Joshi~\cite{FourierGGJ}
substantially expanded this collection of equivalent tasks.
In particular, they showed that the balanced superposition
characteristic of CAT  and nekomata  states is unnecessary.
In parituclar, it suffices to prepare a state whose designated $n$-qubit
register has inverse-polynomial probability mass on both
$\ket{0^n}$ and $\ket{1^n}$, even if these probabilities
are highly unbalanced. To capture a broader family of states, they introduced the
notion of \emph{felinity}, which quantifies the likelihood that
computational-basis measurements of two independent copies of
a state yield complementary bit strings. We formally define
and discuss this quantity in \Cref{sec:state-synthesis-consequences}.
Their results establish the following equivalences.

\begin{theorem}[{\cite[Theorem~1.3 and Section~2.2]{FourierGGJ}}, informal]
\label{thm:ggj_equivalences}
    The following tasks are equivalent under $\QAC^0$ reductions:
    \begin{itemize}
        \item Computing Parity exactly, or with inverse-polynomial
        advantage on a uniformly random input.
        \item Preparing a state whose designated $n$-qubit
        register has inverse-polynomial probability mass on
        each of $\ket{0^n}$ and $\ket{1^n}$.
        \item Preparing a state with inverse-polynomial felinity
        on $n$ designated qubits.
        \item Preparing $\ket{D_k^n}$ for $n^\delta\leq k\leq n/2$,
        for any fixed $0<\delta<1$.
    \end{itemize}
\end{theorem}
\noindent Thus, even substantially weaker forms of the correlations
characteristic of CAT states suffice to recover the full
computational power of Fan-Out.

For Dicke states, Gretta, Gupta, and Joshi obtained an even
finer characterization of the required Fan-Out width.
Complementing their hardness results~\cite{FourierGGJ},
they showed that preparing an $n$-qubit Dicke state of
weight $k$ requires only access to Fan-Out on
$\min(k,n-k)$ qubits~\cite{DickeGGJ}. Together, these results
establish an equivalence between preparing $\ket{D_k^n}$
and implementing Fan-Out on $k$ qubits, for every $k\leq n/2$,
under constant-depth reductions with polynomial overhead.
Their techniques also extend to arbitrary symmetric states
supported on Hamming weights at most $k$, which can be
prepared using Fan-Out of width $k$. This characterization
explains why Dicke states of polylogarithmic weight are
accessible to $\QAC^0$, whereas preparing Dicke states of
polynomial weight (up to $n/2$) would already imply the
ability to compute Parity. Moreover, the hardness result
extends to sufficiently accurate approximations of these states.

Beyond state preparation, similar equivalences have been
established for several important quantum operations.
Grier and Morris showed that quantum threshold gates suffice
to recover Fan-Out~\cite{Grier2024Quantum}, while the subsequent
exact constructions of Grier, Morris, and Wu established
$\mathsf{QTC}^0=\QAC^0_f$~\cite[Corollary~4]{GrierMorrisWu}.
More recently, Gretta and Joshi~\cite{GJShor}
established an equivalence between implementing the
$n$-qubit quantum Fourier transform (QFT) and implementing
Fan-Out on $n$ qubits under constant-depth reductions.
Their result applies to arbitrary moduli and even to QFT
implementations with non-negligible fidelity.
This provides a converse to the celebrated constructions
of H{\o}yer and \v{S}palek, demonstrating that Fan-Out is
not merely sufficient but also necessary for constant-depth
QFT implementations within $\QAC$. For the power-of-two
modulus used in Shor's algorithm, they also gave a direct
reduction from a single QFT gate to Fan-Out using
constant-depth local operations.

Taken together, the upper bounds and equivalences developed
in this section reveal a much richer picture of $\QAC^0$
than a negative resolution of Moore's conjecture alone.
Interestingly, much of this progress arose from taking
seriously the possibility that the conjecture was false.
Although attempts to construct polynomial-size, constant-depth
circuits for Parity ultimately fell short of their original
goal, they led to new techniques and uncovered a wealth of
unexpected computational capabilities. It is worth reflecting
on how many of these discoveries might have remained unexplored
had the recent AI-generated lower bound appeared five years
earlier. In this sense, the long-standing uncertainty
surrounding Moore's conjecture was itself remarkably productive.
We now turn to the development of the lower-bound techniques
that ultimately resolved it.

\subsection{Progress on Lower Bounds}
\label{sec:qac0_lower_bounds}

Prior to the OpenAI result, progress toward resolving Moore's
conjecture followed two complementary directions. One sought lower
bounds for circuits of arbitrary constant depth with restricted
ancillae, while the other focused on circuits of very small
depth with unrestricted ancillae. The central challenge was to
establish lower bounds that simultaneously allowed arbitrary
constant depth and polynomially many ancilla qubits.
Table~\ref{tab:history} summarizes the progression
toward this goal.

\begin{table}[t!]
\centering
\begingroup
\small
\setlength{\tabcolsep}{4pt}
\setlength{\arrayrulewidth}{.55pt}
\setlength{\extrarowheight}{3pt}
\renewcommand{\arraystretch}{1.12}
\arrayrulecolor{Ink!80}
\begin{tabularx}{\textwidth}{|
  >{\centering\arraybackslash}m{2.4cm}|
  >{\centering\arraybackslash}m{1.8cm}|
  >{\centering\arraybackslash}m{2.25cm}|
  >{\centering\arraybackslash}m{3.0cm}|
  >{\centering\arraybackslash}m{1.8cm}|
  >{\centering\arraybackslash}X|}
\hline
\rowcolor{Ink!6}
Result type & Paper & Computation type & Output type & Depth & Ancillae required \\
\hline
\noalign{\vskip 3pt}
\hline
\multirow{4}{2.4cm}{\centering Restricted\\ancillae}
 & \cite{Fang} & Exact & Clean parity & $o(\log n)$ & $n^{1-o(1)}$ \\
\cline{2-6}
 & \cite{NPVY} & Approximate & Single qubit & $O(1)$ & $n^{\Omega(1/d)}$ \\
\cline{2-6}
 & \cite{ADOY} & Approximate & Single qubit & $O(1)$ & $\Omega(n^{1+3^{-d}})$ \\
\cline{2-6}
 & \cite{DOY} & Approximate & Single qubit & $O(1)$ & $\widetilde{\Omega}(n^{1+2^{-d}})$ \\
\hline
\noalign{\vskip 3pt}
\hline
\multirow{5}{2.4cm}{\centering Restricted\\depth}
 & \cite{Pade} & Exact & Clean parity & $2$ & $\infty$ \\
\cline{2-6}
 & \cite{Rosenthal} & Approximate & Input-preserving & $2$ & $\infty$ \\
\cline{2-6}
 & \cite{Fenner} & Exact & Single qubit & $2$ & $\infty$ \\
\cline{2-6}
 & \cite{JTVW} & Approximate & Single qubit & $2$ & $\infty$ \\
\cline{2-6}
 & \cite{JTVW} & Exact & Single qubit & $3$ & $\infty$ \\
 \cline{2-6}
\hline
\noalign{\vskip 3pt}
\hline
Full $\QAC^0$ model
 & \cite{OAI} \cite{OAIregular}
 & Approximate
 & Single qubit
 & \cellcolor{TransportTeal!12}$O(1)$
 & \cellcolor{TransportTeal!12}$n^{\omega(1)}$ \\
\hline
\end{tabularx}
\endgroup
\caption{Parity lower bounds, grouped by resource restriction.
The last column gives a necessary lower bound on the number of ancillae, relative to
the number of input qubits $n$ and depth $d$. Here $\infty$ means that no number of
ancillae suffices at the indicated depth, and $\widetilde{\Omega}$ suppresses
polylogarithmic factors. The final row rules out every fixed polynomial
ancilla budget for any fixed positive worst-case advantage.
Clean computation preserves the input and restores the ancilla workspace, while
measured-output bounds allow arbitrary garbage in the non-measured bits.}
\label{tab:history}
\end{table}

One of the earliest results, due to Fang, Fenner, Green, Homer,
and Zhang~\cite{Fang}, established a tradeoff between circuit depth
and the number of ancilla qubits.

\begin{theorem}[{\cite[Corollary~4.5]{Fang}}, informal]
\label{thm:fang_clean_parity}
    A $\QAC$ circuit that implements $n$-bit Parity exactly and
    cleanly, using $a<n$ ancilla qubits, requires depth
    \begin{equation}
        d=\Omega\!\left(\log\frac{n}{a+1}\right).
    \end{equation}
\end{theorem}

\noindent
In particular, this result ruled out constant-depth implementations of the
Parity unitary with sublinear ancillae.
A complementary line of work focused instead on restricting
circuit depth while allowing arbitrarily many ancillae.
Early results ruled out depth-two implementations of the
Parity unitary, with subsequent work extending these lower
bounds to the weaker task of computing Parity on a designated
output qubit~\cite{Pade,Rosenthal,Fenner}.
Joshi, Tal, Vasconcelos, and Wright~\cite{JTVW} later
strengthened this lower bound to depth-three.

\begin{theorem}[{\cite[Theorem~1.2]{JTVW}}, informal]
\label{thm:jtvw_small_depth}
    For sufficiently large $n$, no depth-3 $\QAC$ circuit
    computes $\Parity_n$ exactly, even with arbitrarily many
    ancilla qubits.
\end{theorem}

\noindent
Interestingly, their proof established a direct connection to classical circuit
lower bounds. By developing a quantum analogue of random
restrictions, they showed that a suitably restricted depth-three
$\QAC$ circuit can be simulated by a small classical $\AC^0$
circuit. The lower bound then follows by applying H{\aa}stad's
switching lemma to the resulting classical simulation circuit. Thus, their
proof ultimately exploited the very same mathematical technique
used to establish the classical $\AC^0$ Parity lower bound. Extending
this approach to quantum circuits of arbitrary constant depth,
however, remained an open challenge.

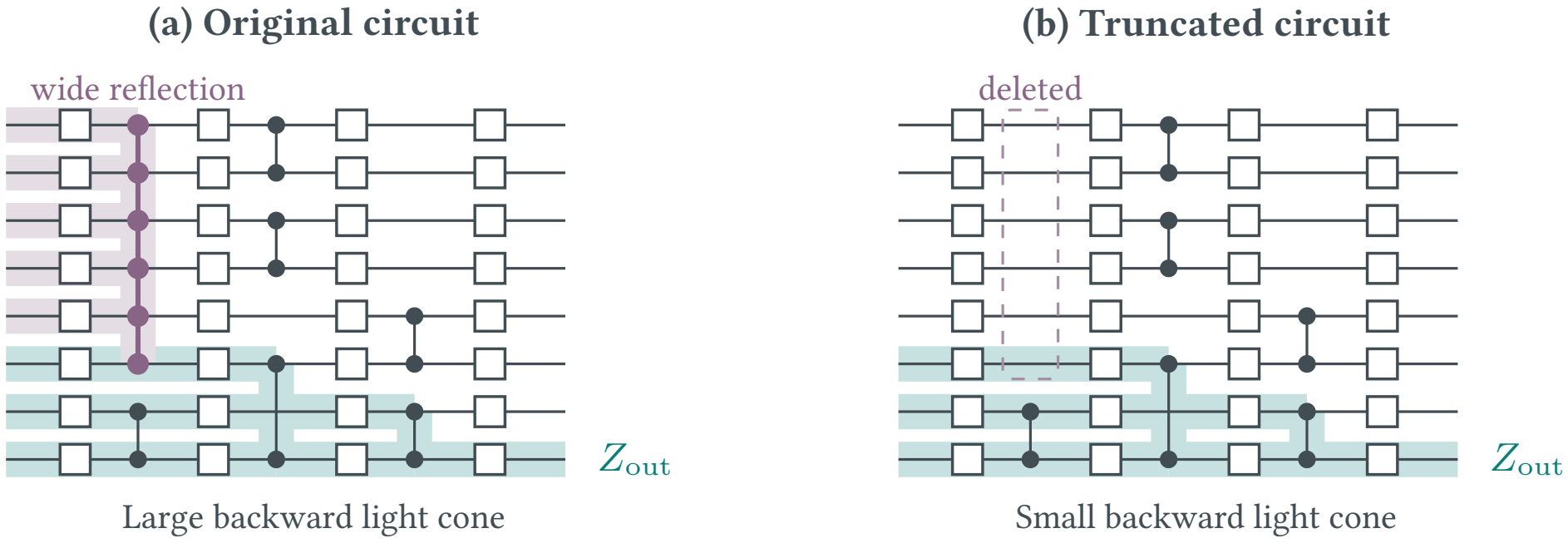
\begin{figure}[h!]
\centering
\begin{tikzpicture}[x=1cm,y=1cm,>=Latex,
 local/.style={draw=Ink,line width=.65pt,minimum size=.24cm,
   inner sep=0pt,fill=white},
 cone/.style={line width=8pt,line cap=butt},
 title/.style={font=\small\bfseries,text=Ink},
 note/.style={font=\footnotesize,text=Ink,align=center}]
\foreach \panel in {0,1}{
 \begin{scope}[xshift=7.1cm*\panel]
  % Structural backward light cone after deleting the wide reflection.
  \foreach \i in {5,6,7}
    \draw[cone,TransportTeal!23] (-.1,-.38*\i)--(2.05,-.38*\i);
  \foreach \i in {6,7}
    \draw[cone,TransportTeal!23] (2.05,-.38*\i)--(3.15,-.38*\i);
  \draw[cone,TransportTeal!23] (3.15,-2.66)--(4.35,-2.66);
  \draw[TransportTeal!23,line width=8pt] (2.05,-1.9)--(2.05,-2.66);
  \draw[TransportTeal!23,line width=8pt] (3.15,-2.28)--(3.15,-2.66);
  \ifnum\panel=0
    \foreach \i in {0,...,4}
      \draw[cone,TransportPlum!22] (-.1,-.38*\i)--(.95,-.38*\i);
    \draw[TransportPlum!22,line width=8pt] (.95,0)--(.95,-1.9);
  \fi
  \foreach \i in {0,...,7}{
    \draw[qwire] (-.1,-.38*\i)--(4.35,-.38*\i);
    \foreach \x in {.45,1.55,2.65,3.75}
      \node[local] at (\x,-.38*\i) {};
  }
  \foreach \x/\a/\b in {.95/6/7,2.05/0/1,2.05/2/3,2.05/5/7,3.15/4/5,3.15/6/7}{
    \draw[qwire] (\x,-.38*\a)--(\x,-.38*\b);
    \fill[Ink] (\x,-.38*\a) circle (2pt);
    \fill[Ink] (\x,-.38*\b) circle (2pt);
  }
  \ifnum\panel=0
    \draw[TransportPlum,line width=1.15pt] (.95,0)--(.95,-1.9);
    \foreach \i in {0,...,5}
      \fill[TransportPlum] (.95,-.38*\i) circle (2.45pt);
    \node[note,text=TransportPlum] at (.95,.3) {wide reflection};
    \node[title] at (2.35,.79) {(a) Original circuit};
    \node[note] at (2.35,-3.14) {Large backward light cone};
  \else
    \draw[TransportPlum!75,dashed,line width=.6pt,rounded corners=2pt]
      (.73,.12) rectangle (1.17,-2.02);
    \node[note,text=TransportPlum] at (.95,.3) {deleted};
    \node[title] at (2.35,.79) {(b) Truncated circuit};
    \node[note] at (2.35,-3.14) {Small backward light cone};
  \fi
  \node[font=\small,text=TransportTeal,anchor=west]
    at (4.48,-2.66) {$Z_{\rm out}$};
 \end{scope}
}
\end{tikzpicture}
\caption{\textbf{Truncating wide gates shrinks the backward light cone.}
(a) A wide controlled-$Z$ gate (purple) intersects the backward
light cone of $Z_{\rm out}$ (teal), extending it to all eight
input qubits.
(b) Deleting this gate leaves a backward light cone containing
only three input qubits.
More generally, removing all gates wider than $w_0$ from a
depth-$d$ circuit leaves an evolved output observable supported
on at most $w_0^d$ qubits.
Crucially, the truncated observable approximates the original
in normalized Frobenius norm, but not necessarily in operator
norm.}
\label{fig:averaged-cones}
\end{figure}

Progress in this more general setting came from a different
direction, inspired by the classical Linial--Mansour--Nisan
theorem. In seeking a quantum analogue of this theorem,
Nadimpalli, Parham, Vasconcelos, and Yuen~\cite{NPVY} observed
that the unitaries implemented by even the simplest quantum
circuits, such as $U=X^{\otimes n}$, can have maximal Pauli degree.
They therefore focused instead on the lightcones of individual
output qubits, as captured by the Heisenberg evolution of
single-qubit observables. Their key insight was that sufficiently
wide controlled-$Z$ gates are exponentially close to the identity
in normalized Frobenius norm, and can therefore be removed while
introducing only a small approximation error. As illustrated in
Figure~\ref{fig:averaged-cones}, this recovers a small effective
backward lightcone for each output qubit, implying low-degree
concentration of the Pauli spectrum of the corresponding
Heisenberg-evolved observable. 

\noindent This quantum analogue of the
Linial--Mansour--Nisan theorem yielded the following Parity
lower bound.

\begin{theorem}[{\cite[Theorem~2]{NPVY}}, informal]
\label{thm:npvy_parity}
    For every fixed $d\geq1$, a polynomial-size, depth-$d$
    $\QAC$ circuit that computes $\Parity_n$ with bounded error
    requires $\Omega(n^{1/d})$ ancilla qubits.
\end{theorem}

\noindent
Importantly, the wide-gate removal technique establishes the
stronger property of \emph{low-support concentration}, whereby
the approximating operator acts nontrivially on only a single
small subset of qubits, rather than merely having low Pauli
degree. This distinction is particularly useful for learning.

Recall that the classical Linial--Mansour--Nisan theorem yielded
a learning algorithm for $\AC^0$ with quasipolynomial sample
and time complexity. Its quantum analogue initially yielded
quasipolynomial sample complexity guarantees~\cite{NPVY},
subsequently improved by Bao and Escudero
Guti\'errez~\cite{baogut}. Achieving comparable time
complexity is more challenging in the quantum setting, since
rounding an approximate operator to a valid quantum channel or
unitary is considerably more involved than rounding a polynomial
to a Boolean function. By exploiting low-support concentration
and building on the polynomial-time algorithm of Huang
et al.~\cite{learnqnc} for worst-case learning of $\QNC^0$
unitaries, Vasconcelos and Huang~\cite{Learning} achieved
quasipolynomial sample and time complexity for average-case
learning of $\QAC^0$ unitaries with logarithmically many clean
ancillae, substantially expanding the class of quantum circuits
known to be efficiently learnable.

For establishing Parity lower bounds, however, low-degree
concentration alone suffices. The principal limitation of
the wide-gate removal technique lies instead in its use of
the normalized Frobenius norm. In particular, the approximation
error can grow exponentially when restricting the ancilla qubits
to their prescribed initial state $\ket{0^a}$.
Anshu, Dong, Ou, and Yao~\cite{ADOY} overcame this limitation
by replacing wide controlled-$Z$ gates with carefully chosen
\emph{low-degree polynomial approximations}, rather than
simply replacing them with the identity. Crucially, they
controlled the approximation error in operator norm, ensuring
that it does not increase when restricting the ancillae.
Although this approach sacrifices the low-support guarantee,
it yields substantially stronger low-degree approximation
guarantees in the presence of ancillae. This led to the first
Parity lower bounds against circuits with superlinear ancillae,
which were subsequently strengthened by Dong, Ou, and
Yao~\cite{DOY}.

\begin{theorem}[{\cite[Theorem~4.3]{ADOY}};
{\cite[Corollary~3.3]{DOY}}, informal]
\label{thm:superlinear_ancilla_parity}
    Fix a depth $d\geq1$. For a depth-$d$ $\QAC$ circuit
    computing $\Parity_n$ with bounded error, the two works
    respectively establish the following lower bounds on the
    number $a$ of ancilla qubits:
    \begin{equation}
        a=\widetilde{\Omega}\!\left(n^{1+3^{-d}}\right)
        \qquad\text{and}\qquad
        a=\widetilde{\Omega}\!\left(n^{1+2^{-d}}\right).
    \end{equation}
\end{theorem}
\noindent These stronger low-degree approximation guarantees also led to
progress in quantum learning. Dong, Ou, and Yao~\cite{DOY}
developed subexponential-time algorithms for agnostic learning
and tolerant testing of linear-size $\QAC^0$ channels with few
output qubits. Their learning algorithm circumvents the rounding
problem discussed earlier by relaxing the requirement that the
learned approximation to the Choi representation itself describe
a valid quantum channel.

Perhaps surprisingly, the barely superlinear ancilla lower bounds
of \Cref{thm:superlinear_ancilla_parity} came remarkably close to
resolving Moore's conjecture. Anshu, Dong, Ou, and Yao~\cite{ADOY}
observed that the recursive structure of Parity allows one to trade
circuit depth for ancillae. For example, given a circuit computing
Parity on $n$ inputs with $n^c$ ancillae, one can compute Parity on
$N=n^2$ inputs by composing two layers of such circuits, reducing
the ancilla overhead to $O(N^{1+(c-1)/2})$. By refining this
construction to use increasingly large blocks at successive levels,
they obtained a substantially stronger \emph{bootstrapping argument}.
Specifically, if Parity were in $\QAC^0$, then for every constant
$k$ there would exist depth-$O(k)$ circuits computing Parity with
at most $n^{1+2^{-k}}$ ancillae, for infinitely many input lengths.
Consequently, while their lower bound had the form
\begin{equation}
    a=\widetilde{\Omega}\!\left(n^{1+\exp(-\Theta(d))}\right),
\end{equation}
it would suffice to establish a lower bound of the form
\begin{equation}
    a=\Omega\!\left(n^{1+\exp(-o(d))}\right)
\end{equation}
to resolve Moore's conjecture entirely~\cite[Corollary~5.3]{ADOY}.
Thus, the challenge of ruling out arbitrary polynomial ancillae
was reduced to improving the depth dependence of a barely
superlinear lower bound.

Despite this seemingly narrow gap, achieving the necessary
improvement was far from straightforward. The polynomial
approximation techniques underlying these lower bounds were
already constrained by a fundamental result from classical
complexity theory. Approximating the AND or OR function on $m$
bits to constant error requires polynomial degree
$\Theta(\sqrt{m})$~\cite{NisanSzegedy,Paturi}.
Since a controlled-$Z$ gate is precisely a phase implementation
of the AND function, its operator-norm approximation inherits
this same degree requirement. Thus, the square-root dependence
in the single-gate approximation of~\cite{ADOY} is already optimal.
The subsequent work of Dong, Ou, and Yao~\cite{DOY} improved
how these approximations are combined across circuit layers,
strengthening the ancilla lower bound from
$\widetilde{\Omega}(n^{1+3^{-d}})$ to
$\widetilde{\Omega}(n^{1+2^{-d}})$.
Nevertheless, the degree of the approximating operator continued
to grow with the total number of qubits in the circuit, and the
exponential dependence on depth persisted.

Interestingly, polynomial approximation techniques had also
been developed in a separate line of work on quantum state
preparation, independent of the pursuit of $\QAC^0$ lower bounds.
In particular, Anshu and Metger~\cite{AM} used low-degree polynomial
approximations to establish Gaussian concentration bounds for
the measurement outcomes of states prepared by $\QNC^0$ circuits.
In retrospect, their work offers a complementary perspective on
the Parity lower-bound problem. By the equivalence between
computing Parity and preparing CAT states, rather than seeking
a low-degree approximation to the entire Heisenberg-evolved
output observable, it suffices to rule out the simultaneous
presence of substantial probability mass on two maximally
separated strings, such as $0^n$ and $1^n$, on the designated
output qubits. As we will now see, the OpenAI proof brings together
ideas from these two lines of work, leveraging operator-norm
polynomial approximations to establish a sufficiently general
notion of localization for $\QAC^0$ and thereby resolve Moore's
conjecture.

\section{From Parity to Localization}
\label{sec:transport}

We now turn to the proof of the Parity lower bound,
following OpenAI~\cite{OAI}, with streamlined notation
and some simplifications. At the heart of the argument
is a more general \emph{localization theorem}, which
shows that \QAC$^0$ circuits cannot
simultaneously place substantial probability mass
on measurement outcomes separated by a large
Hamming distance. Moreover, we will show that this holds in \emph{any} local basis. We first motivate and formulate
this theorem, then explain how it implies the
Parity lower bound. A self-contained proof of the main localization theorem is
given in the next section (\Cref{sec:localization-proof}).

\subsection{Motivation from CAT States}

Recall from the introduction that computing Parity is equivalent,
up to constant-depth reductions, to preparing the CAT state
$\ket{\mathrm{CAT}_n}=(\ket{0^n}+\ket{1^n})/\sqrt{2}$~\cite{Moore}.
This equivalence suggests an alternative route to establishing
Parity lower bounds through the study of state preparation.
The distinguishing feature of the CAT state is that it places
substantial probability mass on two computational-basis strings,
$0^n$ and $1^n$, that are maximally separated in Hamming distance.
While either string is trivial to prepare individually,
we will show that $\QAC^0$ circuits are fundamentally limited
in their ability to spread probability mass across widely
separated Hamming weight regions.

Concretely, consider a pure state $\ket\psi$ on $n$ target qubits and $a$ ancillae. Let $\Pi_{=0}$ and $\Pi_{\ge r}$ denote the projectors onto basis states of Hamming weight zero and at least $r$ on the target register, respectively. We can express the geometric mean of the corresponding probabilities as
\begin{equation}
\sqrt{\Pr_\psi[x=0^n]\Pr_\psi[|x|\ge r]}
=\bigl\|\Pi_{\ge r}\ket\psi\bigr\| \bigl\|\Pi_{=0}\ket\psi\bigr\|=
\bigl\|\Pi_{\ge r}\ket\psi\bra\psi\Pi_{=0}\bigr\|,
\label{eq:geo_mean}
\end{equation}
where $\|\cdot\|$ denotes the operator norm and $x$ is the string obtained by measuring the target register of $\ket{\psi}$. The operator $\Pi_{\ge r}\ket\psi\bra\psi\Pi_{=0}$ is a \emph{sub-block} of the state projector $\ket\psi\bra\psi$ that captures its matrix elements between the zero-weight and high-weight subspaces. For the CAT state, this sub-block has norm $1/2$ for any $0<r\le n$. Thus, to rule out CAT-state preparation (and hence Parity computation) in \QAC$^0$, it suffices to bound this norm for states prepared by \QAC$^0$ circuits for any $r\leq n$.

\subsection{From Hamming Weight to Mismatch Counts}
A bound on $\|\Pi_{\ge r}\ket\psi\bra\psi\Pi_{=0}\|$
in \Cref{eq:geo_mean}, for a sufficiently large threshold
$r\le n$, would suffice to rule out CAT-state preparation,
and hence Parity computation, in \QAC$^0$.
The OpenAI proof~\cite{OAI} establishes such a bound
through an induction over circuit depth and the threshold
$r$. The key insight is to bound the norm of a more general class of operators defined by $\QAC^0$ circuits. To formulate this
statement, we begin by generalizing the Hamming-weight
operator to arbitrary single-qubit bases and subsets
of qubits.

Recall that the Hamming weight of a computational-basis
string counts the number of qubits in state $\ket1$,
or equivalently, the number that differ from the
reference state $\ket0$. More generally, suppose we
choose a subset $S\subseteq[N]$ of qubits and assign
each qubit $i\in S$ an arbitrary single-qubit reference state
$\ket{v_i}$. We can then count the number of qubits
that differ from their respective reference states.
This motivates the following definition.

\begin{definition}[Mismatch-Count Operator]
\label{def:mismatch-count}
Given $S\subseteq[N]$ and normalized single-qubit
reference states $\{\ket{v_i}\}_{i\in S}$,
the associated \emph{mismatch-count operator} is
\begin{equation}
M=\sum_{i\in S}
\bigl(I-\ket{v_i}\bra{v_i}\bigr)_i.
\label{eq:overview-count}
\end{equation}
We call $S$ the support of $M$. Qubits outside $S$
are unrestricted, and we allow $S=\varnothing$,
in which case $M=0$.
\end{definition}
\noindent To see why $M$ counts mismatches, let
$\ket{v_i^\perp}$ denote the state orthogonal to
$\ket{v_i}$. Each term
$I-\ket{v_i}\bra{v_i}
=\ket{v_i^\perp}\bra{v_i^\perp}$
has eigenvalue $0$ on the reference state
$\ket{v_i}$ and $1$ on the orthogonal state
$\ket{v_i^\perp}$. Since these terms act on
distinct qubits, their eigenvalues add.
Thus, $M$ is diagonal in the product basis
$\{\ket{v_i},\ket{v_i^\perp}\}_{i\in S}$,
with eigenvalues equal to the number of mismatches. For example, choosing $\ket+$ as the reference
state on three qubits gives $M\ket{+++}=0$ and $M\ket{-+-}=2\ket{-+-}$.

Equivalently, $M$ can be viewed as a simple
\emph{frustration-free Hamiltonian}, whose commuting
one-qubit terms assign an energy penalty of $1$ to
each violated constraint. Its eigenvalues therefore
count the number of mismatches, with the ground space
(eigenvalue zero) consisting of states satisfying
every local constraint. This motivates introducing
the spectral projectors of $M$.

\begin{definition}[Mismatch Projections]
\label{def:mismatch-projections}
For a mismatch-count operator $M$, let $\Pi^M_{=j}$
denote its \emph{spectral projector} onto eigenvalue $j$,
corresponding to exactly $j$ mismatches. Explicitly,
\begin{equation}
\Pi^M_{=j}
=
\sum_{\substack{F\subseteq S\\|F|=j}}
\bigotimes_{i\in F}
  \ket{v_i^\perp}\bra{v_i^\perp}
\otimes
\bigotimes_{i\in S\setminus F}
  \ket{v_i}\bra{v_i}
\otimes I_{S^c}.
\label{eq:overview-mismatch-projectors}
\end{equation}
Here $F$ specifies the subset of qubits that mismatch
their reference states. We similarly define
$\Pi^M_{\ge r}=\sum_{j\ge r}\Pi^M_{=j}$ and
$\Pi^M_{<r}=\sum_{j<r}\Pi^M_{=j}$, which project
onto subspaces with at least $r$ and fewer than
$r$ mismatches, respectively.
\end{definition}

\noindent Of particular importance is the zero-mismatch
projector, which projects onto the ground space of $M$.
Setting $j=0$ in the preceding definition gives
the following product structure.

\begin{definition}[Product Projections]
\label{def:product-projection}
A \emph{product projection} is simply an operator that projects some subset of qubits onto a product state and acts as the identity on all other qubits. It can be seen as a
projector onto the eigenstates of $M$ with eigenvalue zero:
\begin{equation}
\Pi^M_{=0}
=
\bigotimes_{i\in S}\ket{v_i}\bra{v_i}
\otimes I_{S^c}.
\label{eq:product-projection}
\end{equation}
\end{definition}
\noindent Of course, taking $\ket{v_i} = \ket{0}$ for all $i \in S$ yields an $M$ which corresponds to the original Hamming weight notion, with $\Pi^M_{=0}$ and $\Pi^M_{\ge r}$ recovering projectors in
\Cref{eq:geo_mean}.

We can now rewrite our original state-preparation
quantity using this more general notation.
If $\ket\psi=U\ket{0^N}$, let $A$ count
mismatches from $\ket0$ on all $N=n+a$ qubits,
so that $\Pi^A_{=0}=\ket{0^N}\bra{0^N}$,
and let $M$ count Hamming weight only on the
$n$ target qubits. Then \Cref{eq:geo_mean} becomes
\begin{equation}
\bigl\|
\Pi^M_{\ge r}
U\Pi^A_{=0}U^\dagger
\Pi^M_{=0}
\bigr\|.
\label{eq:general-localization-block}
\end{equation}
Notice that $A$ and $M$  differ in this
 setting, since the former constrains
all qubits while the latter leaves the ancillae
unrestricted. The key generalization is to
allow $A$ and $M$ to be chosen independently,
with arbitrary supports and single-qubit
reference bases. As we will see, this flexibility
allows the same localization bound to be applied
recursively as the circuit and relevant
projections change throughout the induction.

The connection between product projections and $\QAC^0$ follows
from a simple observation. A generalized Toffoli gate with $n$
controls can be written as
\begin{align}
    \mathsf{Tof}_n
    &= \proj{1^n}\otimes X
    + (\mathbb{I}-\proj{1^n})\otimes\mathbb{I}
    = \mathbb{I}-2\proj{1^n}\otimes\proj{-}.
\end{align}
Thus, a generalized Toffoli gate is simply a reflection about
a product state. Conjugation by single-qubit unitaries changes
only the product state about which the gate reflects.
This observation underlies Rosenthal's circuit normal
form~\cite{Rosenthal}, in which all single-qubit gates are
absorbed into the reflections and a single initial layer.
Specifically, any depth-$d$ $\QAC$ circuit can be expressed as
\begin{align}
    C=\mathcal R_d\cdots \mathcal R_1 L_0,
\end{align}
where $L_0$ is a layer of single-qubit unitaries and each
$\mathcal R_\ell$ consists of reflections
$\mathbb{I}-2\Pi^{B_{\ell,j}}_{=0}$ acting on disjoint supports,
with corresponding mismatch-count operators $B_{\ell,j}$.
We will use this representation throughout the proof.

\subsection{The Localization Theorem}
We now formalize the notion of \emph{localization}, which
captures the limited ability of an operator to couple
subspaces with widely separated mismatch counts.
\begin{definition}[Localization]
\label{def:localization}
For a mismatch-count operator $M$ and threshold $r>0$,
we say that an operator $Q$ satisfies \emph{localization}
from zero to at least $r$ mismatches, with error
$\epsilon$, if
\begin{equation}
\bigl\|\Pi^M_{\ge r}Q\Pi^M_{=0}\bigr\|
\le\epsilon.
\end{equation}
\end{definition}
\noindent The main technical result of OpenAI~\cite{OAI}
establishes that product projections evolved by shallow
\QAC$^0$ circuits satisfy a localization bound with error that decays exponentially in the mismatch threshold:
\begin{theorem}[Product-Projection Localization]
\label{thm:zero-localization}
Fix a constant depth $d\ge0$ and exponents
$0\le s<t\le1$. For all sufficiently large $N$,
every depth-$d$ \QAC$^0$ circuit $U$
on $N$ qubits and every pair of mismatch-count
operators $A,M$ satisfy
\begin{equation}
\bigl\|
\Pi^M_{\ge N^t}
U\Pi^A_{=0}U^\dagger
\Pi^M_{=0}
\bigr\|
\le e^{-N^s}.
\label{eq:formal-zero-localization}
\end{equation}
\end{theorem}
\noindent To see why this implies the Parity lower bound,
suppose that a \QAC$^0$ circuit
$U$ prepares $\ket\psi=\ket{\mathrm{CAT}_n}\ket{0^a}$
using $a\le n^c$ ancillae, for some constant $c\ge1$.
Let $N=n+a$, choose $\Pi^A_{=0}=\ket{0^N}\bra{0^N}$,
and let $M$ count Hamming weight on the $n$ target
qubits. For any fixed $0<s<t<1/c$, we have
$N^t<n$ for sufficiently large $n$. Consequently,
\begin{equation}
\frac12
=
\bigl\|
\Pi^M_{\ge N^t}
U\Pi^A_{=0}U^\dagger
\Pi^M_{=0}
\bigr\|
\le e^{-N^s},
\end{equation}
a contradiction.

While the localization theorem depends on the
total number of qubits $N=n+a$, including the
ancillae, for any polynomial number of ancilla  $a\le n^c$, we can choose $t<1/c$ so that the threshold $N^t$ guarantees $U\ket{0^N}$ will be far from $\ket{\mathrm{CAT}_n}\ket{0^a}$. Note that the same
logic applies to nekomata states, since localization applies to a subset of qubits of our choosing. Further consequences, including average-case lower bounds are discussed in \Cref{sec:directions}.

\section{Proof of the Localization Theorem}
\label{sec:localization-proof}

We will now offer a formal, self-contained proof of the main localization theorem, \Cref{thm:zero-localization}.
The key idea is that the localization bound can be used
recursively to establish itself. A polynomial approximation
reduces the desired estimate to localization bounds for
smaller-depth circuits and for the reversed circuit at a
larger mismatch threshold.

\subsection{The Base (Depth-Zero) Case}
\label{sec:formal-base-case}

A depth-zero $\QAC^0$ circuit $U$ consists only of single-qubit
gates, allowing us to prove the localization bound directly:
\begin{lemma}[Base Case]
\label{lem:base}
If $U$ is a depth-zero \QAC$^0$ circuit, then for every $r>0$,
\begin{align}
\norm{\Pi^M_{\ge r}U\Pi^A_{=0}U^\dagger\Pi^M_{=0}}^2
\le 2^{-r}.
\label{eq:formal-base}
\end{align}
\end{lemma}

\begin{proof}
Set $B=UAU^\dagger$. Since $U$ is a product of single-qubit gates, $B$ is a mismatch-count operator and $U\Pi^A_{=0}U^\dagger=\Pi^B_{=0}$. Let $S$ denote the qubits counted by both $M$ and $B$. Qubits counted only by $M$ stay matched, and all other qubits outside $S$ contribute a factor of norm one. We may therefore restrict to $S$.

Let $\ket{w}=\bigotimes_{i\in S}\ket{w_i}$ and $\ket{v}=\bigotimes_{i\in S}\ket{v_i}$ denote the reference states of $M$ and $B$, respectively. Then
\begin{align}
\Pi^M_{\ge r}\Pi^B_{=0}\Pi^M_{=0}=\langle v|w\rangle\bigl(\Pi^M_{\ge r}\ket{v}\bigr)\bra{w}.
\end{align}
For each $T\subseteq S$, let $\ket{w_T}$ denote the product state whose $i$-th factor is $\ket{w_i^\perp}$ if $i\in T$ and $\ket{w_i}$ otherwise and let $p_i=1-|\langle v_i|w_i\rangle|^2$. Since $\Pi^M_{\ge r}$ projects onto precisely the basis vectors $\ket{w_T}$ with $|T|\ge r$, we have
\begin{align}
\norm{\Pi^M_{\ge r}\ket{v}}^2
&=\sum_{\substack{T\subseteq S\\ |T|\ge r}}|\langle w_T|v\rangle|^2 =\sum_{\substack{T\subseteq S\\ |T|\ge r}}\prod_{i\in T}p_i\prod_{i\in S\setminus T}(1-p_i).
\end{align}
Using $|\langle v|w\rangle|^2=\prod_{i\in S}(1-p_i)$ gives
\begin{align}
\norm{\Pi^M_{\ge r}\Pi^B_{=0}\Pi^M_{=0}}^2
&=|\langle v|w\rangle|^2\,\norm{\Pi^M_{\ge r}\ket{v}}^2 \\
&=\sum_{\substack{T\subseteq S\\ |T|\ge r}}\prod_{i\in T}p_i(1-p_i)\prod_{i\in S\setminus T}(1-p_i)^2 \\
&\le 2^{-r}\prod_{i\in S}\bigl((1-p_i)^2+2p_i(1-p_i)\bigr) \\
&=2^{-r}\prod_{i\in S}(1-p_i^2)\le 2^{-r}.
\end{align}
The inequality follows by multiplying each summand by $2^{|T|-r}\ge 1$ and extending the sum to all $T\subseteq S$.
\end{proof}

\subsection{The Inductive Step}
\label{sec:formal-induction}
We will now develop the inductive step used to prove localization.
The goal is to reduce the localization bound for a depth-$d$ circuit to
one for a depth-$(d-1)$ circuit, perhaps with some quantitative loss. We begin by
examining how to remove a single reflection layer.

After absorbing the initial single-qubit gates into the
product projections, decompose the depth-$d$ circuit $U$ as $U=VR$, where $R$ is the first
layer of disjoint reflections and $V$ has depth $d-1$.
For any product projection $\Pi^A_{=0}$, 
\begin{align}
U\Pi^A_{=0}U^\dagger
=V(R\Pi^A_{=0}R)V^\dagger.
\end{align}
Thus, to reduce the circuit depth, we need to understand
how conjugation by $R$ transforms $\Pi^A_{=0}$.
Each reflection has the form $R_j=I-2\Pi^{B_j}_{=0}$,
where $B_j$ is a mismatch-count operator, and hence
\begin{align}
R_j\Pi^A_{=0}R_j
=\Pi^A_{=0}
-2\Pi^{B_j}_{=0}\Pi^A_{=0}
-2\Pi^A_{=0}\Pi^{B_j}_{=0}
+4\Pi^{B_j}_{=0}\Pi^A_{=0}\Pi^{B_j}_{=0}.
\label{eq:single-reflection-conjugation}
\end{align}

Crucially, any reflection acting on qubits disjoint from
the support of $\Pi^A_{=0}$ commutes with it and cancels
out. Furthermore, since the reflections in a layer are disjoint,
a projection supported on $k$ qubits can intersect
at most $k$ reflections, regardless of their widths.
More generally, suppose $\ell\le k$ reflections intersect
the support of $\Pi^A_{=0}$. For each
$I\subseteq[\ell]$, define $B_I=\sum_{j\in I}B_j$,
so that $\Pi^{B_I}_{=0}=\prod_{j\in I}\Pi^{B_j}_{=0}$,
with $\Pi^{B_\varnothing}_{=0}=I$.
We obtain the exact expansion
\begin{align}
R\Pi^A_{=0}R
=\sum_{I,J\subseteq[\ell]}(-2)^{|I|+|J|}
\Pi^{B_I}_{=0}\Pi^A_{=0}\Pi^{B_J}_{=0},
\label{eq:reflection-expansion}
\end{align}
with $\sum_{I,J\subseteq[\ell]}2^{|I|+|J|}=9^\ell$.
$\Pi^{B_I}_{=0}$ is itself a product projection because each of the $R_j$ have disjoint support.
Consequently, every term in the expansion of
$U\Pi^A_{=0}U^\dagger$ is a product of three
projections evolved through the shallower circuit $V$:
\begin{align}
V(\Pi^{B_I}_{=0}\Pi^A_{=0}\Pi^{B_J}_{=0})V^\dagger
=\underbrace{(V\Pi^{B_I}_{=0}V^\dagger)}_{T_1}
\underbrace{(V\Pi^A_{=0}V^\dagger)}_{T_2}
\underbrace{(V\Pi^{B_J}_{=0}V^\dagger)}_{T_3}.
\label{eq:overview-three-projections}
\end{align}
The key observation is that each factor $T_1$, $T_2$, and $T_3$ now involves
only the depth-$(d-1)$ circuit $V$. To apply the
induction hypothesis, we must first show how to
bound products of these evolved projections using
bounds on the individual factors. This will allow
us to remove a reflection layer whenever the
original projection has small support. However, $\Pi^A_{=0}$ may be supported on all $N$
qubits, making the reflection expansion too large.
We will overcome this by approximating it with a
sum of small-support projections, to which our
depth-reduction argument can then be applied.

Both steps require localization bounds at different
circuit depths and mismatch thresholds. To keep
track of these bounds, we introduce the following
notation.

\begin{definition}[Localization Assertion]
\label{def:induction-assertion}
For $d\ge0$ and $0\le s<t$, let $\mathcal B_d(s,t)$ denote
the following assertion. For all sufficiently large $N$,
every depth-at-most-$d$ \QAC$^0$ circuit $U$ on $N$ qubits
and every pair of mismatch-count operators $A,M$ satisfy
\begin{align}
\norm{\Pi^M_{\ge N^t}U\Pi^A_{=0}U^\dagger\Pi^M_{=0}}
\le e^{-N^s}.
\end{align}
\end{definition}
\noindent We will prove localization by combining bounds at smaller
circuit depth with a bound at the same depth but a larger
mismatch threshold. More precisely, assuming
$\mathcal B_{d-1}(s',t')$ for every $0\le s'<t'$, we will
show that whenever $0\le s<t<b<2t-s$,
\begin{align}
\mathcal B_d(t,b)\quad\Longrightarrow\quad\mathcal B_d(s,t).
\label{eq:overview-backward-step}
\end{align}
The depth-$(d-1)$ hypothesis will allow us to control
the reflection expansion, while $\mathcal B_d(t,b)$
will control the error of the polynomial approximation.
Since localization is trivial when the mismatch threshold
exceeds $N$, we can iterate this implication backward
to establish the desired bound.

\subsubsection{Depth Reduction for Small-Support Projections}
\label{sec:depth}
\label{idea:direct-layer}

We begin by showing how to remove a reflection layer
when the original projection has small support.
Recall from \Cref{eq:reflection-expansion,eq:overview-three-projections}
that conjugating $\Pi^A_{=0}$ through the first
reflection layer produces a sum of terms of the form $T_1T_2T_3$, where each $T_i$ is a product projection evolved through
the depth-$(d-1)$ circuit $V$. We would like to
bound the operator norm of these products using the induction hypothesis,
which controls an individual $T_i$.

To bound the product $T_1T_2T_3$, we introduce two
intermediate thresholds $0<r_1<r_2<r$.
Starting from zero mismatches, either $T_3$ produces
at least $r_1$ mismatches, $T_2$ takes us from fewer
than $r_1$ to at least $r_2$, or $T_1$ takes us
from fewer than $r_2$ to at least $r$.
By inserting projectors between the operators, we
can separate these three possibilities and bound
each using a single factor. This is a purely algebraic
argument that does not involve intermediate measurements.
Although we will apply it to the evolved product
projections $T_i$ from \Cref{eq:overview-three-projections},
the following bound holds for arbitrary operators
of norm at most one:

\begin{lemma}[Three-Factor Bound]
\label{lem:three-factor}
For any mismatch-count operator $M$, operators
$T_1,T_2,T_3$ satisfying $\norm{T_i}\le1$,
and thresholds $0<r_1<r_2<r$, we have
\begin{align}
\norm{\Pi^M_{\ge r}T_1T_2T_3\Pi^M_{=0}}
&\le\norm{\Pi^M_{\ge r_1}T_3\Pi^M_{=0}}+\norm{\Pi^M_{\ge r_2}T_2\Pi^M_{<r_1}}+\norm{\Pi^M_{\ge r}T_1\Pi^M_{<r_2}}.
\label{eq:three-projector-bound}
\end{align}
\end{lemma}

\begin{figure}[ht!]
 \centering

% Each row is one algebraic contribution, not a measured trajectory.
\begin{tikzpicture}[x=1cm,y=1cm,>=Latex,
 every node/.style={font=\small},
 state/.style={rounded corners=4pt,inner xsep=9pt,inner ysep=6pt,minimum height=.60cm,fill=white},
 weak/.style={-{Latex[length=1.8mm]},draw=Ink!38,line width=.65pt,shorten >=3pt,shorten <=3pt},
 strong/.style={-{Latex[length=2.5mm]},draw=TransportTeal,line width=1.2pt,shorten >=3pt,shorten <=3pt}]
\path[use as bounding box] (-.1,-.55) rectangle (15.3,5.2);
\node[anchor=west,font=\small\bfseries] at (0,4.86) {Three terms, each containing a separated-sector block};
\foreach \x/\name in {4.20/T_3,8.0/T_2,11.8/T_1}{
 \node[text=Ink!75] at (\x,4.20) {$\name$};
}
\foreach \y/\num in {3.45/1,1.88/2,.31/3}{
 \node[circle,fill=TransportTeal!8,text=TransportTeal,inner sep=4pt,font=\footnotesize\bfseries] at (.62,\y) {\num};
 \node[state,fill=TransportTeal!7] (p\num) at (2.52,\y) {$M=0$};
 \node[state,fill=TransportPlum!8,text=TransportPlum] (f\num) at (14.0,\y) {$M\ge r$};
}
\node[state,fill=TransportTeal!8,text=TransportTeal] (x1) at (6.12,3.45) {$M\ge r_1$};
\node[state,text=Ink!58,font=\footnotesize] (y1) at (9.92,3.45) {unrestricted};
\node[state] (x2) at (6.12,1.88) {$M<r_1$};
\node[state,fill=TransportTeal!8,text=TransportTeal] (y2) at (9.92,1.88) {$M\ge r_2$};
\node[state] (x3) at (6.12,.31) {$M<r_1$};
\node[state] (y3) at (9.92,.31) {$M<r_2$};
\draw[strong] (p1.east)--(x1.west);
\draw[weak] (x1.east)--(y1.west);
\draw[weak] (y1.east)--(f1.west);
\draw[weak] (p2.east)--(x2.west);
\draw[strong] (x2.east)--(y2.west);
\draw[weak] (y2.east)--(f2.west);
\draw[weak] (p3.east)--(x3.west);
\draw[weak] (x3.east)--(y3.west);
\draw[strong] (y3.east)--(f3.west);
\draw[Ink!12,line width=.4pt] (1.85,2.66)--(15.0,2.66);
\draw[Ink!12,line width=.4pt] (1.85,1.10)--(15.0,1.10);
\end{tikzpicture}

 \caption{Three ways that a product of three operators crosses the excitation gap, with operators applied from left to right in the drawing. In each row, the teal arrow marks the block bounded by the depth-$(d-1)$ theorem. The other factors have norm at most one. Adding the three rows recovers the original product without making intermediate measurements. The thresholds will be distinct powers of $N$.}
 \label{fig:cutoffs}
\end{figure}
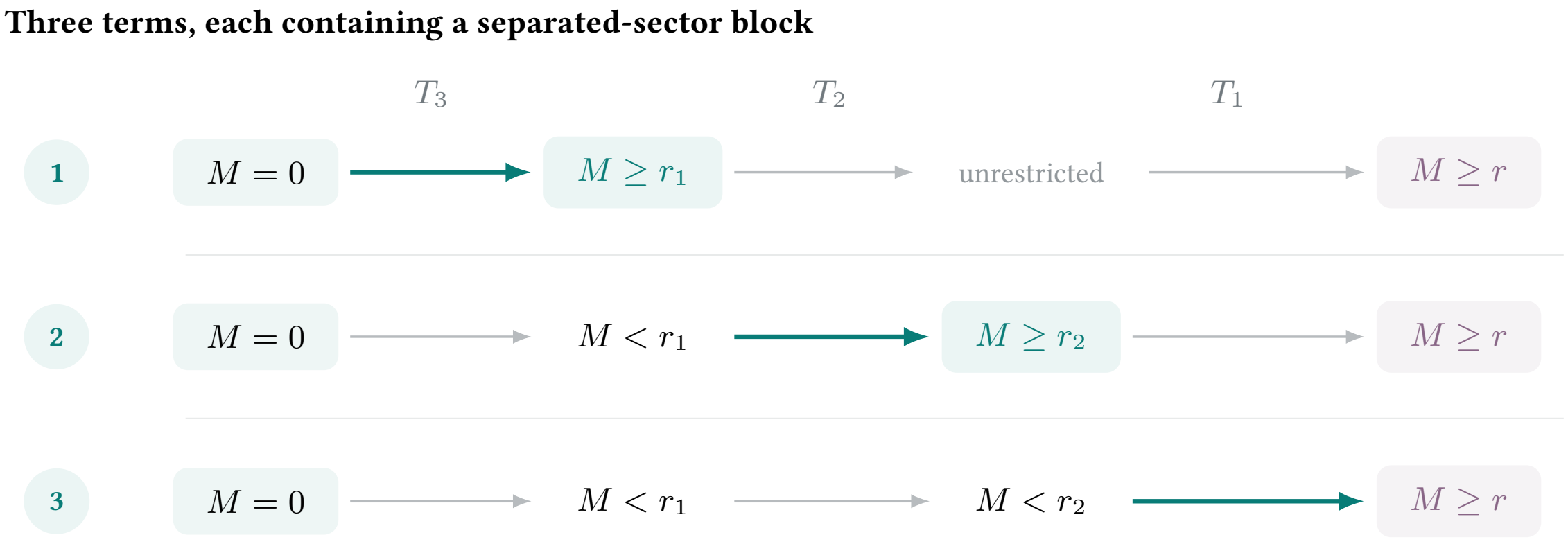

\begin{proof}
Let $E_1=\Pi^M_{<r_1}$ and $E_2=\Pi^M_{<r_2}$
be the projectors onto states with fewer than
$r_1$ and $r_2$ mismatches, respectively.
We insert $I=E_1+(I-E_1)$ between $T_2$ and
$T_3$, separating the cases where $T_3$
produces at least $r_1$ mismatches or fewer.
In the latter case, we similarly insert
$I=E_2+(I-E_2)$ between $T_1$ and $T_2$.
This gives
\begin{align}
\Pi^M_{\ge r}T_1T_2T_3\Pi^M_{=0}
&=\Pi^M_{\ge r}T_1T_2(I-E_1)T_3\Pi^M_{=0}
\nonumber\\
&\quad+\Pi^M_{\ge r}T_1(I-E_2)T_2E_1T_3\Pi^M_{=0}
\nonumber\\
&\quad+\Pi^M_{\ge r}T_1E_2T_2E_1T_3\Pi^M_{=0}.
\label{eq:three-projector-decomposition}
\end{align}
These three terms are illustrated in \Cref{fig:cutoffs}.
Taking norms and using $\norm{T_i}\le1$ gives
\Cref{eq:three-projector-bound}.
\end{proof}

We can now apply localization to the three terms in
\Cref{eq:three-projector-bound}. Since each $T_i$ is a
product projection evolved through the depth-$(d-1)$
circuit $V$, the first term is bounded directly by
the induction hypothesis. The other two require a
slight extension, since they start with fewer than
$r_1$ or $r_2$ mismatches, rather than exactly zero.
To handle these terms, we decompose the states with
few mismatches according to which qubits are mismatched.
By flipping the reference states on those qubits,
each such pattern becomes a zero-mismatch subspace,
allowing us to apply the original localization bound.

\begin{lemma}[Allowing a Few Initial Mismatches]
\label{lem:recenter}
Assume $\mathcal B_q(s,t)$ for every $0\le s<t$
at some fixed depth $q$. For any $\alpha,\delta\ge0$
and $\beta>\max\{\alpha,\delta\}$, every
depth-at-most-$q$ circuit $V$ and mismatch-count
operators $A,M$ satisfy, for sufficiently large $N$,
\begin{align}
\norm{\Pi^M_{\ge N^\beta}V\Pi^A_{=0}V^\dagger
\Pi^M_{<N^\delta}}
\le e^{-N^\alpha}.
\label{eq:formal-low-source}
\end{align}
\end{lemma}

\begin{proof}
Choose $\gamma, \eta > 0$ such that $\max\{\alpha,\delta\}<\gamma<\eta<\beta$. We first decompose the initial subspace according
to which qubits are mismatched. For each subset $F$
of the qubits counted by $M$, with $|F|<N^\delta$,
let $M_F$ be obtained by flipping the reference
state on each qubit in $F$. Then $\Pi^{M_F}_{=0}$
projects onto states with mismatches precisely
on $F$, and hence
\begin{align}
\Pi^M_{<N^\delta}
=\sum_{|F|<N^\delta}\Pi^{M_F}_{=0}.
\end{align}
We now fix the subset $F$ and apply localization to the corresponding summand.
Flipping the reference states on $F$ changes the
mismatch count of any product-basis string by at
most $|F|$. Thus, any string with at least $N^\beta$
mismatches relative to $M$ has at least
$N^\beta-|F|\ge N^\eta$ mismatches relative
to $M_F$, for sufficiently large $N$.
Consequently,
\begin{align}
\norm{\Pi^M_{\ge N^\beta}V\Pi^A_{=0}V^\dagger
\Pi^{M_F}_{=0}}
&\le
\norm{\Pi^{M_F}_{\ge N^\eta}V\Pi^A_{=0}V^\dagger
\Pi^{M_F}_{=0}}
\le e^{-N^\gamma},
\end{align}
where the last inequality follows from
$\mathcal B_q(\gamma,\eta)$.
Finally, there are at most
$(N+1)^{\lceil N^\delta\rceil}$ possible subsets
$F$. Summing their contributions gives
\begin{align}
\norm{\Pi^M_{\ge N^\beta}V\Pi^A_{=0}V^\dagger
\Pi^M_{<N^\delta}}
&\le\exp\!\left(O(N^\delta\log N)-N^\gamma\right)
\le e^{-N^\alpha},
\end{align}
for sufficiently large $N$, since
$\gamma>\max\{\alpha,\delta\}$.
\end{proof}

We can now apply \Cref{lem:three-factor} to the operators $T_i$ arising from the reflection
expansion. The first term is controlled directly
by the depth-$(d-1)$ induction hypothesis, and the
other two by \Cref{lem:recenter}. This gives the
desired bound for small-support projections.

\begin{lemma}[Depth Reduction for Small-Support Projections]
\label{lem:small}
Assume $\mathcal B_{d-1}(s,t)$ for every $0\le s<t$.
Fix $0\le u<t$. For all sufficiently large $N$,
every depth-at-most-$d$ circuit $U$, mismatch-count
operator $A$ supported on at most $N^u$ qubits
and mismatch-count operator $M$ satisfy
\begin{align}
\norm{\Pi^M_{\ge N^t}U\Pi^A_{=0}U^\dagger\Pi^M_{=0}}
\le e^{-N^u}.
\label{eq:formal-small-support}
\end{align}
\end{lemma}

\begin{proof}
First, absorb the initial single-qubit gates into
$\Pi^A_{=0}$ and write $U=VR$, as in \cref{sec:formal-induction}. Since $\Pi^A_{=0}$ is supported on at most
$N^u$ qubits, \Cref{eq:reflection-expansion}
expresses its conjugation through $R$ as a
sum with total coefficient weight at most
$9^{N^u}$. By \Cref{eq:overview-three-projections},
each term has the form $T_1T_2T_3$, where
each $T_i$ is a product projection evolved
through the depth-$(d-1)$ circuit $V$.

We can now bound each such product using the
induction hypothesis. Choose exponents
$u<v<\tau_1<\tau_2<t$ and apply
\Cref{lem:three-factor} with thresholds
$N^{\tau_1},N^{\tau_2},N^t$. This gives
\begin{align}
\norm{\Pi^M_{\ge N^t}T_1T_2T_3\Pi^M_{=0}}
&\le \norm{\Pi^M_{\ge N^{\tau_1}}T_3\Pi^M_{=0}} +\norm{\Pi^M_{\ge N^{\tau_2}}T_2\Pi^M_{<N^{\tau_1}}} + \norm{\Pi^M_{\ge N^t}T_1\Pi^M_{<N^{\tau_2}}}.
\end{align}
From $\mathcal B_{d-1}(v,\tau_1)$, the first term can be bounded by $e^{-N^v}$. The second
and third terms satisfy the same bound by
\Cref{lem:recenter}, since
$v<\tau_1<\tau_2<t$. Thus, each product contributes at most
$3e^{-N^v}$. Summing over the reflection
expansion, we conclude that
\begin{align}
\norm{\Pi^M_{\ge N^t}U\Pi^A_{=0}U^\dagger\Pi^M_{=0}}
&\le 3\cdot 9^{N^u}e^{-N^v}\le e^{-N^u}
\end{align}
\end{proof}

\noindent We have now established depth reduction for product
projections which are supported on sufficiently few qubits. The remaining challenge
is that the projector $\Pi^A_{=0}$ appearing in our localization bound may indeed be supported on all $N$ qubits. We will overcome this by showing that it can be sufficiently well approximated by projections of small support when inputs are guaranteed to be in the low-mismatch regime, which will suffice to prove the induction.

\subsubsection{A Low-Degree Substitute for the Zero-Mismatch Projector}
\label{sec:formal-polynomial}
\label{idea:interval-filter}

Recall that the mismatch-count operator is
\begin{align}
A=\sum_{i\in S}\Pi_i^A,
\qquad
\Pi_i^A=(I-\ket{v_i}\bra{v_i})_i.
\end{align}
For $T\subseteq S$, let $\Pi_T^A=\prod_{i\in T}\Pi_i^A$,
with $\Pi_\varnothing^A=I$.
The zero-mismatch projector is an AND of the individual
agreement tests, which expands as
\begin{align}
\Pi^A_{=0}
=\prod_{i\in S}(I-\Pi_i^A)
=\sum_{T\subseteq S}(-1)^{|T|}\Pi_T^A.
\label{eq:exact-product-expansion}
\end{align}
Unfortunately, this exact expansion contains $2^{|S|}$
terms, some supported on all $|S|$ qubits. Instead,
we approximate the AND by a low-degree polynomial
$p(A)$, which can be expanded into product projections
of much smaller support.

To obtain sufficiently low degree, we only require
$p(0)=1$ and $|p(j)|\le\epsilon$ for $1\le j<h$ (for some parameter $h$ which we will specify later),
allowing the polynomial to grow for larger mismatch
counts. 
Although $p(A)$ may therefore differ substantially
from $\Pi^A_{=0}$ on states with at least $h$
mismatches, we will use localization to bound
the error introduced by this approximation.
Specifically, we will leverage the following relatively standard polynomial approximation for the $n$-bit AND function:
\begin{fact}[Polynomial Approximation \cite{NisanSzegedy}]
\label{lem:scalar-filter}
For every integer $h\ge2$ and $0<\epsilon\le1/3$, there
is a real polynomial $p$ satisfying $p(0)=1$ and
$|p(j)|\le\epsilon$ for all integers $1\le j<h$, with
\begin{align}
K:=\deg p\le h-1,
\qquad
K=O\!\left(\sqrt{h\log(1/\epsilon)}\right).
\label{eq:formal-filter-degree}
\end{align}
\end{fact}
\noindent  This polynomial gives us the desired low degree,
but we must also ensure that expanding $p(A)$ into
small-support projections does not introduce too large
a cost. Since we will apply \Cref{lem:small} to each
term and then sum the resulting bounds, large
coefficients could overwhelm the exponential decay.
The following lemma shows that the total coefficient
weight is sufficiently small:

\begin{lemma}[Polynomial Expansion into Product Projections]
\label{lem:newton}
Let $A=\sum_{i\in S}\Pi_i^A$ be a mismatch-count operator.
If $p$ has degree $K$ and $|p(j)|\le1$ for
$0\le j\le K$, then
\begin{align}
p(A)
&=\sum_{\substack{T\subseteq S\\|T|\le K}}c_T\Pi_T^A, \qquad
\sum_T|c_T|\le(K+1)(2N)^K.
\label{eq:polynomial-product-expansion}
\end{align}
In particular, every term is supported on at most $K$
qubits and $\norm{p(A)}\le(K+1)(2N)^K$.
\end{lemma}

\begin{proof}
Expand $p$ in the Newton basis.
\begin{align}
p(x)=\sum_{k=0}^K a_k\binom{x}{k},\quad \text{where} \quad
a_k=\sum_{j=0}^k(-1)^{k-j}\binom{k}{j}p(j).
\end{align}
Binomial inversion gives the second identity, and
$|p(j)|\le1$ implies $|a_k|\le2^k$. Since the
$\Pi_i^A$ commute and are projections,
\begin{align}
\binom{A}{k}
=\sum_{\substack{T\subseteq S\\|T|=k}}\Pi_T^A.
\end{align}
Indeed, on a basis state with $j$ mismatches, both sides
have eigenvalue $\binom{j}{k}$. Substituting into the
Newton expansion gives $c_T=a_{|T|}$ and
\begin{align}
\sum_T|c_T|
&\le\sum_{k=0}^K2^k\binom{|S|}{k}
\le(K+1)(2N)^K.
\end{align}
The norm bound follows because each $\Pi_T^A$ is a
projection.
\end{proof}

\noindent  The polynomial from \Cref{lem:scalar-filter} satisfies
the hypotheses of \Cref{lem:newton} since $K<h$.
Thus, $p(A)$ is a linear combination of product
projections supported on at most $K$ qubits, with
total coefficient weight $\exp(O(K\log N))$.
Each $\Pi_T^A$ is a zero-mismatch projector in
an appropriate product basis on $T$, so we can
apply \Cref{lem:small} to each term and sum the
resulting bounds.

However, bounding $p(A)$ is not enough to establish
localization for $\Pi^A_{=0}$. As mentioned, our polynomial only
approximates $\Pi^A_{=0}$ on states with fewer than
$h$ mismatches, and may differ substantially on
states with more mismatches. We must therefore
show that replacing $\Pi^A_{=0}$ by $p(A)$ does
not introduce a large error into the localization
bound. We will accomplish this using localization
at a larger mismatch threshold for the reversed
circuit $U^\dagger$.

\subsubsection{Controlling the Error of the Polynomial Approximation}
\label{idea:squaring}
We have shown how to bound $p(A)$ using localization
at smaller circuit depth. However, $p(A)$ only
approximates $\Pi^A_{=0}$ on states with fewer than
$h$ mismatches, and may be large elsewhere.
We must therefore justify replacing $\Pi^A_{=0}$
by $p(A)$ in the localization bound.

To see the difficulty, consider making this substitution
directly. Splitting the approximation error into states
with fewer than $h$ mismatches and those with at least
$h$ gives
\begin{align}
&\norm{\Pi^M_{\ge r}U(\Pi^A_{=0}-p(A))U^\dagger\Pi^M_{=0}}\le \epsilon+
\norm{p(A)}\norm{\Pi^A_{\ge h}U^\dagger\Pi^M_{=0}}.
\end{align}
The first term is small by construction, but the second need not be. In particular, the state obtained by applying $U^\dagger$ to the zero-mismatch subspace of $M$ could have substantial support on states with at least $h$ mismatches relative to $A$. Thus, the localization hypothesis alone does not control this error.

The key idea is to square the localization norm before
making the substitution. This produces two copies of
$\Pi^A_{=0}$, allowing us to replace one by $p(A)$
while keeping the other exact. The approximation
error can then be bounded by
\begin{align}
\norm{p(A)}
\norm{\Pi^A_{\ge h}U^\dagger\Pi^M_{=0}U\Pi^A_{=0}}.
\end{align}
The remaining exact projector restricts the input
to the zero-mismatch subspace of $A$, so this
expression is controlled by localization for the
reversed circuit $U^\dagger$, at the larger threshold
$h$. In effect, this allows us to make use of the approximation guarantees of localization and the approximate polynomial in tandem.

\begin{lemma}[Squaring Retains an Exact Projector]
\label{lem:squared-comparison}
Let $U$ be any $\QAC^0$ unitary, $A,M$ mismatch-count operators,
and $r>0$. For $h\ge2$, $0<\epsilon\le1/3$, and $p$
as in \Cref{lem:scalar-filter},
\begin{align}
\norm{\Pi^M_{\ge r}U\Pi^A_{=0}U^\dagger\Pi^M_{=0}}^2
&\le\norm{\Pi^M_{\ge r}Up(A)U^\dagger\Pi^M_{=0}}+\epsilon+\norm{p(A)}
\norm{\Pi^A_{\ge h}U^\dagger\Pi^M_{=0}U\Pi^A_{=0}}.
\label{eq:formal-master}
\end{align}
\end{lemma}

\begin{proof}
Write $E=\Pi^M_{\ge r}$, $Q=\Pi^M_{=0}$,
and $P=\Pi^A_{=0}$ for brevity. Since $P$ is
a projector, squaring the localization norm gives
\begin{align}
\norm{EUPU^\dagger Q}^2
=\norm{EUPU^\dagger QUPU^\dagger E}.
\end{align}
We now replace only the first copy of $P$ by
$p(A)+(P-p(A))$, keeping the second copy exact.
By the triangle inequality,
\begin{align}
\norm{EUPU^\dagger Q}^2
&\le\norm{EUp(A)U^\dagger Q}
+\norm{(P-p(A))U^\dagger QUP},
\label{idea:square}
\end{align}
where we have dropped factors of norm at most one.

It remains to bound the approximation error in the
second term. We split according to whether $A$
has fewer than $h$ mismatches or at least $h$.
By construction, $p(A)$ approximates $P$ to
error $\epsilon$ below this cutoff, so
\begin{align}
\norm{(P-p(A))\Pi^A_{<h}}\le\epsilon.
\end{align}
Above the cutoff, $P$ vanishes, giving
$(P-p(A))\Pi^A_{\ge h}=-p(A)\Pi^A_{\ge h}$.
Combining these observations,
\begin{align}
\norm{(P-p(A))U^\dagger QUP}
&\le\epsilon+
\norm{p(A)}
\norm{\Pi^A_{\ge h}U^\dagger QUP}.
\label{idea:inverse}
\end{align}
Crucially, the exact projector $P$ remains on
the right, so the last term has the form of a
localization bound for $U^\dagger$, with threshold
$h$. Substituting this estimate into
\Cref{idea:square} proves the lemma.
\end{proof}

\begin{figure}[t!]
\centering
\begin{tikzpicture}[x=1cm,y=2.0cm]
% The background is conceptual, rather than a fitted probability density.
\shade[left color=white,right color=TransportPlum!4]
 (0,-.08) rectangle (5.3,2.12);
\shade[left color=TransportPlum!4,right color=TransportPlum!12]
 (5.3,-.08) rectangle (6.5,2.12);
\shade[left color=TransportPlum!12,right color=TransportPlum!80]
 (6.5,-.08) rectangle (9.2,2.12);
\shade[left color=TransportPlum!80,right color=TransportPlum!45!black]
 (9.2,-.08) rectangle (12.3,2.12);
\draw[Ink!20,line width=.4pt] (0,2.12)--(12.3,2.12);

% The blue band marks a chosen error tolerance before the cutoff.
\fill[TransportTeal!16!cyan!12] (1,0) rectangle (8,.13);
\draw[TransportTeal!80!black,densely dashed,line width=.55pt]
 (0,.13)--(8,.13);
\draw[TransportTeal!80!black,line width=.55pt] (-.07,.13)--(0,.13);
\node[font=\small,text=TransportTeal!80!black,anchor=east]
 at (-.15,.13) {$\epsilon$};
\draw[densely dashed,TransportPlum!90!black,line width=.7pt]
 (8,-.08)--(8,2.12);
\node[font=\small,text=TransportPlum!65!black,anchor=south east]
 at (7.8,1.91) {cutoff};

\draw[-{Latex[length=2mm]},Ink!75,line width=.7pt]
 (0,0)--(12.55,0);
\draw[-{Latex[length=2mm]},Ink!75,line width=.7pt]
 (0,-.08)--(0,2.22);
\node[rotate=90,font=\small,text=Ink] at (-.9,1.03)
 {Filter magnitude $|p(j)|$};
\node[font=\small,text=Ink] at (6.15,-.42)
 {Excitation number $j$};

\foreach \x/\lab in {0/0,1/1,8/h}{
 \draw[Ink!70,line width=.5pt] (\x,0)--(\x,-.045);
 \node[font=\small,text=Ink,anchor=north] at (\x,-.065) {$\lab$};
}
\draw[Ink!70,line width=.5pt] (-.07,1)--(.07,1);
\node[font=\small,text=Ink,anchor=east] at (-.15,1) {$1$};

% A degree-six filter: the original Chebyshev filter multiplied by
% (1-j/11.6), introducing a zero beyond the cutoff.
% p(j) = T_5((j-4.5)/3.5) / T_5(-9/7) * (1-j/11.6).
% T_5(z)=16z^5-20z^3+5z, and T_5(-9/7)=-338409/16807.
\pgfmathdeclarefunction{weightedfilter}{1}{%
  \pgfmathparse{abs((16*((#1-4.5)/3.5)^5
                    -20*((#1-4.5)/3.5)^3
                    +5*((#1-4.5)/3.5))
                    /(-3384.09/168.07)*(1-#1/11.6))}%
}
\draw[white,line width=3.8pt,line cap=round,line join=round]
  plot[domain=0:12.3,samples=401,variable=\j]
    (\j,{weightedfilter(\j)});
\draw[TransportTeal,line width=1.6pt,line cap=round,line join=round,
  -{Latex[length=2.5mm]}]
  plot[domain=0:12.3,samples=401,variable=\j]
    (\j,{weightedfilter(\j)});

% Ideal zero-sector indicator values, drawn above the curve and halo.
\fill[black] (0,1) circle (2.2pt);
\foreach \j in {1,...,12}{\filldraw[fill=black,draw=white,line width=.45pt] (\j,0) circle (1.8pt);}
\node[font=\small,text=TransportTeal!80!black,anchor=west]
 at (.34,1.08) {$p(0)=1$};

\node[font=\small,text=TransportTeal!75!black,align=center]
 at (4.2,.43) {Good approximation\\$|p(j)|\le\epsilon$};

\node[font=\small,text=white,align=center]
 at (10.25,1.53) {Polynomial may\\grow rapidly};
\draw[-{Latex[length=1.8mm]},white,line width=.6pt]
 (11.15,1.43) to[out=-12,in=150] (11.98,1.03);
\end{tikzpicture}
\caption{\textbf{Small probability weight compensates for polynomial growth.}
Black dots mark the ideal values, one at zero and zero at positive integers.
The light-blue band marks the error tolerance $\epsilon$ up to the cutoff
$h$. Beyond this cutoff, the polynomial magnitude need not remain
small or grow monotonically. Darker background shading schematically
indicates smaller probability weight in the high-excitation sectors
of the error term after applying the exact projectors, without
renormalization. The proof controls the total tail weight rather
than assuming that the individual sector weights decrease monotonically.}
\label{fig:polynomial-cutoff}
\label{fig:weighted-filter}
\end{figure}
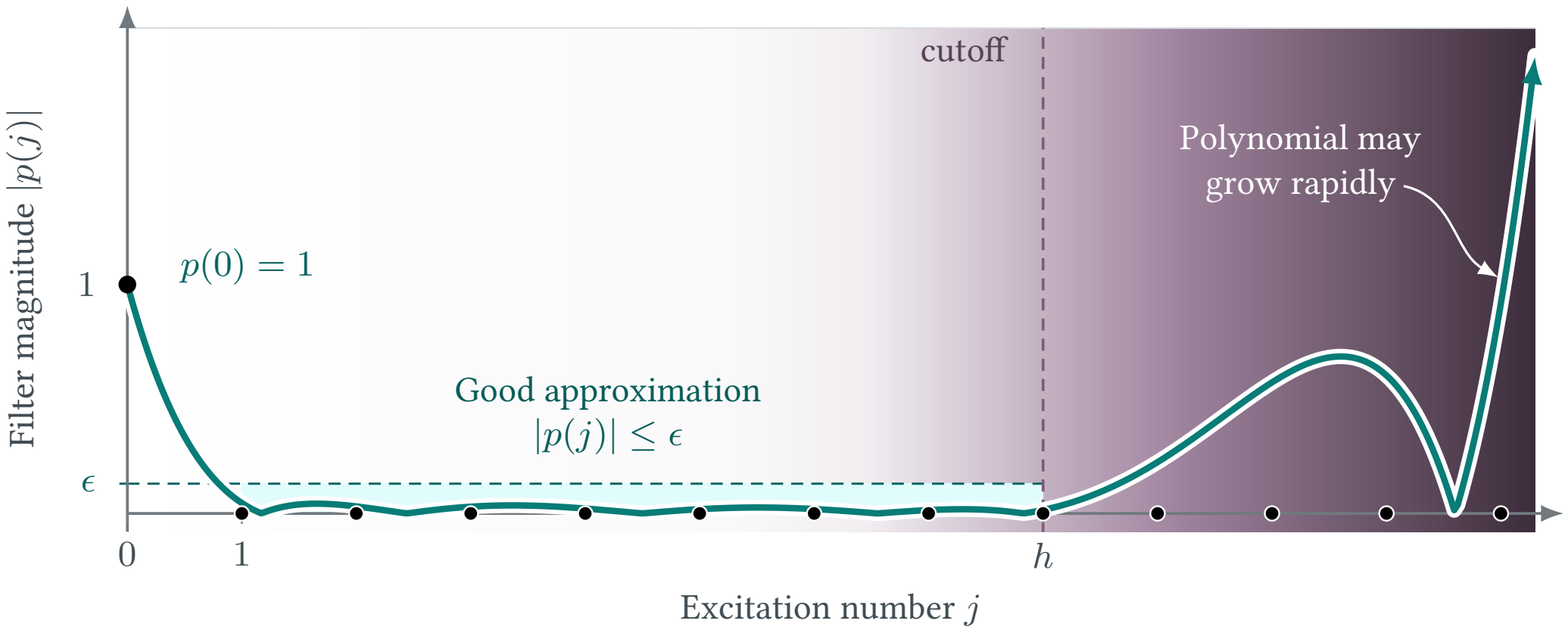

\noindent  \Cref{eq:formal-master} brings together the two
induction hypotheses needed to prove localization.
By \Cref{lem:newton,lem:small}, the polynomial term
is controlled at depth $d-1$. The approximation
error is controlled at the same depth $d$, using
localization for the reversed circuit $U^\dagger$
at a larger mismatch threshold $h$. The remaining task is to choose the polynomial
degree and cutoff so that both bounds are sufficiently
small. In particular, the decay at the larger threshold
must compensate for the coefficient weight of the
polynomial expansion. This tradeoff is illustrated
in \Cref{fig:weighted-filter}.

\FloatBarrier

\subsection{Closing the Induction}
\label{sec:finish}
\label{idea:reverse}

We now have all the ingredients necessary to complete
the induction. Recall from \Cref{eq:formal-master}
that we must control both the polynomial approximation
and its error. The key is to choose the polynomial
degree small enough for depth reduction, while
ensuring that the approximation error is sufficiently
small. More precisely, choosing the cutoff $h=\lceil N^b\rceil$
and error $\epsilon=e^{-4N^s}$ gives a polynomial
of degree $K=O(N^{(s+b)/2})$. To apply
\Cref{lem:small} at threshold $N^t$, we need
$K\le N^w$ for some $w<t$. This is possible
precisely when $b<2t-s$, giving the following
backward induction step.

\begin{lemma}[Backward Induction Step]
\label{lem:backward}
Assume $\mathcal B_{d-1}(s',t')$ for every
$0\le s'<t'$. Whenever $0\le s<t<b<2t-s$,
\begin{align}
\mathcal B_d(t,b)\Longrightarrow\mathcal B_d(s,t).
\end{align}
\end{lemma}

\begin{proof}
Fix a depth-$d$ $\QAC$ circuit $U$ and mismatch-count
operators $A,M$. We may assume $t\le1$, since
otherwise the conclusion is trivial. Set $h=\lceil N^b\rceil$ and
$\epsilon=e^{-4N^s}$. By \Cref{lem:scalar-filter},
there is a polynomial $p$ of degree
$K=O(N^{(s+b)/2})$. Since $b<2t-s$,
we can choose an exponent $w$ satisfying
\begin{align}
\frac{s+b}{2}<w<t.
\end{align}
We will use this exponent to bound the polynomial
term in \Cref{eq:formal-master}. By \Cref{lem:newton}, we can expand
\begin{align}
p(A)&=\sum_{|T|\le K}c_T\Pi_T^A,
\qquad
\sum_T|c_T|,\ \norm{p(A)}
\le L_N:=(K+1)(2N)^K.
\end{align}
For sufficiently large $N$, each $\Pi_T^A$
is supported on at most $K\le N^w$ qubits.
Moreover, the total coefficient weight satisfies
\begin{align}
\log L_N
=O(N^{(s+b)/2}\log N)=o(N^w).
\label{eq:coefficient-slack}
\end{align}
Thus, the decay $e^{-N^w}$ from depth reduction
is strong enough to compensate for the coefficients.
Applying \Cref{lem:small} to each term gives
\begin{align}
\norm{\Pi^M_{\ge N^t}Up(A)U^\dagger\Pi^M_{=0}}
\le L_Ne^{-N^w}\le\epsilon,
\label{eq:formal-polynomial-bound}
\end{align}
where the last inequality holds for sufficiently
large $N$, since $s<w$.

It remains to bound the approximation error.
Here we use the assumed same-depth statement
$\mathcal B_d(t,b)$, applied to the reversed
circuit $U^\dagger$ with $A$ and $M$ exchanged.
Since $h\ge N^b$, this gives
\begin{align}
\norm{\Pi^A_{\ge h}U^\dagger\Pi^M_{=0}U\Pi^A_{=0}}
\le e^{-N^t}.
\label{eq:formal-reversed-bound}
\end{align}
The error term in \Cref{eq:formal-master} is
therefore at most
$\norm{p(A)}e^{-N^t}\le L_Ne^{-N^t}
\le\epsilon$, where we again use
\Cref{eq:coefficient-slack} and $w<t$. We have now bounded all three terms in
\Cref{eq:formal-master} by $\epsilon$.
Consequently,
\begin{align}
\norm{\Pi^M_{\ge N^t}U\Pi^A_{=0}U^\dagger\Pi^M_{=0}}^2
\le 3e^{-4N^s}\le e^{-2N^s}.
\end{align}
Taking square roots proves $\mathcal B_d(s,t)$.
\end{proof}

We have shown that localization at a larger
mismatch threshold implies localization at a
smaller one, provided the theorem holds at
depth $d-1$. To complete the proof, we will
apply this implication repeatedly, starting
from a threshold above $N$, where localization
is trivial. The backward step requires three consecutive
exponents $s<t<b$ to satisfy $b<2t-s$.
Equivalently, the gap $b-t$ must be smaller
than $t-s$. We therefore construct a sequence
of increasing thresholds whose consecutive
gaps decrease geometrically, but whose total
increase is large enough to exceed $1$.

\begin{proof}[Completion of the proof of \Cref{thm:zero-localization}]
The depth-zero case follows from \Cref{lem:base}.
Assume the theorem holds at depth $d-1$, and
fix $0\le s<t\le1$. We want to establish $\mathcal B_d(s,t)$ by repeatedly
applying \Cref{lem:backward}, starting from a mismatch
threshold larger than $N$, where localization is trivial.
To do so, we construct an increasing sequence of
exponents $\tau_0,\tau_1,\ldots$, beginning with
$\tau_0=s$ and $\tau_1=t$. Each $\tau_j$ corresponds
to a mismatch threshold $N^{\tau_j}$.

Recall that the backward step requires each successive
gap to be smaller than the preceding one. We therefore
choose the gaps to decrease geometrically. Let
$g=t-s$ be the initial gap and set $q=1-g/2\in(0,1)$.
Define, for $j\ge0$,
\begin{align}
\tau_0=s,
\qquad
\tau_{j+1}-\tau_j=gq^j.
\label{eq:threshold-chain}
\end{align}
Since $q<1$, the gaps decrease strictly, so
\begin{align}
\tau_{j-1}<\tau_j<\tau_{j+1}
<2\tau_j-\tau_{j-1}.
\end{align}
Thus, every three consecutive exponents satisfy
the condition of \Cref{lem:backward}. We also need the sequence to eventually exceed $1$.
Our choice of $q$ ensures that the total increase
in the exponents is $2$, since
\begin{align}
\lim_{j\to\infty}\tau_j
=s+\frac{g}{1-q}=s+2>1.
\end{align}
Hence, there is a finite first index $J$ with
$\tau_J>1$. Since no state on $N$ qubits can
have more than $N$ mismatches, the bound
$\mathcal B_d(\tau_{J-1},\tau_J)$ holds trivially.

Starting from this bound, we apply \Cref{lem:backward}
repeatedly, moving backward through the sequence
until we reach the desired bound
\begin{align}
\mathcal B_d(\tau_{J-1},\tau_J)
&\Longrightarrow\mathcal B_d(\tau_{J-2},\tau_{J-1})
\Longrightarrow\cdots
\Longrightarrow\mathcal B_d(\tau_0,\tau_1)
=\mathcal B_d(s,t).
\end{align}
Since the sequence has finitely many steps,
depending only on $s,t$ and not on $N$, we can
take $N$ sufficiently large for every application
of the backward step. This completes the
induction on depth.
\end{proof}

\noindent As an immediate consequence, the extension of
localization to a small number of initial
mismatches, previously established in
\Cref{lem:recenter}, now holds at every fixed depth.

\begin{corollary}
\label{cor:low-high}
Fix a constant depth $d$, exponents $\alpha,\delta\ge0$,
and $\beta>\max\{\alpha,\delta\}$. For sufficiently
large $N$, every depth-$d$ $\QAC$ circuit $U$
and mismatch-count operators $A,M$ satisfy
\begin{align}
\norm{\Pi^M_{\ge N^\beta}U\Pi^A_{=0}U^\dagger
\Pi^M_{<N^\delta}}
\le e^{-N^\alpha}.
\label{eq:low-high-localization}
\end{align}
\end{corollary}

\begin{proof}
Apply \Cref{lem:recenter} at depth $q=d$,
using \Cref{thm:zero-localization}.
\end{proof}

\section{How Close were Humans to the Proof?}
\label{sec:literature}

As we just saw, the OpenAI proof is remarkably simple
and concise. Yet, as we saw in earlier sections, there
was substantial ongoing work and progress being made
by human researchers toward a resolution of Moore's
conjecture. This raises several natural questions:
\begin{quote}
\centering
\emph{
How close had human researchers come?\\
What was missing from earlier approaches?\\
Did AI contribute a genuinely novel mathematical insight?}
\end{quote}
To address these questions, we revisit the earlier
literature to identify which of the key ideas and
techniques in the OpenAI proof were already present
in prior work. We argue that many of
its central ingredients had close precedents, both
in the study of \QAC$^0$ and in seemingly unrelated
areas of quantum many-body theory, particularly the
literature on approximate ground-space projectors
(AGSPs) and polynomial approximation. In our view,
the most distinctive contribution of the OpenAI proof
was recognizing how to combine these ideas into a
self-reinforcing localization argument.

Concretely, we believe that the OpenAI proof made two key conceptual
advances. First, it replaced the goal of approximating
an entire evolved operator with a weaker localization
property, a viewpoint that itself had precedents in
earlier work. Second, this viewpoint is combined with
polynomial-approximation techniques that tolerate large
errors outside a restricted spectral range. The most novel insight, however, was the remarkably
versatile use of the localization invariant throughout
the proof. The same invariant is used in different ways
to reduce circuit depth, accommodate changes in the
reference product basis, and even control the
approximation errors arising in its own proof.
The resulting recursive argument is surprisingly
elegant and elementary, relying not on sophisticated
new mathematical machinery, but on a carefully chosen
invariant and a clever organization of relatively
simple ideas.

\subsection{From Global Approximation to Localization}
\label{sec:pauli_conc}
\label{idea:nekomata}
\label{idea:schrodinger}
\label{idea:block-approximation}

Perhaps the closest predecessor to the OpenAI proof
was the work of Anshu, Dong, Ou, and Yao~\cite{ADOY},
subsequently improved by Dong, Ou, and Yao~\cite{DOY}.
As discussed in \Cref{sec:qac0_lower_bounds}, their
approach overcame a major limitation of earlier lower
bounds by replacing average-case approximations with
low-degree approximations in operator norm.
In particular, it is shown in the former paper that the entire
Heisenberg-evolved output measurement of a depth-$d$
\QAC$^0$ circuit on $N$ qubits admits a polynomial
approximation of degree
$\widetilde O(N^{1-3^{-d}})$, with the exponent
subsequently improved to $1-2^{-d}$ by~\cite{DOY}.
Even more strikingly, Anshu et al.\ showed that
their approach was remarkably close to resolving
Moore's conjecture. By exploiting the recursive
structure of Parity, they established a bootstrapping
argument showing that improving the ancilla lower
bound from $n^{1+\exp(-\Theta(d))}$ to
$n^{1+\exp(-o(d))}$ would suffice to rule out
Parity in \QAC$^0$ altogether~\cite{ADOY}.
Thus, their work had not only established the
strongest known ancilla lower bounds at arbitrary
constant depth, but had also identified a concrete
small quantitative improvement that would complete the proof.

However, there was an apparent barrier to closing
this seemingly small gap. The approach of Anshu et al.\ seeks to
approximate the entire evolved operator in operator
norm, which is a demanding objective. Indeed, even uniformly
approximating a single $w$-bit $\AND$ or $\OR$
function to constant error requires polynomial
degree $\Theta(\sqrt{w})$
~\cite{NisanSzegedy,Paturi}. Consequently, the
low-degree approximations used for individual
wide gates in~\cite{ADOY} are already essentially
optimal. Although this does not rule out improving
their overall operator-norm bounds, it suggests
that closing the remaining gap would require more
than simply refining the evolved operator approximation.

One of the key insights of the OpenAI proof was
recognizing that approximating the entire evolved
operator is actually \emph{more than is necessary}
to rule out Parity. Recall that the reductions of Moore
and Rosenthal, reviewed in
\Cref{prop:moore_equivalence,prop:rosenthal_equivalence},
relate Parity to the preparation of CAT and nekomata
states, which have significant amplitude on the two
maximally separated Hamming-weight strings,
$0^n$ and $1^n$. Gretta, Gupta, and Joshi later
showed that this requirement could be weakened
considerably~\cite{FourierGGJ}. In particular, even
states whose measurement distribution is sufficiently polarized between high and low Hamming weight outcomes can be bootstrapped into exact nekomata.
Thus, to rule out Parity, it suffices to show that
\QAC$^0$ circuits cannot simultaneously establish
appreciable probability in these widely separated
Hamming-weight regions.

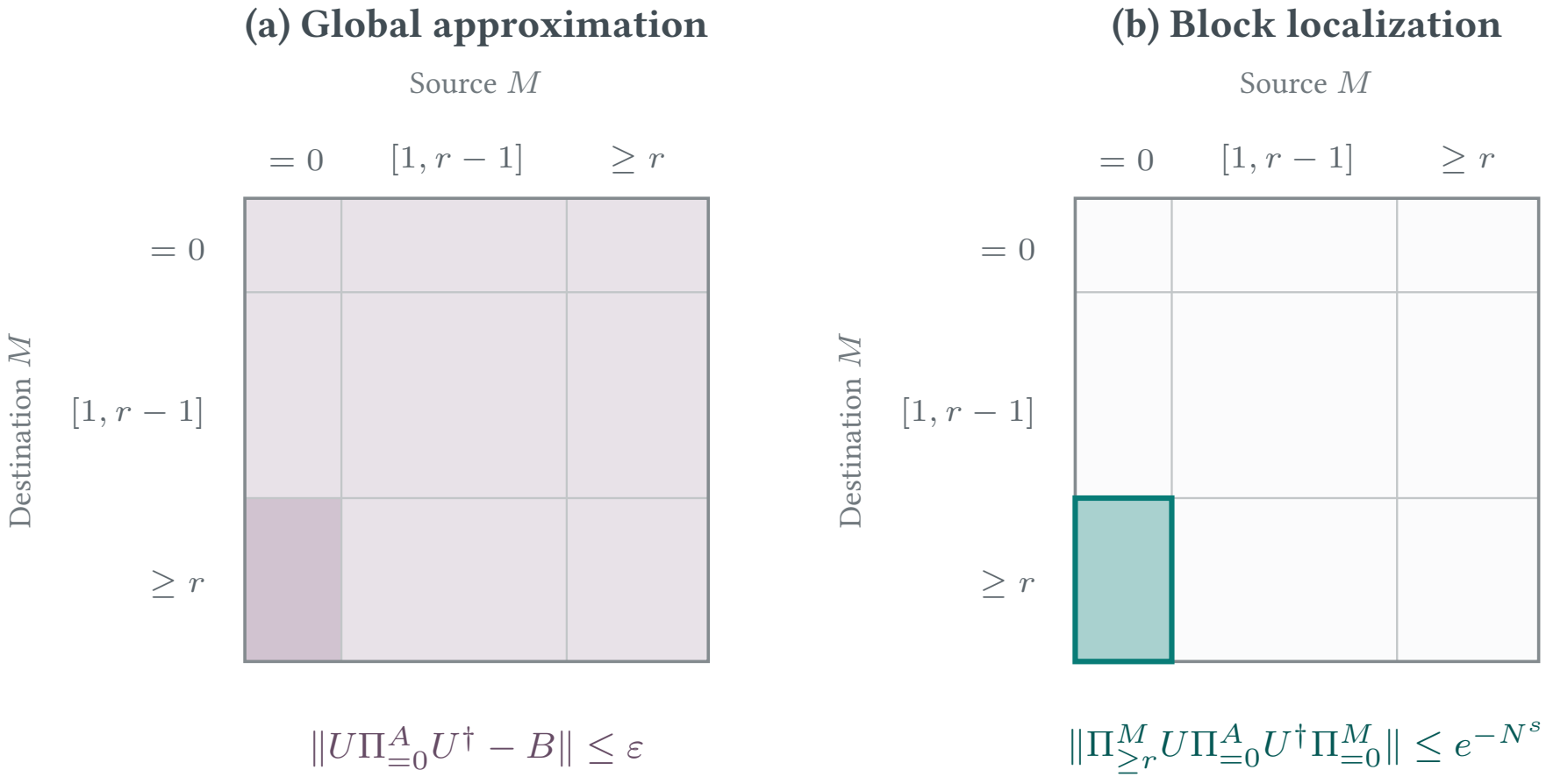
\begin{figure}[h!]
\centering
\resizebox{0.82\linewidth}{!}{%
\begin{tikzpicture}[
  x=1cm,y=1cm,>=Latex,
  font=\small,text=Ink,
  paneltitle/.style={font=\small\bfseries,text=Ink},
  axislabel/.style={font=\scriptsize,text=Ink!75},
  ticklabel/.style={font=\scriptsize,text=Ink!85},
  formula/.style={font=\footnotesize,text=Ink},
  gridline/.style={draw=Ink!32,line width=.45pt},
  outline/.style={draw=Ink!65,line width=.7pt}
]

\path[use as bounding box] (-0.75,0.20) rectangle (13.20,6.35);

% Common layout for both panels
% Blocks correspond to =0, [1,r-1], and >=r mismatch sectors.
\foreach \sx in {1.55,8.00}{%
  \begin{scope}[shift={(\sx,0)}]
    \fill[Ink!2] (0,1.25) rectangle (3.60,4.85);

    \node[axislabel] at (1.80,5.75) {Source $M$};

    \node[ticklabel] at (0.40,5.15) {$=0$};
    \node[ticklabel] at (1.65,5.15) {$[1,r-1]$};
    \node[ticklabel] at (3.05,5.15) {$\ge r$};

    \node[ticklabel,anchor=east] at (-0.18,4.45) {$=0$};
    \node[ticklabel,anchor=east] at (-0.18,3.18) {$[1,r-1]$};
    \node[ticklabel,anchor=east] at (-0.18,1.85) {$\ge r$};

    % moved left so it does not overlap the tick labels
    \node[axislabel,rotate=90] at (-1.75,3.05) {Destination $M$};
  \end{scope}
}

% Panel (a)
\begin{scope}[shift={(1.55,0)}]
  \node[paneltitle] at (1.80,6.18) {(a) Global approximation};

  \fill[TransportPlum!19] (0,1.25) rectangle (3.60,4.85);
  \fill[TransportPlum!39] (0,1.25) rectangle (0.75,2.52);

  \draw[gridline] (0.75,1.25)--(0.75,4.85);
  \draw[gridline] (2.50,1.25)--(2.50,4.85);
  \draw[gridline] (0,2.52)--(3.60,2.52);
  \draw[gridline] (0,4.12)--(3.60,4.12);

  \draw[outline] (0,1.25) rectangle (3.60,4.85);

  \node[formula,text=TransportPlum!75!black] at (1.80,0.58)
    {$\|U\Pi^A_{=0}U^\dagger-B\|\le\varepsilon$};
\end{scope}

% Panel (b)
\begin{scope}[shift={(8.00,0)}]
  \node[paneltitle] at (1.80,6.18) {(b) Block localization};

  \fill[TransportTeal!35] (0,1.25) rectangle (0.75,2.52);

  \draw[gridline] (0.75,1.25)--(0.75,4.85);
  \draw[gridline] (2.50,1.25)--(2.50,4.85);
  \draw[gridline] (0,2.52)--(3.60,2.52);
  \draw[gridline] (0,4.12)--(3.60,4.12);

  \draw[outline] (0,1.25) rectangle (3.60,4.85);
  \draw[TransportTeal,line width=1.2pt] (0,1.25) rectangle (0.75,2.52);

  \node[formula,text=TransportTeal!72!black] at (1.80,0.58)
    {$\|\Pi^M_{\ge r}U\Pi^A_{=0}U^\dagger\Pi^M_{=0}\|\le e^{-N^s}$};
\end{scope}

\end{tikzpicture}%
}
\caption{\textbf{Global polynomial approximation versus block localization.}
The evolved projector $U\Pi^A_{=0}U^\dagger$ is decomposed into
blocks according to the mismatch count associated with $M$.
(a) The approach of Anshu, Dong, Ou, and Yao~\cite{ADOY} seeks
a low-degree approximation $B$ to the entire evolved operator,
thereby controlling the approximation error across all blocks.
(b) The OpenAI proof instead directly bounds the norm of the
single block connecting the zero-mismatch sector to the
high-mismatch sector ($r=N^t$), without requiring control over
the remaining blocks. Since an operator of Pauli degree less
than $r$ cannot connect these two sectors, a sufficiently
accurate global low-degree approximation implies localization,
but not conversely.}
\label{fig:transport}
\end{figure}

The OpenAI proof exploits this state-preparation
perspective to identify a much weaker quantity to
bound. Let $\ket{\psi}=U\ket{0^N}$, and let $p_0$
and $p_{\ge k}$ denote the probabilities of measuring
Hamming weight zero and at least $k$ on the designated
output qubits. Then
\begin{align}
\norm{\Pi_{\ge k}U\ket{0^N}\bra{0^N}U^\dagger\Pi_{=0}}
=\sqrt{p_0p_{\ge k}}.
\label{eq:ggj-block}
\end{align}
Thus, ruling out the state-preparation tasks above
requires only a bound on this off-diagonal block
of the evolved state projector, rather than the
global approximation of a Heisenberg-evolved
measurement operator pursued in~\cite{ADOY}.
Crucially, the projectors act only on the designated
output qubits, so the bound applies even when the
two branches contain different, potentially
orthogonal ancillary states. As illustrated in
\Cref{fig:transport}, this shift from global
approximation to \emph{localization} allows the
OpenAI proof to use much weaker polynomial
approximations, provided their errors can be
controlled on the relevant subspaces.

The localization viewpoint has a close precedent in the work
of Anshu and Metger on concentration bounds for states prepared
by $\QNC^0$ circuits, motivated by applications to QAOA~\cite{AM}.
Using polynomial approximations, they bounded off-diagonal blocks
of shallow-circuit state projectors between regions of the
computational basis separated by large Hamming distance.
Specifically, for a depth-$t$ circuit $C$ of two-qubit gates,
their results imply a bound of the form
\begin{align}
    \norm{\Pi_S C\ket{0^n}\bra{0^n}C^\dagger\Pi_T}
    \leq 2^{-K^2/(2^{2t+8}n)},
    \label{eq:am-localization}
\end{align}
where $S$ and $T$ are sets of computational-basis strings
separated by Hamming distance greater than $K$, in the range
$2^t\sqrt{n}<K<2^tn$~\cite[Corollary~3.2 and Lemma~2.11]{AM}.
This bound bears a striking resemblance to the localization
invariant underlying the OpenAI proof. There are, however, two
important differences. First, the analysis of Anshu and Metger
exploits the small lightcones of $\QNC^0$ circuits, a property
that is lost when moving to the unbounded-width gates of
$\QAC^0$. Second, their bound concerns evolved projectors onto
product states, whereas the OpenAI proof establishes localization
for arbitrary evolved product projections and arbitrary local
reference bases. As we saw in \Cref{sec:formal-induction},
this additional generality is essential for applying the
localization invariant recursively when removing reflection
layers, changing product bases, and reversing the circuit.

Thus, while both the motivation for localization and closely
related bounds had appeared in earlier work, the challenge
was to establish such a bound for general $\QAC^0$ circuits,
where ordinary lightcone arguments no longer apply.
The key to overcoming this obstacle lies in a more flexible
use of polynomial approximations, an approach with precedents
in both quantum many-body theory and computational complexity.

\subsection{Relaxing Polynomial Approximation Guarantees}
\label{sec:literature-agsp}

Polynomial approximation is a central technique in quantum
many-body theory, particularly in the construction of
\emph{approximate ground-space projectors} (AGSPs).
These constructions typically use low-degree polynomials
in a Hamiltonian to preserve its ground space while
suppressing contributions from higher-energy states.
The mismatch-count operator $A$ in the OpenAI proof can
be viewed as a particularly simple Hamiltonian. Its ground
space is precisely the range of $\Pi^A_{=0}$, and any
degree-$K$ polynomial in $A$ can be expressed as a sum of
terms supported on at most $K$ of the counted qubits
~\cite{AAG,AM}.

As discussed above, closely related polynomial approximation
techniques had already been used to establish concentration
bounds for states prepared by $\QNC^0$ circuits~\cite{AM}
and to prove $\QAC^0$ lower bounds~\cite{ADOY}.
The key insight of the OpenAI proof was not the use of
polynomial approximations themselves, but the realization
that establishing localization requires substantially
weaker approximation guarantees.

Recall that, rather than approximating the zero-mismatch
projector accurately over the entire spectrum of $A$,
the OpenAI proof only requires accuracy below a chosen
mismatch threshold. Relaxing the approximation guarantee
in this way allows for lower-degree polynomials, at the
expense of potentially large errors at higher mismatch
counts. Related ideas have appeared in quantum many-body
theory, particularly in the study of energy-sector
estimates and local reversibility~\cite{AKLV,KAAV}.
A particularly close precedent is the classical-oracle
separation of QMA from QCMA by Bostanci, Haferkamp, Nirkhe,
and Zhandry~\cite{BHNZ}. Building on flat-polynomial
approximation techniques~\cite{BLMT24,NarayananFlat},
they approximate exponential functions using polynomials
that may incur large errors in spectral regions where
the relevant states have little weight. They then use
projections onto low-excitation condensate subspaces
to control the errors accumulated through successive
polynomial approximations.

The broader idea of relaxing worst-case polynomial
approximation guarantees also has a long history in
classical circuit complexity. A prominent example is
the probabilistic polynomial approximation underlying
the Razborov--Smolensky lower bounds for $\AC^0[p]$.
Although the nature of the approximation guarantee is
different, the underlying principle is similar.
By allowing errors in a controlled manner, one can
obtain substantially lower-degree approximations.

What distinguishes the OpenAI proof from these earlier
approaches is how it controls the approximation errors.
In the QMA/QCMA separation, the necessary error bounds
follow from the structure and concentration properties
of the relevant oracle states. In the OpenAI proof,
however, the squaring argument of
\Cref{lem:squared-comparison} transforms the high-mismatch
approximation error into another localization expression,
now involving the reversed circuit and a larger mismatch
threshold. Thus, rather than relying on an independently
established concentration bound, the proof controls
its approximation errors using the very localization
property it seeks to establish. The ability to organize
these recursive applications into a well-founded induction
is arguably the central innovation of the OpenAI proof.
\subsection{Product Projection Localization is Surprisingly Versatile}
What makes this recursion possible is the remarkable
versatility of the OpenAI localization invariant.
As we saw in the formal proof, the invariant is
formulated for arbitrary product projections and
choices of local reference bases, allowing it to
be applied in several different ways throughout
the argument. In particular, it can be used to
remove a reflection layer, accommodate changes
in the reference basis, and control the errors
introduced by polynomial approximation.

The last application is perhaps the most surprising.
The polynomial expansion is controlled using
localization at a smaller circuit depth, while its
approximation error is controlled using localization
at the same depth but a larger mismatch threshold.
The backward implication in \Cref{lem:backward}
organizes these dependencies into a valid induction.
Starting from thresholds larger than the total number
of qubits, where localization holds trivially,
the proof establishes the desired bound at
successively smaller thresholds.

We view this recursive use of localization to
establish itself as the most distinctive mathematical
insight of the OpenAI proof. The individual ingredients,
including polynomial filtering, off-diagonal
localization, and techniques for tolerating
nonuniform approximation errors, all had close
precedents in prior literature. What appears to be new
is the formulation of an invariant sufficiently
general to bring these ideas together, and the
recognition that the invariant itself could supply
the estimates needed to close its own proof.

In retrospect, perhaps the most striking feature
of the OpenAI proof is how little sophisticated
mathematical machinery it requires. Despite the
substantial technical challenges encountered in
earlier approaches, the final argument consists
largely of elementary observations, combined through
a carefully organized recursion. Its ingenuity lies less in any individual technique than in
recognizing what needed to be proved and how the
same invariant could be used repeatedly to prove it.
This, we believe, is the central contribution
that allowed the OpenAI proof to resolve Moore's
conjecture.
\section{Consequences and Extensions of Localization and the Parity Lower Bound}
\label{sec:directions}

The proof that $\mathrm{Parity}\notin\QAC^0$
has several further consequences for the
computational power and structure of
constant-depth quantum circuits.
Some follow directly from the Parity lower
bound and existing results from the literature, while others require exploiting the stronger localization
theorem or extending its proof techniques. The following corollaries are immediately implied and later in this section we will give a more detailed account of how each follows:
\begin{itemize}
    \item \textbf{Structural consequences}
    (\Cref{sec:structural-consequences})
    Via Moore's observation \cite{Moore} that Parity, Fanout, and CAT state preparation are equivalent it follows that $\QAC^0\subsetneq\QAC_f^0$. From Theorem 1 of \cite{Grier2024Quantum} it follows that $\mathsf{Majority} \not \in \QAC^0$ and hence $\TC^0 \not \subseteq \QAC^0$. Finally, via \cite{GrierMorrisWu} it follows that even simple classical preprocessing (in the form of classical copies) strictly increases the computational power of $\QAC^0$.
    \item \textbf{Fourier and Pauli concentration}
    (\Cref{sec:qualitative-qlmn})
    From the equivalence proven in \cite{FourierGGJ}, exponentially small
    high-degree Pauli tails for single-output quantum channels, and corresponding Fourier concentration for classical output functions, for generic $\QAC^0$ circuits follow immediately. This also implies an \emph{average case} parity lower bound for $\QAC^0$ via the worst-to-average case reduction proven in \cite{JTVW}.
    \item \textbf{State preparation lower bounds} (\Cref{sec:state-synthesis-consequences})
    Product projection localization can be readily applied to show that a wide class of explicit quantum states cannot be prepared by $\QAC^0$ circuits. In particular, we recover $\QAC^0$ state preparation lower bounds which have be previously been show to follow from $\Parity \not \in \QAC^0$ \cite{Moore, Rosenthal, DickeJV, FourierGGJ}.
    \item \textbf{Learning algorithms}
    (\Cref{sec:learning-consequences})
    Combining Fourier concentration with the classical learning
    algorithm of~\cite{LMN93} yields strongly subexponential sample
    and time complexity guarantees for learning output probabilities
    and Boolean functions computed by $\QAC^0$ circuits. Similarly,
    combining Pauli concentration with the quantum learning
    techniques of~\cite{NPVY,DOY} yields strongly subexponential
    sample complexity for learning single-output $\QAC^0$ channels,
    as well as strongly subexponential time complexity for improper
    agnostic learning of these channels.    
\end{itemize}
Beyond these direct consequences of localization, we prove
the following new results:
\begin{itemize}
    \item \textbf{Strong pseudorandomness and unitary designs}
    (\Cref{sec:strong-pru})
    While \cite{RandomUnitaries} established constructions of weak
    PRUs and approximate unitary designs in $\QAC^0$, it remained
    open whether Fanout is necessary to achieve strong pseudorandomness.
    Using product projection localization, we construct a simple
    distinguisher that separates $\QAC^0$ unitaries from Haar-random
    unitaries with advantage $1-o(1)$, using only one forward and
    one inverse query. This rules out $\QAC^0$ implementations of
    both strong PRUs and strong approximate unitary $2$-designs
    with vanishing design error.

    \item \textbf{Lower bounds beyond $\QAC^0$}
    (\Cref{sec:quantum-advice})
    We extend product projection localization to circuit models
    that are potentially more powerful than $\QAC^0$.
    In particular, localization continues to hold with little
    loss in parameters when $\QAC^0$ is augmented with coherent
    \emph{indexing gates} (QRAM lookup operations), yielding
    exponential-size lower bounds for computing Parity in
    $\QAC^0_{\Ind}$.
    We further extend localization to circuits with polynomial-size
    quantum advice, establishing $\Parity\notin\QAC^0/\qpoly$,
    a result also obtained in the concurrent work of~\cite{sun_wang}.
    Our lower bounds hold even in the presence of both resources,
    yielding $\Parity\notin\QAC^0_{\Ind}/\qpoly$.

    \item \textbf{Classical simulation}
    (\Cref{sec:classical-simulation})
    Leveraging the structural properties of $\QAC^0$ established
    by localization, we obtain a strongly subexponential-time
    classical algorithm for approximating individual matrix
    elements of $\QAC^0$ unitaries. Specifically, for any constant
    $\epsilon>0$, given a $\QAC^0$ circuit implementing $U$ and
    computational-basis strings $x,y$, our algorithm distinguishes
    whether $\bra{x}U\ket{y}$ is greater than $2/3$ or less than
    $1/3$ in time $O(2^{n^\epsilon})$.
\end{itemize}
We anticipate that the localization technique will have further applications beyond those explored in this work and list a number of remaining open questions in \Cref{sec:limitations}.
\subsection{Structural Consequences}
\label{sec:structural-consequences}

Moore's conjecture was originally motivated by the question
of whether access to Fanout increases the computational power
of constant-depth quantum circuits. While the Parity lower
bound settles this question, its implications extend beyond
the distinction between $\QAC^0$ and $\QAC_f^0$. In particular,
it sheds light on the long-standing question of how $\QAC^0$
fits into the classical hierarchy of constant-depth circuit
classes.

Recall that, unlike in the classical setting, the ability
to compute modular functions in $\QAC^0$ is not specific to
the choice of modulus. Green et al.~\cite{Green} showed that
$\Mod_p\in\QAC^0$ if and only if $\Parity\in\QAC^0$.
Since $\Mod_p\in\AC^0[p]$, the Parity lower bound of
\Cref{cor:low-high} implies that $\AC^0[p]\not\subseteq\QAC^0$
for every prime $p$. Together with the reverse separation
established in~\cite{GrierMorrisWu,GrierMorrisWuRobustness},
this yields the following picture.

\begin{corollary}[Circuit-class separations]
\label{cor:qac-class-separations}
    $\QAC^0\subsetneq\QAC_f^0$.
    Moreover, for every prime $p$, the classes $\QAC^0$
    and $\AC^0[p]$ are incomparable, i.e.,
    \begin{align*}
        \AC^0[p]\not\subseteq\QAC^0
        \qquad\text{and}\qquad
        \QAC^0\not\subseteq\AC^0[p].
    \end{align*}
    Consequently, $\TC^0\not\subseteq\QAC^0$.
\end{corollary}

The resulting landscape of shallow circuit complexity is
illustrated in \Cref{fig:inclusion-lattice}. Although the
resolution of Moore's conjecture has considerably clarified
this landscape, it is far from complete. We discuss several
remaining questions concerning the relative computational
power of classical and quantum constant-depth circuit models
in \Cref{sec:limitations}.

\subsection{Fourier and Pauli Concentration}
\label{sec:qualitative-qlmn}
From \cite{FourierGGJ} and \Cref{cor:low-high} it follows immediately that any Boolean function computable in $\QAC^0$ must satisfy a strong form of Fourier concentration. This also immediately yields an upper bound on the correlation any $\QAC^0$ circuit may have with the Parity function, i.e., an \emph{average-case} lower bound. Here, we rederive these consequences directly using localization.
\begin{corollary}[Fourier concentration at polynomial degree]
\label{cor:fourier-localization}
Let $C$ be a depth-$d$ $\QAC^0$ circuit on
$N=n+a$ qubits and let
$f_C(x)=\Pr[C(x)=0]-\Pr[C(x)=1]$
denote the randomized function which it computes.
For every $0<s<t<1$, we have
\begin{align}
\sum_{|S|\ge N^t}|\widehat f_C(S)|^2
\le e^{-N^s}.
\label{eq:direct-scalar-tail}
\end{align}
Hence, for any $\epsilon \in (0, 1]$, the maximum possible correlation $C$ can achieve with $\Parity_n$ is bounded by
\begin{align}
    |\mathsf{corr}(C, \Parity_n)| = 2\mathbb{P}[f_C(x) = \Parity(x)] - 1 \leq 2^{-n^{1 - \epsilon}}.
\end{align}
\end{corollary}
\begin{proof}
Let $D = (H^{\otimes n} \otimes I_a)C$. Let $P$ project the output qubit onto
$\ket{0}$. For $S\subseteq[n]$, write $1_S\in\{0,1\}^n$ to denote the indicator string for $S$. Recall that $\widehat f_C(S) = \mathbb{E}_{x \sim \{0, 1\}^n}[(-1)^{\langle 1_S, x\rangle}f_C(x)]$. Thus, we can rewrite this single coefficient as
\begin{align}
  \widehat f_C(S) &= \mathbb{E}_{x \sim \{0, 1\}^n}[(-1)^{\langle 1_S, x\rangle}f_C(x)]\\
  &= \frac{2}{2^n}\sum_{x\in\{0,1\}^n}(-1)^{\langle x,1_S\rangle}
     \langle x,0^a\rvert C^\dagger P C\lvert x,0^a\rangle \\
  &= \frac{2}{2^n}\sum_{y\in\{0,1\}^n}
     \langle y\oplus 1_S,0^a\rvert D^\dagger P D\lvert y,0^a\rangle .
\end{align}
To see the second equality, observe that the first sum is a trace with a $Z$ on each qubit in $S$ and the ancillae fixed to $\ket{0^a}$. Conjugating by the input Hadamards turns each of these $Z$ gates into an $X$ gate, which gives the shift from $y$ to $y\oplus 1_S$. 

Now fix $y$. The strings $(y\oplus 1_S,0^a)$ are all distinct, and each
differs from $(y,0^a)$ in exactly $|S|$ positions. By product-projection
localization applied to $D$, the total squared amplitude of $D^\dagger P D\lvert y,0^a\rangle$ on these strings
with $|S|\ge N^t$ is at most $e^{-2N^s}$. Applying Cauchy--Schwarz to
the average over $y$ gives
\begin{align}
  \sum_{|S|\ge N^t}|\widehat f_C(S)|^2
  &\le \frac{4}{2^n}\sum_y\sum_{|S|\ge N^t}
      \bigl|\langle y\oplus 1_S,0^a\rvert D^\dagger P D
             \lvert y,0^a\rangle\bigr|^2 \le 4e^{-2N^s}\le e^{-N^s},
\end{align}
for all sufficiently large $N$.

Finally, for uniform $x$ we have
$\widehat f_C([n])=2\Pr[C(x)=\operatorname{Parity}_n(x)]-1$.
Without loss of generality, assume that $N=n^k$ for some fixed integer $k\ge 2$. If this is not the case, we can append some polynomial number of ancilla to obtain the desired $N$. Given $0<\epsilon\le 1$, take $t=1/k$ and $s=(1-\epsilon/2)/k$. Then $N^t=n$, so the only coefficient in the sum is $\widehat f_C([n])$. Taking a square root gives, for all sufficiently large $n$,
\begin{align}
  \bigl|\operatorname{corr}(C,\operatorname{Parity}_n)\bigr|
  = |\widehat f_C([n])|
  \le e^{-n^{1-\epsilon/2}/2}
  \le 2^{-n^{1-\epsilon}}.
\end{align}
\end{proof}

As discussed in \Cref{sec:pauli_conc}, the Quantum
Linial--Mansour--Nisan (QLMN) conjecture~\cite{NPVY}
states that when many-to-one qubit channels induced by $\QAC^0$ unitaries are expanded in the Pauli basis,
\begin{align}
    \mathcal{E}_U = \sum_{P \in \mathcal{P}_n} \widehat{U}_P P, \hspace{5mm} \sum_{P \in \mathcal{P}_n}|\widehat{U}_P|^2 = 1
\end{align}
all but a negligable amount of the support of $\mathcal{E}_U$ will be on Pauli strings of low weight, i.e., few non-identity terms. Here, $\mathcal{P}_n = \{I, X, Y, Z\}^{\otimes n}$ denotes the $n$-qubit Pauli group and for $P \in \mathcal{P}_n$, $|P|$ denotes the number of non-identity tensor factors of $P$. The OpenAI localization theorem establishes that $\QAC^0$ circuits do indeed exhibit Pauli concentration. Explicitly, \Cref{cor:low-high} implies the following:
\begin{proposition}[Pauli concentration at polynomial degrees]
\label{prop:pauli-localization}
Let $\mathcal E$ be a single-output channel
implemented by a depth-$d$ $\QAC^0$ circuit
on $N=n+a$ qubits, with ancillae initialized
to $\ket{0^a}$. For every $0<s<t<1$, its unnormalized
Choi representation $\Phi_{\mathcal E}$ satisfies
\begin{align}
\mathbf W^{> N^t}
[\Phi_{\mathcal E}]
\leq^{-N^s}.
\label{eq:qualitative-pauli-tail}
\end{align}
Here $\mathbf W^{>k}[A]$ denotes the Pauli mass of a given linear operator, $A$, above level $k$: $\mathbf W^{>k}[A] = \sum_{|P| > k}|\widehat{A}_P|^2$.
\end{proposition}
\begin{proof}
Let $D=(D_1,\ldots,D_n)$ denote the input qubits of $C$. To prepare the Choi state of $\mathcal E$, introduce a reference qubit $R_j$ for each $D_j$ and prepare a Bell pair on $(R_j,D_j)$ by applying a Hadamard to $R_j$ followed by a CNOT from $R_j$ to $D_j$. Now run $C$ on $D$ and the $a$ ancillae, acting as the identity on $R=(R_1,\ldots,R_n)$. Let $U$ denote this constant-depth circuit on $m=N+n$ qubits, and let $G$ denote the wires of $C$ other than its output qubit $o$. The state $\ket{\psi}=U\ket{0^m}$ satisfies
\begin{align}
&\ket{\psi}
=2^{-n/2}\sum_{x\in\{0,1\}^n}\ket{x}_R\otimes C\ket{x,0^a} \qquad \text{and} \qquad \operatorname{Tr}_G\proj{\psi}
=2^{-n}\Phi_{\mathcal E}.
\end{align}

Let $P=\bigotimes_{j=1}^n P_j\in\mathcal P_n$ act on $R$. Since $P$ commutes with $C$, applying $P$ and undoing $U$ gives, up to phase, $\ket{b(P),0^a}$, where the bits of $b(P)$ on $(R_j,D_j)$ are $00,01,10,11$ for $P_j=I,X,Z,Y$, respectively. Thus the labels $b(P)$ are distinct and $|b(P)|\ge |P|$.
Fix a Pauli $Q\in\{I,X,Y,Z\}$ on $O$ and set $E_Q=I_R\otimes\frac{I+Q}{2}\otimes I_G$. For $P\ne I^{\otimes n}$, the coefficient $c_{P,Q}$ of $P\otimes Q$ in $\Phi_{\mathcal E}$ satisfies
\begin{align}
|c_{P,Q}|
&=2^{-(n+1)}\bigl|\operatorname{Tr}[(P\otimes Q)\Phi_{\mathcal E}]\bigr|=\frac12\bigl|\bra{\psi}(P\otimes Q\otimes I_G)\ket{\psi}\bigr|
 =\bigl|\bra{b(P),0^a}U^\dagger E_Q U\ket{0^m}\bigr|.
\end{align}
The last equality uses $I_R\otimes Q\otimes I_G=2E_Q-I$ and $\braket{b(P),0^a}{0^m}=0$.

Choose $s<\beta<t$ and let $\Pi_{\ge m^\beta}$ project onto strings of Hamming weight at least $m^\beta$. Since $m\le 2N$, for all sufficiently large $N$ every $P$ with $|P\otimes Q|>N^t$ satisfies $|b(P)|\ge |P|>N^t-1\ge m^\beta$. Summing over these distinct outcomes and applying \Cref{cor:low-high} to the product projection $E_Q$ gives
\begin{align}
\sum_{P:\,|P\otimes Q|>N^t}|c_{P,Q}|^2
\le \bigl\|\Pi_{\ge m^\beta}U^\dagger E_Q U\ket{0^m}\bigr\|^2
\le e^{-2m^s}.
\end{align}
Summing over the four choices of $Q$ gives $\mathbf{W}^{>N^t}[\Phi_{\mathcal E}]\le 4e^{-2m^s}\le e^{-N^s}$.
\end{proof}

\noindent The proof also establishes low-degree concentration for the Heisenberg-evolved single-qubit Pauli observables studied by Vasconcelos and Huang~\cite{Learning}. However, this does not imply the stronger low-support concentration required by their efficient unitary-learning algorithm. This limitation is discussed further in \Cref{sec:learning-limitations}.

While product projection localization allows us to obtain strong bounds on the Fourier and Pauli concentration of $\QAC^0$ circuits, the bounds established in this section may not be tight. For more discussion on this see \Cref{sec:limitations}.

\subsection{State Preparation Lower-Bounds}
\label{sec:state-synthesis-consequences}
Per our earlier discussion, $\Parity \not \in \QAC^0$ implies that the CAT state and the more general family of nekomata states cannot be approximately prepared in $\QAC^0$. However, recent work shows that the parity lower bound implies that a more generic class of states cannot be performed by $\QAC^0$ circuits. Gretta, Gupta, and Joshi \cite{FourierGGJ} define a measure which they term \emph{felinity} which for a given $n$-qubit mixed state $\rho$ is defined as
\begin{align}
    \mathcal{F}(\rho) = 2\sum_{y \in \{0, 1\}^n} \bra{y}\rho\ket{y}\bra{\overline{y}}\rho\ket{\overline{y}} \label{equation:felinity}
\end{align}
where $\overline{y}$ is the string obtained by flipping each bit of $y$. They show that this measure generalizes the notion of a nekomata and broadly captures which state preparation tasks are reducible to $\Parity$ in $\QAC^0$. In particular, they show that if $\rho_{AB}$ is an $(n + a)$ qubit state which can be prepared in $\QAC^0$ (with $A$ and $B$ being $n$- and $a$-qubit registers, respectively) which satisfies $\mathcal{F}(\Tr_B(\rho)) = \epsilon$ then there exists a $\QAC^0$ circuit which has correlation $\geq |\epsilon|$ with $\Parity$. Hence, \Cref{cor:fourier-localization} implies that only states with negligible felinity can be prepared in $\QAC^0$. 

Beyond states with high felinity, they show that certain symmetric states cannot be prepared by $\QAC^0$ circuits assuming $\Parity \not \in \QAC^0$. In particular, they show that the weight $k$ Dicke state, $\ket{D_k^n}
=\binom nk^{-1/2}\sum_{|x|=k}\ket x$, 
is $\QAC^0$ reducible to computing Parity whenever $k \in [n^{\alpha}, n - n^{\alpha}]$ for some constant $\alpha \in (0, 1)$. Thus, \Cref{cor:low-high} shows that this state preparation lower bound is now unconditional. Moreover, product projection localization can be directly applied to bound the fidelity between \emph{any} sufficiently entangled symmetric state and the set of states which can be prepared in $\QAC^0$:
\begin{proposition}[Fidelity with symmetric states]
\label{prop:symmetric-target-fidelity}
Let $\ket{\psi}$ be a symmetric $n$-qubit state, i.e., 
\begin{align}
    \ket{\psi} = \sum_{k = 0}^n \alpha_k\ket{D_k^n} \hspace{2mm} \text{ such that } \sum_{k = 0}^n|\alpha_k|^2 = 1
\end{align}
and let $\mathsf{prod}(\ket{\psi})$ denote the maximum overlap between $\ket{\psi}$ and any state of the form $\ket{u}^{\otimes n}$ where $\ket{u}$ is a single-qubit state. If $U$ is a $\QAC^0$ circuit of polynomial size on $n + a$ qubits then for all $\epsilon > 0$
\begin{align}
    \|(\bra{\psi}\otimes I_a) U \ket{0^{n + a}}\|_2 \leq \min(1, n^{\epsilon}\mathsf{prod}(\ket{\psi}))
\end{align}
\end{proposition}
\begin{proof}
Set $N=n+a$, $\ket{\phi}=U\ket{0^N}$, and $g=\mathsf{prod}(\ket{\psi})$. For a Haar-random single-qubit state $\ket{u}$, let $h(u)=\|(\bra{u}^{\otimes n}\otimes I_a)\ket{\phi}\|$. By Schur's lemma, $\mathbb E_u[(\proj{u})^{\otimes m}]=\Pi_{\mathrm{sym}}^{(m)}/(m+1)$, where $\Pi_{\mathrm{sym}}^{(m)}$ projects onto the symmetric subspace of $m$ qubits. Since $\ket{\psi}$ is symmetric,
\begin{align}
\big\|(\bra{\psi}\otimes I_a)\ket{\phi}\big\| &= (n+1)\left\|\mathbb E_u\left[\langle\psi\mid u^{\otimes n}\rangle(\bra{u}^{\otimes n}\otimes I_a)\ket{\phi}\right]\right\| \le (n+1)g\,\mathbb E_u h(u).
\end{align}
Since $N=n^{O(1)}$, choose constants $0<s<t<1$ such that $r=\lceil N^t\rceil=o(n^{\min\{1,\epsilon\}})$. Let $M_u$ be the $\ket{u}$ mismatch count operator on the output qubits. Applying \Cref{cor:low-high} with $(\alpha,\delta,\beta)=(s,0,t)$ gives
\begin{align}
h(u)=\big\|\proj{\phi}\Pi^{M_u}_{=0}\big\| &\le \big\|\Pi^{M_u}_{<r}\proj{\phi}\Pi^{M_u}_{<r}\big\|+\big\|\Pi^{M_u}_{\ge r}\proj{\phi}\Pi^{M_u}_{=0}\big\| \le \bra{\phi}\Pi^{M_u}_{<r}\ket{\phi}+e^{-N^s}.
\end{align}
Partition the $n$ output qubits into $2r$ blocks of size at least $\lfloor n/(2r)\rfloor$. If fewer than $r$ qubits mismatch $\ket{u}$, then at least $r$ blocks have no mismatches. If $P_B(u)$ projects onto $\ket{u}^{\otimes |B|}$ on block $B$ and act as the identity elsewhere, we have $\Pi^{M_u}_{<r}\le r^{-1}\sum_B P_B(u)$. Applying the Haar identity on the $|B|$ qubits of block $B$ gives
\begin{align}
\mathbb E_u[P_B(u)] &= \mathbb E_u[(\proj{u})^{\otimes |B|}]\otimes I_{\overline B} = \frac{\Pi_{\mathrm{sym}}^{(|B|)}\otimes I_{\overline B}}{|B|+1} \le \frac{I}{|B|+1}.
\end{align}
Thus, the probability that every qubit in $B$ matches $\ket{u}$, averaged over $\ket{u}$, is at most $1/(|B|+1)$. Averaging the inequality $\Pi^{M_u}_{<r}\le r^{-1}\sum_B P_B(u)$ therefore gives
\begin{align}
\mathbb E_u\bra{\phi}\Pi^{M_u}_{<r}\ket{\phi} &\le \frac{1}{r}\sum_B \bra{\phi}\mathbb E_u[P_B(u)]\ket{\phi} \le \frac{1}{r}\sum_B\frac{1}{|B|+1}\le\frac{4r}{n},
\end{align}
since there are $2r$ blocks and each has size at least $\lfloor n/(2r)\rfloor$. Since $r=o(n^\epsilon)$, combining this with the localization bound on $h(u)$ gives, for all sufficiently large $n$,
\begin{align}
\big\|(\bra{\psi}\otimes I_a)\ket{\phi}\big\| &\le (n+1)g\,\mathbb E_u h(u) \le (n+1)g\left(\frac{4r}{n}+e^{-N^s}\right)\le n^\epsilon g.
\end{align}
\end{proof}
\noindent Note that this bound is nearly tight as any symmetric state $\ket{\psi}$ has at least inverse-polynomial fidelity with some product state. Furthermore, the bound becomes meaningless when $\mathsf{prod}(\ket{\psi})$ is larger than inverse polynomial. This is to be expected as it was shown in \cite{DickeGGJ} that $|D_{\log(n)}^n\rangle$ can be prepared by a $\QAC^0$ circuit despite the fact that $\mathsf{prod}(|D_{\log(n)}^n\rangle) = O((\log(n))^{-1/4})$.

\subsection{Improved Learning Algorithms}
\label{sec:learning-consequences}

The Fourier and Pauli concentration bounds derived from the
OpenAI localization theorem
(\Cref{cor:fourier-localization,prop:pauli-localization})
allow us to extend existing learning algorithms to $\QAC^0$
circuits with polynomial ancillae. In particular, building
upon the classical low-degree learning algorithm of~\cite{LMN93}
and its quantum analog of~\cite{NPVY}, we obtain strongly
subexponential sample complexity, i.e. $\exp(O(n^\gamma))$
for any constant $\gamma>0$, for learning classical output
probabilities and single-output quantum channels. We also obtain
corresponding time-complexity guarantees for learning classical
outputs and low-degree approximations of quantum channels.

\paragraph{Learning classical outputs.}
We begin with the learning setting most closely analogous to that
of Linial, Mansour, and Nisan~\cite{LMN93}, in which we seek to learn
a function computed by a $\QAC^0$ circuit from uniformly random
classical inputs and their corresponding circuit outputs. Since
a quantum circuit may compute a Boolean function probabilistically,
we seek to learn its output bias, which fully characterizes the
output distribution on any given input.

The key idea of the LMN learning algorithm is to learn a function
via its Fourier coefficients, rather than its values on each of
its exponentially many possible inputs. For functions with
low-degree Fourier concentration, it suffices to estimate the
coefficients associated with parities on small subsets of input
bits. Thus, \Cref{cor:fourier-localization} allows us to apply
the same learning approach to functions computed by $\QAC^0$
circuits.

\begin{proposition}[Learning classical output probabilities]
\label{prop:learning-classical-outputs}
Let $C$ be a constant-depth $\QAC^0$ circuit with $n$ input qubits
and polynomially many ancillae initialized to $\ket{0}$. Let $C(x)$
denote the random outcome of measuring a designated output qubit
on classical input $x$, and define the output bias
$f_C(x):=\Pr[C(x)=0]-\Pr[C(x)=1]$.

For any constants $\gamma,b>0$, accuracy $\varepsilon\in[n^{-b},1]$,
and failure probability $\delta\in(0,1)$, there exists a classical
learning algorithm that, with probability at least $1-\delta$,
outputs a hypothesis $\widetilde f^*_C:\{0,1\}^n\to[-1,1]$
satisfying
\begin{align}
    \mathbb E_x[|\widetilde f^*_C(x)-f_C(x)|^2]
    \le \varepsilon.
    \label{eq:classical-learning-guarantee}
\end{align}
The algorithm requires $m=2^{O(n^\gamma)}\varepsilon^{-1}\log(2/\delta)$
independent samples $(x,C(x))$, with $x$ drawn uniformly from
$\{0,1\}^n$. Both learning and evaluating the hypothesis take
time $\poly(m)$.
\end{proposition}

\begin{proof}
We first determine the Fourier truncation degree $k$, i.e. the
maximum degree of the Fourier coefficients we need to estimate.
Let $a$ denote the number of ancillae and $N=n+a$ the total circuit
width. Since $C$ has polynomially many ancillae, we have
$n\le N\le n^c$ for some constant $c>1$ and sufficiently large $n$.

Recall that \Cref{cor:fourier-localization} bounds the Fourier
weight of $f_C$ above degree $N^t$ by $e^{-N^s}$ for any constants
$0<s<t<1$. It suffices to consider $\gamma<1$, and we set
$k=\lceil n^{\gamma/2}\rceil$. Choosing $t=\gamma/(2c)$ ensures
that $N^t\le n^{ct}\le k$. Thus, by \Cref{eq:direct-scalar-tail},
for any constant $s\in(0,t)$,
\begin{align}
    \sum_{|S|>k}|\widehat f_C(S)|^2
    \le e^{-N^s}
    \le e^{-n^s}
    \le \frac{\varepsilon}{2},
    \label{eq:classical-learning-tail}
\end{align}
for sufficiently large $n$, since $\varepsilon\ge n^{-b}$.
Hence, the squared \emph{truncation error} incurred by discarding
the high-degree Fourier coefficients is at most $\varepsilon/2$.
For the finitely many smaller values of $n$, we take $k=n$.

We now estimate the remaining Fourier coefficients from classical
samples of the circuit. Recall that $\widehat f_C(S)$ measures
the correlation between $f_C$ and the parity function
$\chi_S(x)=(-1)^{\langle 1_S,x\rangle}$. Since
$f_C(x)=\mathbb E[(-1)^{C(x)}\mid x]$, we have
\begin{align}
    \widehat f_C(S)
    =\mathbb E_x[f_C(x)\chi_S(x)]
    =\mathbb E_{x,C(x)}[(-1)^{C(x)}\chi_S(x)].
\end{align}
Crucially, the latter expression can be estimated directly from
samples, without needing to learn the output bias on any
individual input. Given $m$ independent samples
$\{(x_i,C(x_i))\}_{i=1}^m$, we obtain an unbiased estimator of
each Fourier coefficient via the empirical average
$\widetilde f_C(S):=\frac{1}{m}\sum_{i=1}^m
(-1)^{C(x_i)}\chi_S(x_i)$.

Let $D_k:=\sum_{j=0}^k\binom{n}{j}$ denote the number of Fourier
coefficients of degree at most $k$. Since each summand in the
estimator takes values in $\{-1,1\}$, Hoeffding's inequality
implies that
\begin{align}
    \Pr\left[
        |\widetilde f_C(S)-\widehat f_C(S)|
        >\sqrt{\frac{\varepsilon}{2D_k}}
    \right]
    \le 2e^{-m\varepsilon/(4D_k)}.
\end{align}
Thus, by a union bound over the $D_k$ coefficients, it suffices
to take $m=O((D_k/\varepsilon)\log(2D_k/\delta))$ samples to
ensure that, with probability at least $1-\delta$, the total
squared \emph{estimation error} is at most $\varepsilon/2$.

Given these estimates, we reconstruct the Fourier expansion of
$f_C$ up to degree $k$, defining
$\widetilde f(x):=\sum_{|S|\le k}\widetilde f_C(S)\chi_S(x)$.
Since the estimation error is supported on Fourier coefficients
of degree at most $k$ and the truncation error on coefficients
of degree greater than $k$, these two error contributions are
orthogonal. Thus, by Parseval's identity, the total squared
approximation error is simply the sum of the squared estimation
and truncation errors. Thus, with
probability at least $1-\delta$,
\begin{equation}
\begin{aligned}
    \mathbb E_x[|\widetilde f(x)-f_C(x)|^2]
    &= \underbrace{
        \sum_{|S|\le k}
        |\widetilde f_C(S)-\widehat f_C(S)|^2
    }_{\text{estimation error}}
    + \underbrace{
        \sum_{|S|>k}|\widehat f_C(S)|^2
    }_{\text{truncation error}}\le \frac{\varepsilon}{2}+\frac{\varepsilon}{2}
    =\varepsilon.
\end{aligned}
\end{equation}
Note, however, that $\widetilde f$ need not correspond to valid
output probabilities, since its values may lie outside $[-1,1]$.
We therefore define our final hypothesis by pointwise projection
onto this interval,
$\widetilde f^*_C(x):=\min\{1,\max\{-1,\widetilde f(x)\}\}$.
Since $f_C(x)\in[-1,1]$, projecting any value outside this interval
onto its nearest endpoint can only bring it closer to $f_C(x)$.
Thus, $\mathbb E_x[|\widetilde f^*_C(x)-f_C(x)|^2]\le\varepsilon$.

Finally, by our choice of truncation degree,
$D_k\le n^{O(k)}=2^{O(n^{\gamma/2}\log n)}\le 2^{O(n^\gamma)}$.
Substituting this into our sample complexity bound gives the
desired $m=2^{O(n^\gamma)}\varepsilon^{-1}\log(2/\delta)$.
Evaluating each Parity function $\chi_S$ takes $O(k)$ time,
so estimating all $D_k$ coefficients takes $O(mkD_k)$ time
and evaluating $\widetilde f^*_C$ takes $O(kD_k)$ time.
Both are polynomial in $m$.
\end{proof}

\paragraph{Learning quantum channels.}
We now consider the more general task of characterizing the
single-qubit output of a $\QAC^0$ circuit on arbitrary quantum
inputs. Nadimpalli et al.~\cite{NPVY} developed a quantum analog
of the LMN learning algorithm for this setting, replacing the
Fourier expansion of a function with the Pauli expansion of
a channel's Choi representation. Recall that the unnormalized
Choi representation of an $n$-to-$1$ qubit channel $\mathcal E$
is given by
\begin{align}
    \Phi_{\mathcal E}:=
    \sum_{x,y\in\{0,1\}^n}
    \ket{x}\bra{y}\otimes\mathcal E(\ket{x}\bra{y}).
\end{align}
This operator acts on $n+1$ qubits and completely characterizes
$\mathcal E$. Its normalized counterpart, the Choi state
$\rho_{\mathcal E}:=2^{-n}\Phi_{\mathcal E}$, can be prepared by
applying $\mathcal E$ to one half of $n$ Bell pairs.

Nadimpalli et al.~\cite{NPVY} considered two approaches to estimating
the low-degree Pauli coefficients of $\Phi_{\mathcal E}$, either
by measuring copies of the Choi state or by preparing suitable
input states and measuring the channel's output.\footnote{The latter
approach is closely related to the quantum process statistical
query framework introduced by Wadhwa and
Doosti~\cite{Wadhwa2025learningquantum}.}
While their quasipolynomial sample-complexity guarantees are
limited to circuits with logarithmically many ancillae, our
Pauli concentration bound allows us to extend their learning
algorithm to the full class $\QAC^0$, permitting polynomially
many ancillae, at the expense of strongly subexponential
sample complexity.

As in the classical setting, the learning algorithm first
constructs a low-degree approximation and then projects it
onto the set of valid hypotheses. However, while the classical
projection amounts to simply clipping the output bias to
$[-1,1]$, the quantum projection must ensure that the learned
hypothesis represents a valid quantum channel, i.e., a completely
positive and trace-preserving (CPTP) map. As discussed
in~\cite{NPVY}, enforcing these constraints amounts to solving
a convex optimization problem over exponentially large matrices.
Thus, while we can learn a low-degree Pauli approximation in
strongly subexponential time, we do not have a corresponding
time-complexity guarantee for the projection step. We therefore
first establish a sample-complexity guarantee for learning valid
quantum channels and subsequently discuss the time-efficiency
guarantees obtained by omitting the projection step.

\begin{corollary}[Sample-efficient learning of quantum channels]
\label{cor:npvy-learning}
Let $\mathcal E$ be an $n$-to-$1$ qubit quantum channel implemented
by a constant-depth $\QAC^0$ circuit with polynomially many
ancillae initialized to $\ket{0}$. For any constants $\gamma,b>0$,
accuracy $\varepsilon\in[n^{-b},1]$, and failure probability
$\delta\in(0,1)$, there exists a learning algorithm that, with
probability at least $1-\delta$, outputs a valid quantum channel
$\widetilde{\mathcal E}$ satisfying
\begin{align}
    \norm{\Phi_{\widetilde{\mathcal E}}-\Phi_{\mathcal E}}_2^2
    \le \varepsilon,
    \label{eq:npvy-learning-guarantee}
\end{align}
where $\norm{T}_2=2^{-(n+1)/2}\norm{T}_F$ denotes the normalized
Frobenius norm. The algorithm requires
$m=2^{O(n^\gamma)}\varepsilon^{-1}\log(2/\delta)$
copies of the Choi state $\rho_{\mathcal E}$ or measurement
queries to $\mathcal E$, in which the learner prepares input
states and measures output Pauli observables.
\end{corollary}

\begin{proof}
Following the quantum low-degree learning approach
of~\cite[Theorem~35 and Section~4.3]{NPVY}, we approximate the
Pauli expansion of $\Phi_{\mathcal E}$ by estimating its
coefficients of weight at most $k$ and discarding all higher-weight
terms. We then project the resulting approximation onto the set
of valid Choi representations.

As in the proof of \Cref{prop:learning-classical-outputs},
we take $k=\lceil n^{\gamma/2}\rceil$. Since the total circuit
width $N=n+a$ is polynomial in $n$, we have $k\ge N^t$ for
some constant $t\in(0,1)$. Thus, by
\Cref{prop:pauli-localization}, for any constant $s\in(0,t)$
and sufficiently large $n$, the squared truncation error satisfies
\begin{align}
    \mathbf W^{>k}[\Phi_{\mathcal E}]
    =\sum_{|P|>k}|\widehat\Phi_{\mathcal E}(P)|^2
    \le e^{-N^s}
    \le \frac{\varepsilon}{2}.
    \label{eq:channel-learning-tail}
\end{align}

We now show how to estimate the Pauli coefficients of weight
at most $k$ in each of the two access models. By definition,
\begin{align}
    \widehat\Phi_{\mathcal E}(P)
    =\frac{1}{2^{n+1}}\Tr(P\Phi_{\mathcal E})
    =\frac{1}{2}\Tr(P\rho_{\mathcal E}).
\end{align}
Thus, given access to copies of the Choi state, we can estimate
$\widehat\Phi_{\mathcal E}(P)$ by repeatedly measuring the
Pauli observable $P$ on $\rho_{\mathcal E}$ and averaging
half of the measurement outcomes. Alternatively, we can estimate these coefficients by directly
querying the channel, without preparing the Choi state.
Writing $P=A\otimes B$, where $A$ and $B$ are Pauli operators
on the reference and output registers, respectively, the
definition of the Choi representation gives
\begin{align}
    \widehat\Phi_{\mathcal E}(A\otimes B)
    =\frac{1}{2^{n+1}}\Tr[B\mathcal E(A^\top)].
\end{align}
To estimate this quantity, we sample a uniformly random state
from a product eigenbasis of $A^\top$, apply $\mathcal E$,
and measure $B$ on the output. Multiplying the measurement
outcome by half the eigenvalue of the sampled input state
gives an unbiased estimator of
$\widehat\Phi_{\mathcal E}(A\otimes B)$, as follows directly
from the spectral decomposition of $A^\top$.

Let $D_k:=\sum_{j=0}^k3^j\binom{n+1}{j}$ denote the number of
Pauli coefficients of weight at most $k$. In either access model,
we obtain unbiased estimators taking values in
$\{-1/2,1/2\}$. Thus, as in the classical learning algorithm,
Hoeffding's inequality and a union bound imply that
$O((D_k/\varepsilon)\log(2D_k/\delta))$ samples per coefficient
suffice to estimate all $D_k$ coefficients to precision
$\sqrt{\varepsilon/(2D_k)}$, with probability at least $1-\delta$.

Writing $\widetilde\Phi_{\mathcal E}(P)$ for the estimated
coefficients, we construct the low-degree approximation
$\widetilde\Phi:=\sum_{|P|\le k}\widetilde\Phi_{\mathcal E}(P)P$.
By Parseval's identity, the squared estimation and truncation
errors add, giving, with probability at least $1-\delta$,
\begin{equation}
\begin{aligned}
    \norm{\widetilde\Phi-\Phi_{\mathcal E}}_2^2
    &=\underbrace{
        \sum_{|P|\le k}|\widetilde\Phi_{\mathcal E}(P)
        -\widehat\Phi_{\mathcal E}(P)|^2
    }_{\text{estimation error}}
    +\underbrace{
        \mathbf W^{>k}[\Phi_{\mathcal E}]
    }_{\text{truncation error}}\le \frac{\varepsilon}{2}+\frac{\varepsilon}{2}
    =\varepsilon.
\end{aligned}
\end{equation}
To ensure that the learned hypothesis represents a valid
quantum channel, we follow~\cite[Section~4.2]{NPVY} and
project $\widetilde\Phi$ onto the set of Choi representations
of CPTP maps,
\begin{align}
    \widetilde\Phi^*
    :=\arg\min_{\Phi}\norm{\Phi-\widetilde\Phi}_2^2
    \qquad\text{subject to}\qquad
    \Phi\succeq0,\quad \Tr_{\mathrm{out}}(\Phi)=I_{\mathrm{in}}.
\end{align}
Since this is a projection onto a closed convex set containing
the true Choi representation $\Phi_{\mathcal E}$, it can only
decrease the approximation error. Thus, the channel
$\widetilde{\mathcal E}$ corresponding to $\widetilde\Phi^*$
satisfies the desired learning guarantee.

As discussed above, implementing this projection via standard
semidefinite programming techniques involves solving an
exponentially large SDP, precluding a strongly subexponential
time guarantee. Crucially, however, the projection requires no
additional samples. Since
$D_k\le(n+1)^{O(k)}\le 2^{O(n^\gamma)}$, the total sample
complexity is
\begin{align}
    m=O\left(\frac{D_k^2}{\varepsilon}
    \log\left(\frac{2D_k}{\delta}\right)\right)
    \le 2^{O(n^\gamma)}\varepsilon^{-1}\log(2/\delta).
\end{align}
\end{proof}
\paragraph{Agnostic learning of quantum channels.}
By omitting the computationally expensive projection step in
the above algorithm, we obtain both strongly subexponential
sample and time complexity, at the expense of no longer
guaranteeing that the learned matrix represents a valid quantum
channel. Furthermore, building upon the agnostic process learning
techniques of~\cite{Wadhwa2025agnostic,DOY}, we can relax the
assumption that the unknown channel is itself implementable
in $\QAC^0$. In this setting, known as \emph{agnostic learning}, the goal is
to approximate an arbitrary unknown channel nearly as well as
the best approximation within a given circuit class. 

More
precisely, let $\mathscr C$ denote the class of $n$-to-$1$ qubit
$\QAC^0$ channels with fixed constant depth and polynomial
ancilla bounds. Given access to an arbitrary $n$-to-$1$ qubit
channel $\mathcal F$, the above low-degree Pauli learning
algorithm outputs a matrix $\widetilde\Phi$ satisfying, with
probability at least $1-\delta$,
\begin{align}
    \norm{\widetilde\Phi-\Phi_{\mathcal F}}_2
    \le
    \inf_{\mathcal E\in\mathscr C}
    \norm{\Phi_{\mathcal E}-\Phi_{\mathcal F}}_2
    +\varepsilon,
    \label{eq:agnostic-channel-learning}
\end{align}
with sample and time complexity
$2^{O(n^\gamma)}\poly(1/\varepsilon,\log(1/\delta))$,
for constant $\gamma>0$ and inverse-polynomial accuracy
$\varepsilon$.

To see this, let $(\Phi)_{\le k}$ denote the degree-$k$ Pauli
truncation of a matrix $\Phi$. Since Pauli truncation is an
orthogonal projection, it gives the closest degree-$k$
approximation to $\Phi$ in Frobenius norm. Thus, for any
$\mathcal E\in\mathscr C$,
\begin{align}
    \norm{\Phi_{\mathcal F}-(\Phi_{\mathcal F})_{\le k}}_2
    &\le \norm{\Phi_{\mathcal F}-(\Phi_{\mathcal E})_{\le k}}_2\le \norm{\Phi_{\mathcal F}-\Phi_{\mathcal E}}_2
    +\norm{\Phi_{\mathcal E}-(\Phi_{\mathcal E})_{\le k}}_2.
\end{align}
By \Cref{prop:pauli-localization}, for our choice of $k$ and
sufficiently large $n$, the truncation error of every channel
in $\mathscr C$ is at most $\varepsilon/2$ in normalized
Frobenius norm. Furthermore, applying the preceding
coefficient-estimation procedure with squared-error tolerance
$\varepsilon^2/2$ ensures that
$\norm{\widetilde\Phi-(\Phi_{\mathcal F})_{\le k}}_2
\le\varepsilon/2$ with probability at least $1-\delta$.
Combining these bounds via the triangle inequality and taking
the infimum over $\mathcal E\in\mathscr C$ gives
\Cref{eq:agnostic-channel-learning}.

\paragraph{Connections to other learning results.}
The above learning algorithms rely only on low-degree Fourier
and Pauli concentration. Thus, strengthening the concentration
bounds of \Cref{sec:qualitative-qlmn} would directly improve
the complexity of learning the low-degree approximations.
However, subsequent developments in learning $\QAC^0$ circuits
have exploited a stronger structural property known as
\emph{low-support concentration}. Rather than merely requiring
that most of the Pauli weight lies on low-weight Pauli strings,
this property requires that most of the weight lies on Pauli
strings supported on a common small subset of qubits.

Bao and Escudero Guti\'errez~\cite{baogut} observed that the
concentration techniques of~\cite{NPVY} also establish that
the Choi states of single-output $\QAC^0$ circuits are
approximately quantum juntas. Exploiting this additional
structure, they improved the sample complexity of the
channel-learning algorithm. Vasconcelos and Huang~\cite{Learning} addressed the more general
task of learning entire $\QAC^0$ unitaries, obtaining both
quasipolynomial sample and time complexity. Their algorithm
learns low-support approximations to the Heisenberg-evolved
single-qubit Pauli observables and combines (or ``sews'') them
into a unitary approximation, which can be implemented by a
polylogarithmic-depth quantum circuit. Crucially, the
low-support structure allows the unitary projections in the
sewing procedure to be performed efficiently, thereby
overcoming the computational bottleneck encountered in
channel learning.

Since low-degree concentration does not necessarily imply
low-support concentration, neither of these stronger learning
guarantees immediately extends to circuits with polynomially
many ancillae via localization alone. We discuss this limitation
further in \Cref{sec:learning-limitations}.

\subsection{Strong PRUs and Strong Unitary Designs are not in $\QAC^0$}
\label{sec:strong-pru}

Two commonly studied notions of efficiently implementable
ensembles that resemble Haar-random unitaries are
\emph{pseudorandom unitaries} (PRUs) and \emph{unitary designs}.
In both cases, the goal is to construct an ensemble such that
an adversary with oracle access to a unitary $V$ cannot
distinguish whether $V$ was drawn from the ensemble or the Haar
measure. PRUs provide computational indistinguishability
against polynomial-time quantum adversaries, while approximate
unitary $t$-designs provide statistical indistinguishability
against computationally unbounded adversaries making at most
$t$ oracle queries. For both notions, we distinguish between
\emph{weak} and \emph{strong} pseudorandomness, depending on
whether the adversary may query only $V$ or both $V$ and its
inverse $V^\dagger$, respectively.

Interestingly, this distinction between weak and strong
pseudorandomness manifests itself in the implementation circuit depth. With all-to-all connectivity,
a recent line of work~\cite{LL24,SHH24,CSBH25} has culminated
in $O(\log\log n)$-depth constructions of weak approximate
unitary designs of constant order and inverse-polynomial
error, and $\poly(\log\log n)$-depth constructions of weak PRUs
under cryptographic assumptions. In contrast, Schuster, Ma,
Lombardi, Brand\~ao, and Huang~\cite{SMLBH25} showed that
$\Omega(\log n)$ depth is necessary even for strong approximate
unitary $2$-designs, and obtained matching upper bounds for
strong designs of constant order and strong PRUs.
However, these lower bounds rely on bounded gate arity,
raising the question of whether weak and strong pseudorandomness
can be achieved in constant depth using unbounded-arity gates.

In the constant-depth setting, Foxman, Parham, Vasconcelos,
and Yuen~\cite{RandomUnitaries} showed that weak approximate
unitary designs of constant order can be implemented in
$\QAC^0$ to any fixed inverse-polynomial error, whereas
strong approximate unitary designs of polynomial order can
be implemented in $\QAC_f^0$ to exponentially small error.
Under the assumption of subexponential post-quantum LWE
security, they obtained analogous constructions for PRUs,
with weak PRUs in $\QAC^0$ up to any fixed inverse-polynomial
implementation error and strong PRUs in $\QAC_f^0$.
This left open whether Fan-Out is necessary for strong
pseudorandomness. We now show that it is, as a direct
consequence of the localization theorem.

Our proof builds upon the inverse-query distinguisher of
Schuster et al.~\cite{SMLBH25}, which probes the lightcone
structure of a unitary $V$ by conjugating a single-qubit Pauli
observable by $V$. Intuitively, for a Haar-random unitary,
an observable initially supported on a single qubit spreads
across the entire system. For a shallow circuit with
bounded-arity gates, however, the spread of the observable
is restricted by its lightcone. Although $\QAC^0$ circuits
can have lightcones that encompass the entire system,
the localization theorem shows that the spread of local
observables is still highly constrained. We exploit this
distinction by measuring $V^\dagger Z_1 V\ket{0^n}$ in the
computational basis and testing whether the resulting string
has high Hamming weight.

\begin{proposition}[Strong pseudorandomness is not in $\QAC^0$]
\label{thm:inverse-test}
Let $\mathcal V_n$ be an ensemble of $n$-qubit unitaries
implementable by $\QAC^0$ circuits with polynomially many
ancillae. There exists a polynomial-time quantum distinguisher
$\mathcal D$ making one query each to $V$ and $V^\dagger$
that distinguishes $\mathcal V_n$ from the Haar measure
with advantage
\begin{align}
    \left|
    \Pr_{V\sim\mathcal V_n}[\mathcal D^V=1]
    -\Pr_{V\sim\mathrm{Haar}}[\mathcal D^V=1]
    \right|
    =1-o(1),
\end{align}
where $\mathcal D^V$ denotes the distinguisher with oracle
access to both $V$ and $V^\dagger$.
Consequently, $\mathcal V_n$ cannot be a strong PRU or a
strong approximate unitary $2$-design with error $o(1)$.
\end{proposition}

\begin{proof}
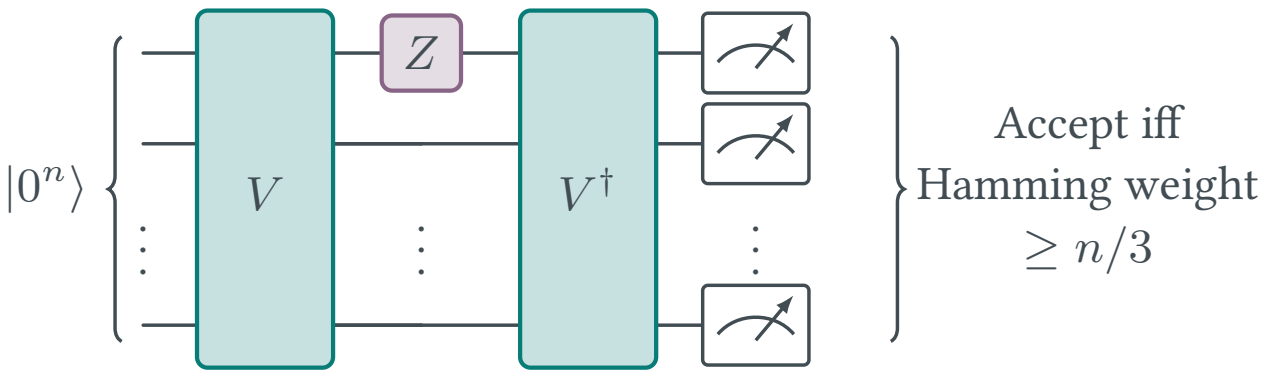
\begin{figure}[t!]
\centering
\begingroup
\tikzset{
  inverse-unitary/.style={
    draw=TransportTeal,fill=TransportTeal!23,
    line width=.8pt,rounded corners=2pt,
    minimum width=9mm,text=Ink},
  inverse-local/.style={
    draw=TransportPlum,fill=TransportPlum!22,
    line width=.8pt,rounded corners=2pt,text=Ink},
  inverse-meter/.style={
    draw=Ink,fill=white,line width=.65pt,
    rounded corners=1pt,text=Ink}
}
\begin{quantikz}[
  column sep=5mm,
  row sep={6mm,between origins},
  wire types={q,q,n,q},
  arrows/.append style={draw=Ink,line width=.65pt},
  font=\small,text=Ink
]
\lstick[wires=4,braces={draw=Ink,line width=.65pt}]{\ket{0^n}}
  & \gate[wires=4,style={inverse-unitary}]{\vphantom{V^\dagger}V}
  & \gate[style={inverse-local}]{Z}
  & \gate[wires=4,style={inverse-unitary}]{V^\dagger}
  & \meter[style={inverse-meter}][5mm][4mm]{}
  & \rstick[wires=4,braces={draw=Ink,line width=.65pt}]{
      \shortstack{Accept iff\\Hamming weight\\$\ge n/3$}}
    \setwiretype{n}
\\
  & & \qw & & \meter[style={inverse-meter}][5mm][4mm]{} & \setwiretype{n}
\\
\vdots & & \vdots & & \vdots &
\\
  & & \qw & & \meter[style={inverse-meter}][5mm][4mm]{} & \setwiretype{n}
\end{quantikz}
\endgroup
\caption{\textbf{The inverse-query distinguisher.}
Starting from $\ket{0^n}$, apply $V$, a single-qubit $Z$
on the first qubit, and $V^\dagger$, then measure in the
computational basis. Accept when the outcome has Hamming
weight at least $n/3$. For $V$ implemented in $\QAC^0$
with polynomially many ancillae, the OpenAI localization theorem bounds the
acceptance probability by $o(1)$, whereas its average over
Haar-random $V$ is $1-o(1)$ (\Cref{thm:inverse-test}).}
\label{fig:inverse-test}
\end{figure}

Consider the inverse-query distinguisher illustrated in
\Cref{fig:inverse-test}. Starting from $\ket{0^n}$,
we apply $V$, a single-qubit Pauli $Z$ gate on the first
qubit, and then $V^\dagger$. We measure the resulting
state in the computational basis and accept if the
observed string has Hamming weight at least $n/3$.
Writing $M_n=\sum_{i=1}^n(\ket{1}\bra{1})_i$ for the
mismatch-count operator associated with $\ket{0^n}$,
the acceptance probability is
\begin{align}
    p(V)
    =\norm{\Pi^{M_n}_{\geq n/3}
    V^\dagger Z_1V\ket{0^n}}^2.
\end{align}
The intuition behind this acceptance criterion is illustrated
in \Cref{fig:haar-dists}. For $\QNC^0$ circuits, lightcone
constraints imply that the measurement outcome has Hamming
weight at most $O(1)$. Although $\QAC^0$ circuits may have
global lightcones, the localization theorem implies that
large Hamming weights remain negligibly likely. In contrast,
for Haar-random unitaries, the Hamming weight is concentrated
around $n/2$, on average over the Haar measure.
We now formalize this distinction.

\paragraph{Case 1: $\QAC^0$ unitaries.}
Suppose $V$ is implemented by a $\QAC^0$ circuit $C$
on $N=n+a$ qubits, with $a=\poly(n)$ ancillae.
Since $C$ implements a unitary channel, there exists
an input-independent ancilla state $\ket{\eta}$ such that
\begin{align}
    C(\ket{\psi}\otimes\ket{0^a})
    =V\ket{\psi}\otimes\ket{\eta}
\end{align}
for every $\ket{\psi}$. Consequently,
\begin{align}
    C^\dagger(Z_1\otimes I_a)C\ket{0^N}
    =(V^\dagger Z_1V\ket{0^n})\otimes\ket{0^a}.
\end{align}
Thus, the inverse-query circuit returns the ancillae to
their initial state, even if $C$ itself does not.

Let $M_N$ denote the mismatch-count operator associated
with $\ket{0^N}$ and let $A=(\ket{1}\bra{1})_1$.
Writing $Z_1\otimes I_a=2\Pi^A_{=0}-I$, we obtain
\begin{align}
    p(V)
    &=\norm{\Pi^{M_N}_{\geq n/3}
    C^\dagger(2\Pi^A_{=0}-I)C\ket{0^N}}^2 =4\norm{\Pi^{M_N}_{\geq n/3}
    C^\dagger\Pi^A_{=0}C\ket{0^N}}^2,
\end{align}
where the identity term vanishes since
$\Pi^{M_N}_{\geq n/3}\ket{0^N}=0$.
This is precisely the expression controlled by the
localization theorem. Since $N\leq n^c$ for some constant
$c>1$, we can choose constants $0<s<t<1/c$ such that
$N^t<n/3$ for sufficiently large $n$.
Applying \Cref{thm:zero-localization} to $C^\dagger$,
we obtain
\begin{align}
    p(V)
    &\leq 4\norm{\Pi^{M_N}_{\geq N^t}
    C^\dagger\Pi^A_{=0}C\Pi^{M_N}_{=0}}_\infty^2\leq 4e^{-2N^s}.
\end{align}
Hence, the distinguisher accepts with negligible
probability for every $V\in\mathcal V_n$.

\begin{figure}[t!]
    \centering
    \begingroup
\providecommand{\QNC}{\mathsf{QNC}}
\providecommand{\QAC}{\mathsf{QAC}}
\definecolor{lightconecolor}{HTML}{738398}
\definecolor{localizationcolor}{HTML}{208C78}
\definecolor{haarcolor}{HTML}{4E77A4}

\begin{tikzpicture}[
    x=1cm, y=1cm,
    baseline rule/.style={draw=black!48, line width=.35pt},
    profile/.style={line width=.85pt, line join=round, line cap=round},
    class label/.style={anchor=west, inner sep=0pt, font=\small},
    tick label/.style={anchor=north, inner sep=1pt, font=\scriptsize}
]
  % A single scale for all three rows: x = 0, 1.8, 2.7, 5.4.
  \foreach \row in {0,1.05,2.10}
    \draw[baseline rule] (0,\row) -- (5.4,\row);

  % Bounded-arity circuits have a strict support cutoff.
  \begin{scope}[yshift=2.10cm]
    \path[fill=lightconecolor!28] (0,0) -- (0,.61)
      .. controls (.18,.63) and (.29,.51) .. (.42,.37)
      -- (.42,0) -- cycle;
    \draw[profile, lightconecolor] (0,.61)
      .. controls (.18,.63) and (.29,.51) .. (.42,.37) -- (.42,0);
    \node[class label] at (5.68,.30) {$\QNC^0$};
  \end{scope}

  % Localization controls the upper tail; the curve is schematic.
  \begin{scope}[yshift=1.05cm]
    \def\localizedcurve{(0,.43)
      .. controls (.13,.65) and (.29,.70) .. (.46,.56)
      .. controls (.69,.36) and (.80,.16) .. (1.13,.085)
      .. controls (1.49,.021) and (1.76,.010) .. (2.04,.007)
      .. controls (2.49,.003) and (3.4,.001) .. (5.4,.001)}
    \path[fill=localizationcolor!22] \localizedcurve -- (5.4,0) -- (0,0) -- cycle;
    \draw[profile, localizationcolor] \localizedcurve;
    \node[class label] at (5.68,.30) {$\QAC^0$};
  \end{scope}

  % Symmetric schematic of the Haar-averaged weight distribution.
  \def\haarcurve{(0,.001)
    .. controls (1.87,.001) and (2.14,.002) .. (2.38,.32)
    .. controls (2.52,.51) and (2.56,.66) .. (2.70,.66)
    .. controls (2.84,.66) and (2.88,.51) .. (3.02,.32)
    .. controls (3.26,.002) and (3.53,.001) .. (5.4,.001)}
  \path[fill=TransportPlum!22] \haarcurve -- (5.4,0) -- (0,0) -- cycle;
  \draw[profile, TransportPlum] \haarcurve;
  \node[class label] at (5.68,.30) {Haar-random unitaries};

  \draw[black!48, line width=.45pt, dash pattern=on 1.6pt off 2pt]
    (1.8,0) -- (1.8,2.79);
  \foreach \pos/\value in {0/0,1.8/{n/3},2.7/{n/2},5.4/n}{
    \draw[baseline rule] (\pos,0) -- ++(0,-.065);
    \node[tick label] at (\pos,-.095) {$\value$};
  }
  \node[font=\footnotesize, anchor=north, inner sep=0pt] at (2.7,-.48)
    {Hamming weight};
\end{tikzpicture}
\endgroup
    \caption{
    Schematic Hamming-weight distributions of the
    computational-basis measurement outcome of
    $V^\dagger Z_1V\ket{0^n}$.
    The distribution is strictly localized for $\QNC^0$,
    approximately localized for $\QAC^0$, and concentrated
    around $n/2$ on average for Haar-random unitaries.
    The dashed line indicates the acceptance threshold
    of the inverse-query distinguisher.
    }
    \label{fig:haar-dists}
\end{figure}
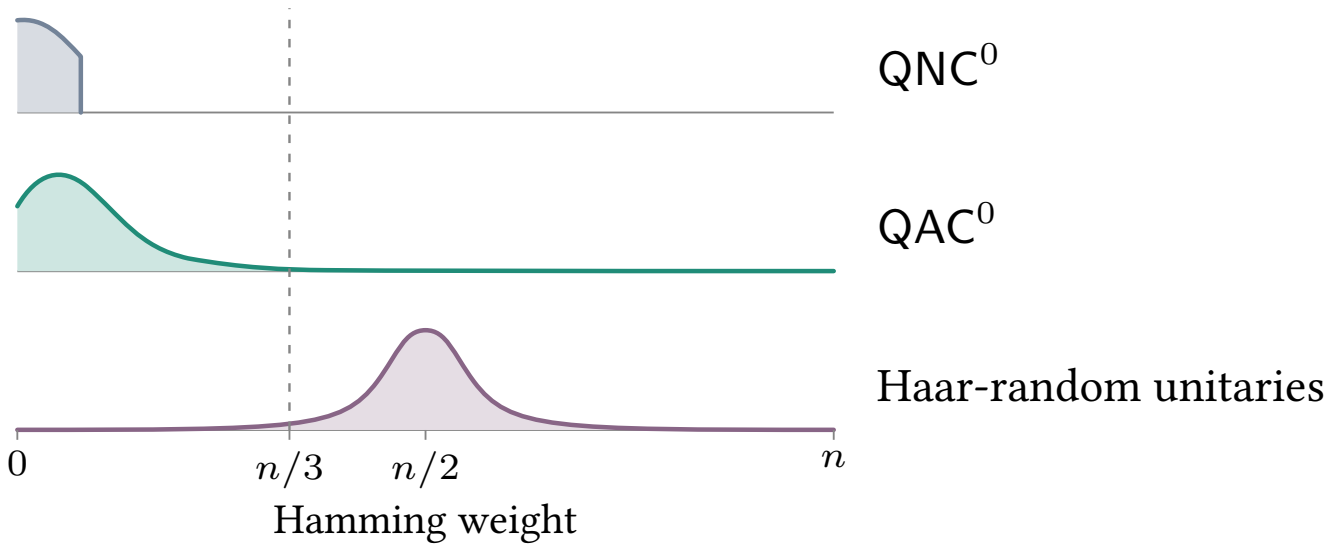

\paragraph{Case 2: Haar-random unitaries.}
Let $D=2^n$. By Haar invariance, the measurement outcomes
$x\neq 0^n$ are equally likely on average.
Moreover, since $V\ket{0^n}$ is a Haar-random state and
$Z_1$ is a traceless Pauli operator, the standard
second-moment identity gives
\begin{align}
    \mathbb E_{V\sim\mathrm{Haar}}
    \left[|\bra{0^n}V^\dagger Z_1V\ket{0^n}|^2\right]
    =\frac{1}{D+1}.
\end{align}
Thus, each nonzero string occurs with probability
$D/(D^2-1)\geq 1/D$, averaged over the Haar measure.
In particular, the probability of observing a string of
Hamming weight at least $n/3$ is at least that of a
uniformly random string.
By Hoeffding's inequality,
\begin{align}
    \mathbb E_{V\sim\mathrm{Haar}}[p(V)]
    \geq \Pr_{x\sim\{0,1\}^n}[|x|\geq n/3]
    \geq 1-e^{-n/18}.
\end{align}
Combining the two cases, the distinguisher distinguishes
$\QAC^0$ unitaries from Haar-random unitaries with advantage
at least $1-e^{-n^{\Omega(1)}}$, using only one query each
to $V$ and $V^\dagger$ and polynomial-time computation.
\end{proof}

Beyond ruling out strong pseudorandomness in $\QAC^0$,
\Cref{thm:inverse-test} illustrates how the localization
theorem can serve as a substitute for lightcone-based
arguments in circuits with unbounded-arity gates.
Although $\QAC^0$ circuits may have global lightcones,
their ability to spread local perturbations remains
highly constrained. Together with the constructions of~\cite{RandomUnitaries},
this resolves the question of whether Fan-Out is necessary
for strong pseudorandomness in constant depth.
While $\QAC^0$ circuits can implement weak approximate
unitary designs of any constant order, they cannot
implement even strong approximate unitary $2$-designs
with vanishing design error. Similarly, under cryptographic
assumptions, weak PRUs admit $\QAC^0$ implementations
to any fixed inverse-polynomial accuracy, whereas strong
PRUs cannot be implemented exactly in $\QAC^0$.
Thus, Fan-Out enables a strictly stronger notion of
pseudorandomness in constant depth.

\subsection{Localization with indexing and quantum advice}
\label{sec:quantum-advice}
Somewhat surprisingly, localization can be used to obtain lower bounds for quantum circuit models which are potentially more powerful than $\QAC^0$.
In particular, one can show that:
\begin{itemize}
    \item $\Parity \not \in \QAC^0/\qpoly$, meaning that even with non-uniform quantum advice (which does not depend on the input), $\QAC^0$ is still unable to compute parity.
    \item $\Parity \not \in \QAC^0_{\Ind}$. Recall that $\Ind$ is the Boolean function which takes as input a string $x \in \{0, 1\}^{2^k}$ and an index $i \in \{0, 1\}^k$ and outputs $x_i$. As mentioned in \Cref{sec:progress}, it is still unknown whether $\Ind \in \QAC^0$ and a negative resolution would yield a natural separation of  $\AC^0$ from $\QAC^0$ \footnote{See \Cref{sec:limitations} for more discussion on $\QAC^0$ vs. $\AC^0$}. Hence, the quantum class obtained by augmenting $\QAC^0$ with coherent $\Ind$ gates (or so-called QRAM), $\QAC^0_{\Ind}$, may strictly contain $\QAC^0$. While this still may be true, one can show that $\Parity$ is not computable even with this potentially larger gateset.
    \item $\Parity \not \in \QAC^0_{\Ind}/\qpoly$, with \emph{both} indexing gates and quantum advice, $\QAC^0$ is still unable to compute Parity.
\end{itemize}
These extensions rely on two key observations. First, the
mismatch-count operators appearing in product projection
localization need only count mismatches on a designated
subset of qubits, which can be chosen to exclude the quantum
advice register. Second, the low-degree polynomial
approximation techniques used to handle generalized Toffoli
gates can be adapted to coherent indexing gates with only
a slight loss in parameters. Crucially, these two modifications
are compatible, allowing us to establish lower bounds in the
presence of both indexing gates and quantum advice.
All three results hold in the stronger average-case setting.

\begin{proposition}[Parity$~\notin\QAC^0/\mathsf{qpoly}$]
\label{prop:quantum-advice}
Let $C$ be a $\QAC^0$ circuit acting on $N=n+a+q$ qubits, with $N\le n^c$ for some constant $c\ge1$ and let $\ket{\alpha}$ be some $q$-qubit advice state. Let $C(x,\ket{\alpha})$ denote the outcome when measuring a designated output qubit on input $x$ with advice $\ket{\alpha}$. For every fixed $s \in (0, 1/c)$ and all sufficiently large $n$,
\begin{align}
\left|
\Pr_{x\sim\{0,1\}^n}
[C(x,\ket{\alpha})=\mathrm{Parity}(x)]-\frac12
\right|
\le e^{-N^s}
\end{align}
In particular, \[\Parity \not \in \QAC^0/\qpoly.\]
\end{proposition}
\begin{proof}
Set $\ket{\gamma}=\ket{0^a}\ket{\alpha}$. On input $x$, the probability that $C$ outputs $\ket{0}$ is $\bra{x, \gamma}C^{\dag} P C\ket{x, \gamma}$, where $P=\proj{0}_o\otimes I_{\ne o}$ and $o$ is the output qubit. Since half the inputs have odd parity, the probability $p$ that $C$ correctly computes parity on a uniform input satisfies
\begin{align}
p-\frac{1}{2}
&= 2^{-n}\sum_{x\in\{0,1\}^n}(-1)^{|x|}
   \bra{x,\gamma}C^\dagger P C\ket{x,\gamma} = 2^{-n}\operatorname{Tr}\!\left[
   \bigl(Z^{\otimes n}\otimes\proj{\gamma}\bigr)
   C^\dagger P C \right].
\end{align}
Evaluating the trace in the Hadamard basis on the input qubits gives
\begin{align}
p-\tfrac12
= 2^{-n}\sum_{u\in\{+,-\}^n}
  \bra{\bar u,\gamma}C^\dagger P C\ket{u, \gamma},
\end{align}
where $|u\rangle=\bigotimes_{i=1}^n|u_i\rangle = Z^{\otimes n}\ket{\overline{u}}$. Fix $u$ and let $M_u$ count mismatches with $\ket{u}$ on the $n$ input qubits. Let $A=I-P$ count a mismatch with $\ket{0}$ on the output qubit, so that $\Pi^A_{=0}=P$. Since $N^{1/c}\le n$ and $s<1/c$, \Cref{cor:low-high} applied to $U=C^\dagger$ with exponents $(\alpha,\delta,\beta)=(s,0,1/c)$ gives
\begin{align}
\bigl|\bra{\overline{u}, \gamma}C^{\dag} P C\ket{u, \gamma}\bigr|
\le
\bigl\|\Pi^{M_u}_{\ge N^{1/c}}\,C^{\dag} P C\,\Pi^{M_u}_{=0}\bigr\|
\le e^{-N^s}.
\end{align}
Averaging over $u$ gives $|p-\frac{1}{2}|\le e^{-N^s}$. The bound is uniform over pure advice states and extends to mixed advice by linearity. Thus, we conclude that $\mathsf{Parity}\notin\mathsf{QAC}^0/\mathsf{qpoly}$.
\end{proof}

We will now move on to $\QAC^0$ circuits augmented with
\emph{coherent indexing gates}. These gates correspond
to the classical indexing function
$\operatorname{Index}_L(x,i)=x_i$, which
returns the $i$-th bit of $x$. These gates implement the quantum random-access memory (QRAM) operation, allowing a quantum address to access an explicit data register in superposition. Formally, the coherent
indexing gate acts as
\begin{align}
\operatorname{Index}_L\ket{j,z,b}
=\ket{j,z,b\oplus z_j},
\label{eq:indexing-gate}
\end{align}
where $z\in \{0, 1\}^L$ and $j \in \{0, 1\}^{\lceil\log_2L \rceil}$. If $j$ is not a valid index, i.e., $j$ is the binary expansion of an integer greater than $L - 1$, then the operator acts as the identity. We will write $\QAC^0_{\Ind}$ to refer to the set of Boolean functions computable by constant-depth polynomial-size quantum circuits consisting of those gates allowed in $\QAC^0$ circuits as well as indexing gates of arbitrary size. It is still unknown whether either of $\QAC^0 \subseteq \QAC^0_{\Ind}$ or $\QAC^0_{\Ind} \subseteq \QAC^0_f$ are strict inclusions. These questions have been explicitly raised in a number of works including \cite{GrierMorrisWu}, \cite{DickeGGJ}, and \cite{sun_wang}. Here we show that the latter inclusion is indeed strict: 
\begin{proposition}[Parity$~\notin\QAC^0_{\Ind}$]
\label{thm:indexing}
Let $C$ be a constant-depth quantum circuit acting on $N = n+a = n^k$ qubits which consists of arbitrary single-qubit gates, generalized Toffoli gates, and coherent indexing gates. Let $C(x)$ denote the outcome when measuring a designated output qubit after running $C$ on input $x$ then for every fixed $s \in (0, 1/k)$
\begin{align}
\left| \Pr_{x\sim\{0,1\}^n} [C(x)=\mathrm{Parity}(x)]-\frac12 \right|
\le e^{-N^s}
\end{align}
In particular,
\[\mathrm{Parity}\notin\QAC^0_{\Ind}.\]
\end{proposition}
\begin{proof}
This proof proceeds by modifying the proof of \Cref{lem:small} to remove a layer containing both Toffoli and indexing gates. Expanding over the possible addresses still gives products of three projections. We show that their total coefficient weight is small enough to recover the same localization bound, at which point the parity calculation in the preceding proof applies.

Let $J,D,b$ denote the address register, data register, and target qubit of $\operatorname{Index}_L$. Since $X=I-2\proj{-}$, we have
\begin{align}
\operatorname{Index}_L
= I-2\sum_{j=0}^{L-1}\proj{j}_J\otimes
  \bigl(\proj{1}_{D_j}\otimes I_{D\setminus D_j}\bigr)\otimes\proj{-}_b .
\end{align}
Each summand is a product projection and vanishes on every invalid address. Including the identity, the sum of the absolute coefficients is $1+2L\le 1+2N$. Recall that for a Toffoli gate this sum is exactly $3$, since the gate has the form $I-2Q$ for a product projection $Q$.

Let $F$ be a product projection supported on $r\le N^u$ qubits. After absorbing the initial single-qubit gates into $F$, let $R$ denote the first multiqubit layer and $V$ the remaining depth-$(d-1)$ circuit. In $RFR^\dagger$, all gates disjoint from $F$ cancel, leaving at most $r$ gates. Expanding on both sides of $F$ gives
\begin{align}
RFR^\dagger=\sum_\ell c_\ell Q_\ell F S_\ell,
\qquad
\sum_\ell |c_\ell|\le (1+2N)^{2r},
\end{align}
where $Q_\ell$ and $S_\ell$ are product projections since the gates in
$R$ are disjoint.

Fix $u<v<t$. By the three-factor estimate in the proof of \Cref{lem:small}, the block of $VQ_\ell F S_\ell V^\dagger$ from zero to at least $N^t$ mismatches has norm at most $3e^{-N^v}$. Summing over $\ell$ gives
\begin{align}
\bigl\|\Pi^M_{\ge N^t}\,VRFR^\dagger V^\dagger\,\Pi^M_{=0}\bigr\|
\le 3(1+2N)^{2r}e^{-N^v}
\le e^{-N^u}
\end{align}
 This proves the small-support bound and implies the zero-mismatch case of \Cref{cor:low-high} for the enlarged gate set.

Set $P=\proj{0}_o\otimes I_{\ne o}$. As in the preceding proof,
\begin{align}
\left|\Pr_{x\sim\{0,1\}^n}[C(x)=\mathsf{Parity}(x)]-\frac{1}{2}\right|
&\le 2^{-n}\sum_{y\in\{+,-\}^n}
  \bigl|\bra{\bar y,0^a}C^\dagger P C\ket{y,0^a}\bigr|
\le e^{-N^s}.
\end{align}
The last inequality applies localization with exponents $(s,0,1/k)$, since $\ket{y}$ and $\ket{\bar y}$ have zero and $n=N^{1/k}$ mismatches with $y$, respectively. This completes the proof.
\end{proof}
\noindent Because we can recover product projection for $\QAC^0_{\Ind}$ circuits, we can immediately apply the same argument from the proof of \Cref{prop:quantum-advice} to obtain the following corollary:
\begin{corollary}[Parity is Hard With Indexing \& Quantum Advice]
\label{cor:indexing-advice}
$\mathrm{Parity}\notin
\QAC^0_{\Ind}/\mathsf{qpoly}.$
\end{corollary}
\subsection{Classical Simulation in Subexponential Time}
We will now show that \Cref{cor:low-high} gives us a relatively straightforward way to classically simulate $\QAC^0$ circuits much more efficiently than a full state-vector-like approach:
\label{sec:classical-simulation}
\begin{theorem}\label{thm:sim}
    For all $\epsilon > 0$ there exists a deterministic classical algorithm, which takes as input the description of a depth-$d$ $\QAC$ circuit acting on $n$ qubits, $U$, and bit strings $x, y \in \{0, 1\}^n$ which outputs $|\bra{x}U\ket{y}|^2$
    to arbitrarily small constant additive error, running in time $O_{d, \epsilon}(2^{n^{\epsilon}})$.
\end{theorem}
\begin{proof}
Observe that the quantity can be suggestively rewritten as
    \begin{align}
    |\bra{x}U\ket{y}|^2 &= \bra{y}U^{\dag} \proj{x} U\ket{y}
    \end{align}
    Note that $\Pi_x := \proj{x}$ is a product projection, so the (unnormalized) state $U^{\dag}\Pi_xU\ket{y}$ has overwhelming support on strings $z\in \{0, 1\}^n$ satisfying $|y - z| \leq n^{a}$ for any $a < 1$ - this fact is essential to avoid a full state-vector simulation.

    In order to estimate $\bra{y}U^{\dag}\Pi_xU\ket{y}$ we consider the slightly more general task of estimating $\bra{z}U^{\dag}BU\ket{z'}$ for any $n$-qubit product projection and bit strings $z, z'$. Without a loss of generality suppose that $B$ does not act as the identity on wire $i$ for all $i \in [m] \subseteq [n]$. Now, observe that $U^{\dag}BU = \prod_{i = 1}^mU^{\dag}\hat{B}_iU$ with $\hat{B}_i$ being the operator which is $B_i$ on the $i$th wire and identity elsewhere. Now, let $A_i = U^{\dag}\hat{B}_iU$. The algorithm will iteratively approximate just enough information about the product $A_mA_{m - 1}\cdots A_1$ to estimate its $(y, y)$ entry.

    Note that each $A_i$ itself is a product projection conjugated by a depth-$d$ $\QAC^0$ circuit, so almost all of its non-negligible entries are close to the diagonal. Concretely, we can explicitly expand as
    \begin{align}
         \bra{y}A_m\cdots A_1\ket{y} &= \sum_{z \in \{0, 1\}^n}
         \bra{y}A_m\cdots A_2\ket{z} \bra{z}A_1\ket{y}
    \end{align}
     However, \Cref{cor:low-high} guarantees that for all $0 < s < t < 1$ the (unnormalized state) $A_1\ket{y}$ satisfies
    \begin{align}
        &\|\Pi_{|z - y|\geq n^s}A_1\ket{y}\|_2 \leq 2^{-n^t} 
    \end{align}
    where $\Pi_{|z - y| \geq n^s}$ projects onto basis states outside the Hamming ball of radius $n^s$ centered at $y$. Thus,
    \begin{align}
         \bra{y}A_m\cdots A_1\ket{y} &\approx \sum_{z \in B_{n^s}(y)}
         \bra{y}A_m\cdots A_2\ket{z} \bra{z}A_1\ket{y}
    \end{align}
    Now, let us see how we can recursively compute $\bra{z}A_1\ket{y}$. First, assume that $U$ has at least one layer of multiqubit gates - otherwise it is a tensor product of single-qubit gates in which case the classical simulation can be done trivially in $O(n)$ time.
    Write $U$ as $U = LDV$ where $L$ is the final layer of single-qubit gates, $D$ the final layer of generalized Toffoli, and $V$ is the remaining depth-$(d - 1)$ $\QAC$ circuit. For the conjugated single-qubit product-projection $A_1$, 
    \begin{align}
        \bra{z}A_1\ket{y} = \bra{z}V^{\dag}D^{\dag} (L_i^{\dag}B_iL_i\otimes I_{[n]\setminus \{i\}})DV\ket{y}
    \end{align}
    Let $P_i = L_i^{\dag}B_iL_i$, this operator is still a product-projection acting non-trivially on one qubit. Now, we will consider what happens when we evolve this operator by the final layer of generalized Toffoli gates. If no gate from $D$ acts on the $i$th wire then the operator is unchanged and we are left with $V^{\dag}P_iV$. However, if some gate $G$ does act on this wire then there are two cases to consider:
    \begin{itemize}
        \item The $i$th wire is the target of $G$ with controls on $S \subset [n]$. In this case, observe that $G = X_i \otimes \proj{1}_S + I_i \otimes (I_S - \proj{1}_S)$ so,
        \begin{align}
           G^{\dag} (P_i \otimes I_S)  G &= P_i \otimes (I_S - \proj{1}_S) + XP_iX\otimes \proj{1}_S\\
           &= P_i\otimes I_S - P_i\otimes \proj{1}_S + XP_iX \otimes \proj{1}_S
        \end{align}
        \item If $G$ is controlled on $i \cup S$ with target $j$ then it is a simple exercise to show the same logic applies in a different local basis:
        \begin{align}
            G^{\dag} (P_i \otimes I_{S \cup \{j\}})  G &= P_i \otimes I_{S \cup \{j\}} - P_i\otimes \proj{-}_j\otimes \proj{1}_S + ZP_iZ\otimes \proj{-}_j\otimes \proj{1}_S
        \end{align}
    \end{itemize}
    In either case, pushing $G$ through leaves us with the following expression for the quantity we wish to estimate:
    \begin{align}
        \bra{z}A_i\ket{y} = \bra{z}V^{\dag}(P_i\otimes I)V\ket{y} - \bra{z}V^{\dag}(P_i\otimes \Pi_i)V\ket{y} + \bra{z}V^{\dag}(S_iP_iS_i\otimes \Pi_i)V\ket{y}
    \end{align}
    where \begin{align}
    (\Pi_i, S_i) = \begin{cases}
         (\proj{1}, X) & \text{ if $i$ is $G$'s target qubit}\\
        (\proj{1}\otimes \proj{+}, Z) & \text{ otherwise}
    \end{cases}
    \end{align}
    This decomposition can be computed in time $O(n)$ by checking whether $i$ is the target of $G$ or not.  At this point we recurse on each term of the form $\bra{z}V^{\dag}EV\ket{y}$ where $E$ is a new product projection determined by the final Toffoli layer of the previous circuit.

    We will now analyze the runtime of this algorithm and specify all the parameters from earlier. Recall that we wish to approximate $\bra{x}U^{\dag}BU\ket{y}$ for a product projection $B$, depth-$d$ $\QAC$ circuit on $n$ wires, and bit-strings $x, y\in \{0, 1\}^n$ in time $O(2^{n^{\epsilon}})$.
    For simplicity, first suppose that $B$ is supported on one wire. Then the root call to the algorithm makes at most three recursive calls; at this point the algorithm is at recursive level $0$. A call at level $\ell$ has already removed $\ell$ Toffoli layers, so by level $d$ only one-qubit gates remain.
    For $\ell\in[d-1]$, let $R_\ell=\lceil n^{\ell a}\rceil$. In a call for
    $\langle x'|W^\dagger B'W|y'\rangle$, we work over a Hamming ball of size $R_\ell$ at $y'$
\begin{align}
 M_\ell:=|B_{R_\ell}(y')|
       =\sum_{k=0}^{\min\{n,R_\ell\}}\binom{n}{k}
       \le (R_\ell+1)n^{R_\ell}
       =2^{O(n^{\ell a}\log n)}.
\end{align}
To see what one call costs, let $m$ be the number of wires on which its projector $B'$ is not identity. This number can be as large as $n$ because peeling off a generalize Toffoli gate which acts on all wires requires us to pick up a projector onto $\ket{1^n}$ in our new product projection. As before let $A_i=W^\dagger B_iW$. For $m\ge2$, initialize a vector $w\in \mathbb{C}^{M_{\ell}}$ with $w(y') = 1$ and $w(z) = 0$ for all other $z\in B_{R_{\ell}}(y')$. For each $A_i$ we update this vector as
\begin{align}
 w_{\rm new}(z)=\sum_{z'\in B_{R_\ell}(y')}
         \widetilde K_i[z,z']\,w(z'),\qquad z\in B_{R_\ell}(y'),
\end{align}
where $\widetilde K_i[z,z']$ estimates the previously computed value $\langle z|A_i|z'\rangle$.

Here is where the recursive calls take place. For a given pair $(z,z')$, the one-wire Toffoli identity expresses $\langle z|A_i|z'\rangle$ as a sum of at most three entries $\langle z|V^\dagger C V|z'\rangle$. Each $C$ is a product projection, and $V$ has one fewer Toffoli layer than $W$. For each term, pass $(V,C,z,z')$ to level $\ell+1$ and proceed. Every row of $\tilde{K_i}$ reads the same $w$ from the preceding update. Thus locality $m$ will result in at most $3mM_\ell^2$ recursive calls. Let $T_\ell$ denote the worst cost of a call at level $\ell$. We now have the following recurrence:
\begin{align}
    T_{\ell} \leq \poly(n)M_{\ell}^2(1 + 3T_{\ell + 1})
\end{align}
with $T_d = O(n) + 3T_1$. Thus, $T_0 \leq 3^d\poly(n)\prod_{\ell = 1}^{d - 1}M_{\ell} = O_{d}(\poly(n)2^{n^{(d - 1)a}} = O(2^{n^{\epsilon}})$. Applying \cref{cor:low-high} to each prefix $A_j\cdots A_1$, backward induction bounds the error accumulated at radius $R_\ell=n^{\ell a}$ by $e^{-\Omega(n^{(\ell-1/2)a})}$, since the next level's decay absorbs the $O(nM_\ell)$ amplification of recursive errors.
With initial radius $R_1=\lceil n^a\rceil$, the final additive error is therefore $e^{-\Omega(n^{a/2})}<c$ for all constants $c$ and sufficiently large $n$.
\end{proof}

\section{Limitations and Open Directions}
\label{sec:limitations}

While the resolution of Moore's conjecture settles a fundamental
question in shallow quantum circuit complexity, it also opens up
new avenues for research. In this section, we discuss the
quantitative limitations of product projection localization,
identify potential applications of stronger structural guarantees,
and outline several remaining questions concerning the computational
power of shallow quantum circuits.

\subsection{Toward Tighter Fourier and Pauli Concentration}
\label{sec:qlmn-limitations}
\label{sec:ancilla-gap}
\label{sec:finite-size-limitations}
\label{sec:learning-limitations}

Although product projection localization establishes concentration
of the Fourier and Pauli spectra of $\QAC^0$ circuits, its
quantitative guarantees fall short of those known for classical
$\AC^0$ circuits~\cite{LMN93,Tal17}.
In particular, while the present bounds guarantee negligible
tails above degree $N^t$ for any fixed $t>0$, it remains unclear
whether these spectra are already concentrated at polylogarithmic
degree. Establishing such a result would strengthen several of
the consequences of localization discussed in the preceding section.

Let $C$ be a depth-$d$ $\QAC^0$ circuit on $N=n+a$ qubits,
let $\mathcal E$ denote its single-output channel, and let
$f_C(x)=\Pr[C(x)=0]-\Pr[C(x)=1]$.
By \Cref{cor:fourier-localization,prop:pauli-localization},
for every fixed $0<s<t<1$ and all sufficiently large $N$,
\begin{align}
    \sum_{|S|>N^t}|\widehat f_C(S)|^2
    \le e^{-N^s}
    \qquad\text{and}\qquad
    \mathbf W^{>N^t}[\Phi_{\mathcal E}]
    \le e^{-N^s}.
    \label{eq:qlmn-current-bound}
\end{align}
Recall that the induction in \Cref{sec:finish} fixes $s$
and $t$ before taking $N$ sufficiently large. To reach
degree $(\log N)^b$, we would instead need to take
$t=b\log\log N/\log N$. Thus, extending the present bounds
to polylogarithmic degree requires a more refined analysis
of the losses in the induction as $t$ tends to zero.
Such an analysis would also provide a better understanding
of the finite-size guarantees of the localization theorem.

\begin{openproblem}[Concentration at polylogarithmic degree]
\label{op:qlmn}
    Let $G$ denote the number of generalized Toffoli gates
    in $C$. Can product projection localization be strengthened
    to establish the quantum LMN conjecture of
    \cite[Conjecture~1]{NPVY}? For polynomial ancillae,
    the conjecture asserts that for every $k$,
    \begin{align}
        \mathbf W^{>k}[\Phi_{\mathcal E}]
        \le \operatorname{poly}(G+1)\,
        2^{-\Omega(k^{1/d})}.
        \label{eq:strong-qlmn-target}
    \end{align}
\end{openproblem}
\noindent The conjecture would yield inverse-polynomial tails at degree
$O_d((\log N)^d)$ for both the Fourier and Pauli spectra.
Indeed, if $Z_S$ acts by $Z$ on $S$ and by the identity
elsewhere, then the coefficient of $Z_S\otimes Z$ in
$\Phi_{\mathcal E}$ is precisely $\widehat f_C(S)/2$.
Stronger Fourier and Pauli concentration guarantees would
have implications for several aspects of $\QAC^0$ complexity,
which we discuss below.

\paragraph{Quantitative Parity lower bounds.}
Consider a circuit computing $\mathrm{Parity}_n$ with error
at most $1/3$. Since $\widehat f_C([n])\ge 1/3$, a Fourier
tail bound below $1/9$ rules out such a circuit whenever the
degree cutoff is less than $n$. For $N\le n^c$, it suffices
to take $t<1/c$ in \eqref{eq:qlmn-current-bound}.
A stronger concentration bound with cutoff
$O_d((\log N)^b)$ would, by the same argument, yield a
size lower bound of $\exp(\Omega_d(n^{1/b}))$.\footnote{
One may add $N$ unused input qubits so that the number
of ancillae is at most the input length. This at most
doubles the circuit width and preserves the Fourier
coefficient on the original $n$ inputs.}
In particular, taking $b=d$ would yield an
$\exp(\Omega_d(n^{1/d}))$ lower bound, approaching
Rosenthal's $\exp(n^{O(1/d)}\log n)$ upper bound for
bounded-error computation~\cite[Corollary~1.2]{Rosenthal}.

\paragraph{State preparation.}
Improved concentration bounds would also help clarify the
complexity of Dicke-state preparation.
As discussed in \Cref{sec:state-synthesis-consequences},
$n$-qubit Dicke states of weight
$k\in[n^\alpha,n-n^\alpha]$, for any fixed
$\alpha\in(0,1)$, cannot be prepared by $\QAC^0$ circuits.
On the other hand, \cite{DickeGGJ} showed that Dicke states
of polylogarithmic weight can be prepared exactly in $\QAC^0$.
A gap therefore remains in the superpolylogarithmic but
subpolynomial regime.

By the equivalence established in
\cite[Corollary~1.3]{DickeGGJ}, preparing $\ket{D_k^n}$
for $k\leq n/2$ is equivalent, under constant-depth reductions
with polynomial overhead, to implementing Fanout on $k$
qubits. Since fan-out and Parity are equivalent up to Hadamard
conjugation, closing this gap is closely related to improving
the quantitative Parity lower bounds discussed above.

\begin{openproblem}[Superpolylogarithmic-Weight Dicke States]
\label{op:dicke-intermediate}
    Can $\QAC^0$ circuits prepare $\ket{D_k^n}$ for weights
    $k$ that are superpolylogarithmic but subpolynomial in $n$,
    for example $k=2^{\sqrt{\log n}}$?
\end{openproblem}

\paragraph{Learning algorithms.}
The learning algorithms discussed in
\Cref{sec:learning-consequences} estimate the Fourier or
Pauli coefficients of degree at most $k$, of which there
are $n^{O(k)}$. Concentration at polylogarithmic degree
would therefore yield quasipolynomial sample and time
complexity for learning $f_C$, and quasipolynomial sample
complexity for learning the single-output channel
$\mathcal E$. In the latter setting, however, efficiently
estimating the Pauli coefficients does not necessarily
imply that one can efficiently construct a hypothesis
corresponding to a valid quantum channel.

\begin{openproblem}[Learning Single-Output Channels]
\label{op:qac-channel-learning}
    Assuming the quantum LMN conjecture, can a valid
    single-output quantum channel approximating $\mathcal E$
    be reconstructed in quasipolynomial time from its
    estimated low-degree Pauli coefficients?
\end{openproblem}

Learning an entire $\QAC^0$ unitary presents a different
challenge. The learning algorithm of~\cite{Learning}
relies on a stronger structural property of
Heisenberg-evolved single-qubit Pauli observables,
known as \emph{low-support concentration}.
Rather than requiring that most of the Pauli mass lie
on low-weight Pauli strings, it requires concentration
on Pauli strings supported on a common, small subset
of qubits. This stronger property enables efficient
``sewing'' of the learned observables into a unitary
description of the circuit, since the necessary unitary
projections can be performed on matrices of quasipolynomial
dimension. Thus, the quantum LMN conjecture alone does not
provide the structural guarantees needed by this algorithm.

There is also a substantial gap in our understanding of
how the number of ancillae affects the complexity of
unitary learning. While \cite{Learning} establishes
quasipolynomial-time learning guarantees for $\QAC^0$
circuits with logarithmically many ancillae,
\cite{RandomUnitaries} uses pseudorandom functions to
establish a superpolynomial-time learning lower bound
for circuits with $O(n^\delta)$ ancillae, for any constant
$\delta>0$, assuming subexponential post-quantum security
of LWE.

\begin{openproblem}[Unitary Learning with Ancillae]
\label{op:qac-unitary-learning}
    Can the low-support concentration conjecture
    of~\cite[Conjecture~1]{Learning} be established for
    $\QAC^0$ circuits with polynomial ancillae?
    More generally, what is the optimal dependence of
    the sample and computational complexity of learning
    $\QAC^0$ unitaries on the number of ancillae?
\end{openproblem}
\noindent Resolving the low-support concentration conjecture would
extend the quasipolynomial-time learning algorithm
of~\cite{Learning} to polynomially many ancillae,
nearly matching the computational lower bounds
of~\cite{RandomUnitaries}.

\paragraph{Classical simulation.}
Much like the learning algorithms, the running time of our
classical simulation algorithm in \Cref{sec:classical-simulation}
depends on the Fourier concentration of the underlying circuit.
Improving \Cref{cor:fourier-localization} would therefore
directly improve its running time.
However, the algorithm makes relatively little use of the
structure of $\QAC^0$ circuits beyond their Fourier concentration.
It is conceivable that additional structural properties could
be leveraged to obtain faster simulation algorithms.
More generally, it remains interesting to understand the
complexity-theoretic and cryptographic implications of
efficient classical simulation of $\QAC^0$.

\begin{openproblem}[Classical Simulation of $\QAC^0$]
\label{op:qac-simulation}
\leavevmode\par
\begin{itemize}
    \item Can $\QAC^0$ circuits be simulated classically in
    polynomial or quasipolynomial time, in the sense of
    \Cref{thm:sim}?

    \item Can the output distributions of general $\QAC^0$
    circuits be approximately sampled by an efficient
    classical algorithm?

    \item What complexity-theoretic or cryptographic
    assumptions would rule out either form of efficient
    classical simulation?
\end{itemize}
\end{openproblem}

\subsection{Gate-Set Robustness and Space--Depth Tradeoffs}
\label{sec:fanout-robustness}

The separation $\QAC^0\subsetneq\QAC_f^0$ establishes the
importance of the choice of multiqubit gates for constant-depth
quantum computation. A complementary question is how sensitive
these circuit classes are to the choice of single-qubit gates.
Recall that access to unbounded Fanout gives rise to the
equivalence $\QNC_f^0=\QAC_f^0=\mathsf{QTC}_f^0$
\cite{HoyerSpalek,TakahashiTani}. However, the constructions
underlying this equivalence rely on arbitrary single-qubit
rotations, raising the question of whether the equivalence
continues to hold over a fixed universal gate set.

Progress toward this question has come from the study of
shallow single-qubit gate synthesis.
Kim~\cite{KimCatalytic} showed that arbitrary single-qubit
rotations can be approximated in constant depth using
Clifford+$T$ gates and Fanout, provided that a suitable
catalytic resource state is available.
Vasconcelos~\cite{VasconcelosCompilation} subsequently
established a fully unitary, constant-depth synthesis
procedure in $\QAC_f^0$ without pre-supplied resource states,
approximating arbitrary single-qubit unitaries to error
$\varepsilon$ using $O(\log^{1+\delta}(1/\varepsilon))$
ancillae for any constant $\delta>0$.
Moreover, arbitrary single-qubit rotations can be compiled
away in $\QAC^0$ while preserving constant depth and
polynomial size for bounded-error decision computation.
However, both works left open whether constant-depth
synthesis from standard ancillae could be achieved with
Fanout but without generalized Toffoli gates.

The qualitative question of gate-set robustness was recently
resolved by Folkertsma and Speelman~\cite{folkspeel},
who showed that polynomial-size $\QAC_f^0$ circuits can be
approximated to inverse-polynomial error by polynomial-size,
constant-depth circuits over
$\{H,T,\mathrm{CNOT},\mathrm{Fanout}\}$.
Thus, the Takahashi--Tani equivalence remains valid over a
fixed universal gate set in the non-uniform, bounded-error
setting. Nevertheless, a significant quantitative gap remains
in the space complexity of single-qubit gate synthesis.
Combining the depth-compression result
of~\cite{folkspeel} with the bounded-width synthesis
procedure of~\cite{VasconcelosCompilation} yields
constant-depth synthesis using
$2^{O((\log\log(1/\varepsilon))^2)}$ ancillae.
While this suffices to establish gate-set robustness at
the level of complexity classes, the resulting space
overhead is substantially larger than the polylogarithmic
space overhead achievable when generalized Toffoli gates
are available.

\begin{openproblem}[Space-efficient synthesis in $\QNC_f^0$]
\label{op:fanout-synthesis}
    Can an arbitrary single-qubit unitary be approximated
    to error $\varepsilon$ by a constant-depth circuit over
    $\{H,T,\mathrm{CNOT},\mathrm{Fanout}\}$ using only
    $\operatorname{polylog}(1/\varepsilon)$ ancillae,
    without pre-supplied resource states or intermediate
    measurements? More ambitiously, can this be achieved
    using $O(\log(1/\varepsilon))$ ancillae?
\end{openproblem}

More broadly, the optimal space--depth tradeoff for
single-qubit gate synthesis remains poorly understood,
even in the standard bounded-width gate model.
Traditional synthesis procedures achieve
$O(\log(1/\varepsilon))$ depth using a constant number of
ancillae, and this depth dependence is asymptotically
optimal in the constant-space regime
\cite{Kliuchnikov}.
In contrast, \cite{VasconcelosCompilation} achieves
$O(\log\log(1/\varepsilon))$ depth using
$O(\log(1/\varepsilon))$ ancillae and establishes a
matching depth lower bound that holds even with arbitrarily
many ancillae. While this establishes the depth optimality
of the construction, it does not establish its space
optimality.
In particular, writing $L=\log(1/\varepsilon)$, the
depth-optimal construction achieves a qubit-depth volume
of $O(L\log L)$, compared with $\Theta(L)$ for traditional
constant-space synthesis. Thus, despite the exponential
improvement in depth, the known construction does not
match the space--time efficiency of traditional synthesis
procedures. It remains unclear whether this additional
space overhead is a necessary cost of parallelization
or merely a limitation of the current construction.

\begin{openproblem}[Optimal space--depth tradeoffs for gate synthesis]
\label{op:synthesis-tradeoff}
    What is the optimal tradeoff between circuit depth
    and the number of ancillae required to approximate
    an arbitrary single-qubit unitary to error $\varepsilon$
    over a fixed universal gate set?
    In particular, can the depth-optimal
    $O(\log\log(1/\varepsilon))$ synthesis in the bounded-width
    gate model be achieved with $o(\log(1/\varepsilon))$
    ancillae? Can one simultaneously attain optimal depth
    and a qubit-depth volume of $O(\log(1/\varepsilon))$?
\end{openproblem}
\noindent Resolving these questions would provide a more quantitative
understanding of gate-set robustness and could inform the
design of space--time-efficient fault-tolerant compilation
procedures.
\subsection{Nearby Complexity Classes}
\label{sec:indexing-open}

The lower bounds established in \Cref{sec:quantum-advice}
demonstrate that neither coherent indexing gates nor
quantum advice suffice to recover the full power of Fanout.
Nevertheless, it remains unclear whether these resources
increase the computational power of $\QAC^0$ in other ways.

\paragraph{Indexing and classical computation.}
Since Fanout suffices to implement coherent indexing, while
\Cref{sec:quantum-advice} rules out Parity even in the
presence of indexing gates, we obtain the inclusions $\QAC^0
    \subseteq\QAC^0_{\mathrm{index}}
    \subsetneq\QAC_f^0.$
It remains open whether the first inclusion is strict.
Recall that measuring the target of a coherent indexing
gate on input $\ket{j,z,0}$ computes the Boolean function
$\mathrm{Index}_L(z,j)=z_j$.
Although \cite{sun_wang} recently established that
$\AC^0\not\subseteq\QAC^0$, Indexing remains a particularly
natural $\AC^0$ decision problem whose $\QAC^0$ complexity
is unknown.

A $\QAC^0$ implementation of the coherent indexing gate
would imply $\QAC^0=\QAC^0_{\mathrm{index}}$.
It would also allow constant-fold Forrelation with constant
promise gap to be solved in $\QAC^0$, by implementing the
constantly many oracle queries in the standard quantum
algorithm.
Notably, \cite{ForrelationV} establishes this containment
for $2$-fold Forrelation without requiring an indexing gate.

More generally, one can ask how much computational power
is gained by augmenting $\QAC^0$ with coherent
implementations of arbitrary $\AC^0$ functions.
While the separation $\AC^0\not\subseteq\QAC^0$ already
establishes that this augmentation strictly increases
computational power, it is unclear whether it suffices
to recover Fanout.
It is also unclear whether coherent indexing alone can
recover the full power of this augmented model.

\begin{openproblem}[Indexing \& Coherent $\AC^0$]
\label{op:indexing}
    Which of the remaining inclusions in the following
    hierarchy are strict, and which are equalities?
    \begin{align}
        \QAC^0
        \subseteq\QAC^0_{\mathrm{index}}
        \subseteq\QAC^0[\AC^0]
        \subseteq\QAC^0_{wf}.
    \end{align}
\end{openproblem}

\paragraph{Quantum advice.}
A similar question arises for $\QAC^0$ circuits augmented
with polynomial-size, non-uniform quantum advice.
The lower bound in \Cref{sec:quantum-advice} holds uniformly
over the advice state, showing that such advice is insufficient
to enable the computation of Parity.
However, this does not preclude quantum advice from increasing
the computational power of $\QAC^0$ for other Boolean functions.

\begin{openproblem}[Quantum Advice]
\label{op:quantum-advice}
    Is there a family of total Boolean functions computable
    with bounded error in $\QAC^0/\qpoly$ that cannot be
    computed with bounded error in $\QAC^0$?
\end{openproblem}

\subsection{Alternative Approaches to the Parity Lower Bound}
\label{sec:alternative-proofs}

Although the localization technique resolves Moore's conjecture,
it remains interesting to ask whether the Parity lower bound
admits a simpler or fundamentally different proof. Alternative
proofs could reveal structural properties of $\QAC^0$ not
captured by localization, potentially leading to tighter
quantitative bounds or new applications.

One promising starting point is the recent result
of~\cite{VasconcelosCompilation}, which establishes that
for bounded-error decision computation, it suffices to
consider $\QAC^0$ circuits consisting of Hadamard, $X$,
and generalized Toffoli gates. A related gate-set reduction
using Hadamard, $S$, and generalized Toffoli gates was
established in~\cite{GrierMorrisWuRobustness}.
Leveraging this real gate-set reduction,
\cite{VasconcelosCompilation} establishes a connection between
the shallow quantum circuit hierarchy and a hierarchy of
structured Forrelation expressions. Given the extensive
literature on Forrelation and its role in establishing
separations between classical and quantum models of
computation~\cite{RazTal,Bansal,SherstovStorozhenkoWu},
this connection may provide a useful perspective from which
to study the computational power and limitations of
$\QAC^0$ more broadly.

\begin{openproblem}[Alternative Proofs]
\label{op:alternative-parity}
    Can one prove $\Parity\notin\QAC^0$ without relying
    on product projection localization?
    In particular, do the recent gate-set reductions
    lend themselves to a more direct Fourier-analytic
    or combinatorial proof?
\end{openproblem}

\section{Acknowledgements}
The authors would like to acknowledge the use of GPT 6 in assisting the understanding the OpenAI proof, writing of this exposition, and development of the proofs of novel results included in \Cref{sec:directions}. J.M. thanks Kewen Wu and Natalie Parham for enlightening discussions about $\QAC^0$. F.V. thanks Avishay Tal, Umesh Vazirani, and John Wright for helpful discussions about the OpenAI result and is supported by NSF grant 2311733 and DOE grant DE-SC0024124.

\bibliographystyle{alpha}
\bibliography{biblio}

\end{document}